\documentclass[a4paper,11pt]{article}
\ifdefined\pdfoutput\pdfoutput=1\fi
\RequirePackage{snapshot}  % required by bundledoc
\usepackage{jheppub} % for details on the use of the package, please
\usepackage{bm,amsmath,amssymb,slashed,graphicx,%
            enumerate,alltt,xspace,multirow,xcolor,mathrsfs}
\usepackage{fancyvrb}
\usepackage{booktabs,tabularx}
\usepackage{graphicx}
\usepackage{subcaption}
\usepackage{xspace}
\usepackage{cancel}
\usepackage[utf8]{inputenc}
\usepackage[T1]{fontenc}
\usepackage{lmodern}
\usepackage[compat=1.0.0]{tikz-feynman}
\usepackage{scalerel}
\usepackage{layouts}
\usepackage{adjustbox}
\usepackage{pdflscape}
\usepackage[normalem]{ulem} %% for strikeout with \sout
\usepackage{lineno}%\linenumbers
\usepackage{enumitem}

\usepackage{algorithm}
\usepackage[noEnd=true]{algpseudocodex}

\newcommand{\mathd}{\mathrm{d}}

\newcommand\MCatNLO{MC@NLO\xspace}
\newcommand\MAcNLOPS{MAcNLOPS\xspace}
\newcommand\POWHEG{POWHEG\xspace}
\newcommand\powheg{\POWHEG}

\newcommand\POWHEGbeta{\POWHEG{$_\beta$}\xspace}
\newcommand\GlobalKt{Global-$k_t$\xspace}
\newcommand\LocalKt{Local-$k_t$\xspace}
\newcommand\Standard{Standard\xspace}
\newcommand\powhegbox{{\tt POWHEG-BOX}\xspace}
\newcommand\POWHEGBOX{\powhegbox}
\newcommand\powhegboxvt{{\tt POWHEG-BOX-V2}\xspace}

\newcommand\MGaMC{{\tt MadGraph5\_aMC@NLO}\xspace}
\newcommand\MadFKS{{\tt MadFKS}\xspace}
\newcommand\flame{\textsc{Flame}\xspace}
\newcommand\PanScales{\textsc{PanScales}\xspace}
\newcommand\Deductor{\textsc{Deductor}\xspace}
\newcommand\Matchbox{\textsc{Matchbox}\xspace}
\newcommand\Alaric{\textsc{Alaric}\xspace}
\newcommand\Apollo{\textsc{Apollo}\xspace}
\newcommand\Vincia{\textsc{Vincia}\xspace}
\providecommand\Sherpa{\textsc{Sherpa3}\xspace}
\providecommand\Pythia{\textsc{Pythia8}\xspace}
\providecommand\Herwig{\textsc{Herwig7}\xspace}

\newcommand\KrK{{KrkNLO}\xspace}

\newcommand\GENEVA{\textsc{Geneva}}

\newcommand\MiNLO{\textsc{MiNLO}}
\newcommand\MiNNLOps{\textsc{MiNNLO$_{\rm PS}$}}

\newcommand\li{\ell_{i}}
\newcommand\lj{\ell_{j}}
\newcommand\nperpp{n^\prime_{\perp}}
\newcommand\nperppo{n^\prime_{\perp,\,1}}
\newcommand\nperppt{n^\prime_{\perp,\,2}}
\newcommand\nperp{n_{\perp}}
\newcommand\nperpo{n_{\perp,\,1}}
\newcommand\nperpt{n_{\perp,\,2}}
\newcommand\ptot{p_{\rm tot}}
\newcommand\rpi{p_{i}}
\newcommand\rpj{p_{j}}
\newcommand\rpk{p_{k}}
\newcommand\rpa{p_{A}}
\newcommand\rpb{p_{B}}
\newcommand\tpa{\widetilde{p}_{A}}
\newcommand\tpb{\widetilde{p}_{B}}
\newcommand\rpik{p_{ik}}
\newcommand\tpi{\widetilde{p}_{i}}
\newcommand\tpj{\widetilde{p}_{j}}
\newcommand\rhoi{\rho_{i}}
\newcommand\rhoj{\rho_{j}}
\newcommand\Qref{Q_{\rm{ref}}}
\newcommand\tQref{\widetilde Q_{\rm{ref}}}
\newcommand\ximax{\xi_{\rm max}}
\newcommand\ximaxcoll{\xi^{\rm coll}_{\rm max}}
\newcommand\dPhi{{\rm d}\Phi}
\newcommand\dd{{\rm d}}
\newcommand\ea{e_{\rm axis}}
\newcommand\eavec{\widehat{e}_{\rm axis}}

\usepackage[capitalise]{cleveref}

\makeatletter
\g@addto@macro\bfseries{\boldmath}
\makeatother

\definecolor{labelkey}{rgb}{0,0.5,0.0}
\definecolor{royalpurple}{rgb}{0.47, 0.32, 0.66}

\usepackage{listings}
\definecolor{darkred}{rgb}{0.6,0.0,0}
\definecolor{darkgreen}{rgb}{0,0.4,0}

\definecolor{grey}{rgb}{0.5,0.5,0.5}
\definecolor{rust}{rgb}{0.9,0.4,0.0}
\definecolor{lightblue}{rgb}{0.0,0.5,1.0}

\allowdisplaybreaks

\definecolor{semiblue}{rgb}{0.3,0.3,0.8}
\newcommand{\logbook}[2]{}

\newcommand{\MSbar}{\ensuremath{\overline{\text{MS}}}}

\PassOptionsToPackage{hypertexnames=false}{jheppub}

\tikzstyle{block} = [rectangle, minimum width=1.0cm, minimum height=0.75cm, thin, draw=black]
\tikzstyle{blob} = [circle, minimum width=0.5cm, thin, draw=black]
\tikzset{blackarrow/.style={-stealth, semithick, draw=black}}
\tikzset{connection/.style={inner sep=0,outer sep=0}}

\newcolumntype{C}{>{\centering\arraybackslash}X}

\title{Colour-aware and recoil-safe next-to-leading-order subtractions for multiplicative matching with logarithmically accurate showers}

\preprint{\small}

\newcommand{\Torinoaff}{Dipartimento di Fisica, Università di Torino, and Istituto Nazionale di Fisica Nucleare (INFN), Sezione di Torino,
Via P. Giuria 1, I-10125 Torino, Italy}

\author[a]{Simone Caletti,}%
\author[a]{Silvia Ferrario Ravasio,}%
\author[a]{Alessandro Gavardi,}%
\author[a]{Daniele Lombardi,}%
\author[a]{Marco Rocco}%

\affiliation[a]{\Torinoaff}
\emailAdd{simone.caletti@unito.it}
\emailAdd{silvia.ferrarioravasio@unito.it}
\emailAdd{alessandro.gavardi@unito.it}
\emailAdd{daniele.lombardi@unito.it}
\emailAdd{marco.rocco@unito.it}

\date{Received: date / Accepted: \today}

\abstract{
We introduce two families of NLO subtraction schemes designed to facilitate the matching of fixed-order calculations to logarithmically accurate parton showers.
We start from the FKS subtraction formalism, which is well suited to multiplicative matching strategies such as POWHEG.
We revisit both the kinematic mappings and the parametrisation of the radiation phase space to align them with those employed by parton showers that achieve next-to-leading logarithmic accuracy.
Furthermore, we exploit the colour structure of the matrix elements to construct colour-aware sector functions that more closely reproduce the organisation of soft radiation in dipole parton showers.
The resulting subtraction schemes have been validated at NLO for a range of processes.
They will form the basis of the \flame framework for NLO matching that preserves the logarithmic accuracy of the parton shower.
}


\begin{document}

\maketitle

%======================================================================
\section{Introduction}
\label{sec:introduction}
Many measurements at the Large Hadron Collider (LHC) are reaching
percent-level precision, increasing the demands on predictions from
quantum chromodynamics (QCD).
Fixed-order calculations at next-to-next-to-leading order (NNLO) are
available for a wide range of processes~\cite{Heinrich:2020ybq}, and
differential predictions at next-to-next-to-next-to-leading order
(N$^3$LO) exist for selected
processes~\cite{Currie:2018fgr, Chen:2021isd, Chen:2021vtu,
  Chen:2022cgv}.

To predict complete final states for comparison with data, event
generators such as \Herwig, \Pythia and \Sherpa combine fixed-order
calculations with parton showers~\cite{Campbell:2022qmc,
  Bewick:2023tfi, Bellm:2025pcw, Bierlich:2022pfr, Sherpa:2024mfk}.
This combination, known as matching, must preserve the accuracy of
both calculations. We ask how to design a next-to-leading-order (NLO)
subtraction scheme that preserves the next-to-leading-logarithmic
(NLL) accuracy of a class of dipole showers when using multiplicative
matching for hard processes of arbitrary multiplicity.
The subtraction mappings and sector partition can determine the
kinematics of the first emission and the colour configuration passed
to the shower. These choices must be
consistent with the shower in the infrared (IR)~\cite{Hamilton:2023dwb},
especially when several coloured partons are present~\cite{vanBeekveld:2026vbp}.
We show that standard Frixione--Kunszt--Signer (FKS)
subtraction~\cite{Frixione:1995ms, Frixione:1997np, Frederix:2009yq},
used by several NLO event generators~\cite{Alioli:2010xd,Alwall:2014hca},
can violate the conditions on recoil, emission ordering and colour
assignments needed to preserve NLL accuracy. We construct subtraction
schemes that satisfy these conditions.

Parton showers describe successive emissions and resum the large
logarithms that arise when emissions are soft or collinear.
Transverse-momentum-ordered dipole showers~\cite{Gustafson:1987rq,
  Lonnblad:1992tz} are particularly well suited to multiplicative
matching: the hardest emission comes first in the shower ordering and
can therefore be supplied by the matching.
Studies of standard dipole showers~\cite{Sjostrand:2004ef,
  Giele:2007di, Schumann:2007mg, Dinsdale:2007mf, Platzer:2009jq}
showed that the recoil prescription, which determines how particle
momenta change to conserve energy and momentum after an emission, can
spoil NLL accuracy even for simple observables~\cite{Dasgupta:2018nvj}.
This finding motivated new choices for the recoil prescription and for
the variable that orders successive emissions. Examples include the
\PanScales showers~\cite{Dasgupta:2020fwr, Hamilton:2020rcu,
  Karlberg:2021kwr, Hamilton:2021dyz, vanBeekveld:2022zhl,
  vanBeekveld:2022ukn, vanBeekveld:2023chs, vanBeekveld:2026wnj}
and A Logarithmically Accurate Resummation in C++ (\Alaric) in
\Sherpa~\cite{Herren:2022jej, Assi:2023rbu, Hoche:2024dee, Hoche:2025anb,
  Hoche:2026dup}. The \Apollo shower is implemented in
\Pythia~\cite{Preuss:2024vyu} and builds on the antenna approach of
the Virtual Numerical Collider with Interleaved Antennae
(\Vincia)~\cite{Brooks:2020upa}. Further examples are the showers developed in
Refs.~\cite{Forshaw:2020wrq, Holguin:2020joq, Holguin:2026trd}.
NLL accuracy has also been demonstrated for a time-like dipole shower
that distributes recoil over groups of
partons~\cite{Helliwell:2025krf}. The logarithmic structure of the
\Deductor shower has been studied in Refs.~\cite{Nagy:2014mqa,
  Nagy:2020rmk, Nagy:2020dvz}.
Recent work has gone beyond NLL accuracy~\cite{FerrarioRavasio:2023kyg,
  vanBeekveld:2024qxs, vanBeekveld:2024wws, Campbell:2025lrs,
  vanBeekveld:2026klt}.

Two widely used methods for NLO matching are Monte Carlo at NLO
(\MCatNLO)~\cite{Frixione:2002ik} for additive matching and the
Positive Weight Hardest Emission Generator
(\POWHEG)~\cite{Nason:2004rx, Frixione:2007vw, Alioli:2010xd} for
multiplicative matching.
Additive matching subtracts the shower approximation to the first
emission from the real contribution and adds the integrated
approximation back at Born kinematics. This procedure typically gives
negative weights to some events.
In multiplicative matching, the matching procedure generates the
hardest emission using the exact real-emission matrix element. A veto
prevents the subsequent shower from generating a harder emission, so the
matching procedure and the shower need compatible definitions of
hardness~\cite{Hoeche:2011fd}.
Other NLO matching schemes include \KrK~\cite{Jadach:2015mza} and
multiplicative-accumulative NLO plus parton shower matching
(\MAcNLOPS)~\cite{Nason:2021xke}.

Multi-jet merging combines predictions for different jet
multiplicities either at leading order~\cite{Catani:2001cc, Lonnblad:2001iq,
  Mangano:2001xp} or at NLO~\cite{Frederix:2012ps, Hoeche:2012yf,
  Lonnblad:2012ix, Hamilton:2012rf}.
Methods for matching NNLO calculations to parton showers include
the NNLO plus parton shower (NNLOPS) method of
Ref.~\cite{Hamilton:2013fea}, Generate Events Analytically
(\GENEVA)~\cite{Alioli:2012fc, Alioli:2013hqa},
unitarised NNLO plus parton shower matching
({\tt UN$^2$LOPS})~\cite{Hoche:2014uhw} and multi-scale improved NNLO
matching to parton showers (\MiNNLOps)~\cite{Monni:2019whf}.
For final-state showers, an antenna-based approach combines NNLO
antenna subtraction with the sector shower in
\Vincia~\cite{Campbell:2021svd, El-Menoufi:2024sys}.

How the matching generates the first emission affects logarithmic
accuracy.
For $\gamma^*\to q\bar q$ and $H\to gg$, Ref.~\cite{Hamilton:2023dwb}
showed that a compatible NLO matching can preserve the shower's NLL
accuracy and attain next-to-next-to-double-logarithmic (NNDL) accuracy
for global event shapes and the two-jet rate.
NLO matching that preserves NLL accuracy has since been demonstrated
with \PanScales for processes with two coloured legs, using
adaptations of existing methods and the new Exponentiated Subtraction
for Matching Events (ESME) scheme, which gives positive weights by
construction~\cite{vanBeekveld:2025lpz}.
With \Alaric, NLO matching for $e^+e^-\to$ hadrons has also been shown
to preserve NLL accuracy, including in multi-jet
merging~\cite{Hoche:2025gsb}.
Extending this control over logarithmic accuracy to NNLO matching
remains an open problem. One step in this direction is the construction
of the double-real contribution to NNLO matching in $e^+e^-$ collisions,
along with conditions on the matching that preserve the shower's
logarithmic structure~\cite{vanBeekveld:2026vbp}.

Subtraction matters because multiplicative matching can
inherit the kinematic mappings and phase-space partition of the
fixed-order calculation.
At NLO, subtraction makes the real-emission contribution integrable by
removing its soft and collinear singularities locally. The integrated
terms then combine with the virtual contributions and, where needed,
the counterterms for the parton distribution functions (PDFs).
QCD factorisation fixes the singular limits. The choice of radiation
variables, the mapping to the underlying Born configuration and the
partition into singular regions can all be adapted to the matching.
For example, both \POWHEGBOX~\cite{Alioli:2010xd} and
\MGaMC~\cite{Alwall:2014hca} use FKS
subtraction~\cite{Frixione:1995ms, Frixione:1997np, Frederix:2009yq}.
The Catani--Seymour scheme~\cite{Catani:1996vz},
used in \Matchbox and \Sherpa~\cite{Platzer:2011bc, Hoeche:2011fd},
provides a natural starting point for additive matching to showers
based on the same dipole kinematics~\cite{Schumann:2007mg,
  Platzer:2009jq}.
Kinematics chosen for a fixed-order calculation need not agree with
the recoil and ordering of an NLL shower. Recoil-safe subtraction for
\Alaric provides an example of how these choices can be
aligned~\cite{Hoche:2025gsb}.

We adapt FKS subtraction because it is best suited to multiplicative
matching. It partitions the real-emission contribution into sectors
with non-negative weights and allows us to construct Born-local
$K$-factors.
We show that the standard construction of the real-emission phase
space~(i) and the standard sector functions used to separate the
singular contributions~(ii) do not meet the requirements of an NLL
shower.
To address (i), we construct two recoil-safe mappings. With \GlobalKt,
the rest of the final state absorbs the transverse recoil. With
\LocalKt, the emitter absorbs it locally. Measuring energies and
angles in the beam frame lets the ordering variable depend on the
emission angle as well as on the transverse momentum.
We work out the corresponding changes to the subtraction terms and
construct sector distances that let the partition follow the shower
ordering beyond the first emission.
To address (ii), we use the leading-colour decomposition of the
amplitudes to make the sector partition follow the organisation of
soft-gluon emissions in a dipole shower. This avoids assigning
spurious leading-colour dipoles when passing the hard event to the
shower. Such dipoles could enhance or suppress soft radiation in
particular angular regions, potentially spoiling NLL accuracy or the
accuracy of non-global single logarithms.

The resulting subtraction schemes are implemented in the event
generator of the Fixed-Order and Logarithmic Accuracy in Monte-Carlo
Events (\flame) project~\cite{FLAME:inprep}. This work focuses on the
subtraction itself, which provides a basis for future matching at
NLO and beyond.
The construction of NNLO double-real subtraction terms in
Ref.~\cite{Campbell:2026aqe} illustrates how to apply single-emission
maps in succession when extending the subtraction beyond NLO.

Sec.~\ref{sec:fks-overview} reviews FKS subtraction and the role of
sectors in NLO matching. Sec.~\ref{sec:fks-failures} explains where
the standard scheme falls short for multiplicative matching to
logarithmically accurate showers. Secs.~\ref{sec:new-maps}
and~\ref{sec:fks-reformulation} present the new mappings and the
corresponding reformulation of FKS subtraction, including the new
subtraction ingredients required by the mappings and the improvements
to the kinematics and colour structure of the sector functions.
In Sec.~\ref{sec:flame-validation}, we use phase-space contours to
validate the NLL accuracy of the new mappings and use the mappings to
compute total cross sections and fiducial distributions for a few
selected processes with four coloured external legs.
Section~\ref{sec:conclusions} presents our conclusions.
Appendices~\ref{app:fks-subtrterms} and~\ref{app:fks-gammap} collect
the subtraction terms and final-state collinear constants.
Appendices~\ref{app:recoil-laws} and~\ref{app:plain-beta} contain
technical details from the discussion of Sec.~\ref{sec:fks-failures}.

\section{Overview of FKS subtraction}
\label{sec:fks-overview}

We briefly review FKS subtraction~\cite{Frixione:1995ms,Frixione:1997np,Frixione:2007vw,Frederix:2009yq}, focusing on the aspects that need to be adapted for matching to NLL parton showers.
These are:
\begin{itemize}
\item the mapping from the Born to the real kinematics. As we will see, modifying the mappings also affects
  the definition of some NLO subtraction ingredients;
\item the partitioning of the real contribution by means of the FKS sector functions.
\end{itemize}
In the following the FKS method will be described using a slightly unconventional notation that
will allow for a more straightforward generalisation in Sec.\ref{sec:new-maps}
and \ref{sec:fks-reformulation}.

\subsection{NLO-subtraction contributions}
\label{sec:fks-nlo-contributions}

We consider an IR-safe observable $O$, where $O_m$ is its explicit expression
in term of $m$ final-state momenta and which evaluates to $o$, i.e. $O_m(\mathbf\Phi_m)=o$,
on a given phase-space configuration. The NLO cross section differential in $o$
before IR subtraction can be written schematically as
\begin{align}
 \frac{\mathd\sigma_{\rm NLO}}{\mathd o}={}&
 \int \mathd\mathbf\Phi_n\,
 \biggl[\mathcal B(\mathbf\Phi_n;\epsilon)
 +\mathcal V_{\rm b}(\mathbf\Phi_n;\epsilon)
 +\sum_{\ell=A,B}\int_0^1\mathd z\,
 \mathcal G_{\ell,{\rm b}}(\mathbf\Phi_n,z;\epsilon)\biggr]
 \delta\!\left(O_n(\Phi_n)-o\right)
 \nonumber\\
 &+\int \mathd\mathbf\Phi_{n+1}\,
 \mathcal R(\mathbf\Phi_{n+1};\epsilon)
 \delta\!\left(O_{n+1}(\Phi_{n+1})-o\right).
 \label{eq:fks-nlo-cross-section}
\end{align}
We work in $d=4-2\epsilon$ dimensions.
Here $\Phi_n$ refers to the Born phase space with final-state
multiplicity $m=n$ and momenta
$\{\widetilde{p}_A,\,\widetilde{p}_B,\,\widetilde{p}_1,\,\dots,\,\widetilde{p}_n\}$,
while $\Phi_{n+1}$ the real kinematics with $m=n+1$
and $\{p_A,\,p_B,\,p_1,\,\dots,\,p_{n+1}\}$.
The bold phase-space measures also include
integrations over incoming momentum fractions
where applicable, with sums over partonic channels understood.
Throughout, the four fully differential contributions (or \emph{densities})
entering Eq.~\eqref{eq:fks-nlo-cross-section} will be denoted with the calligraphic
symbols $\mathcal B$,
$\mathcal V_{\rm b}$, $\mathcal G_{\ell,{\rm b}}$, and $\mathcal R$
where the flux, symmetry factors and PDFs are included;
the upright symbols $B$, $V_{\rm b}$, $G_{\ell,{\rm b}}$, and $R$ will
be used to refer to the corresponding matrix element contributions,
averaged over initial-state and summed over final-state colours and spins.
%where these factors are stripped off.
%
The Born density $\mathcal B$ is proportional to
the tree-level squared matrix element, while $\mathcal R$ is the
corresponding real-emission contribution.
The bare (``b'')
virtual term $\mathcal V_{\rm b}$ accounts for the interference
of the Born and one-loop amplitudes, where
ultraviolet (UV) renormalisation has already been performed
but prior to any IR subtraction.
Similarly, the bare initial-state PDF
factorisation counterterms
$\mathcal G_{\ell,{\rm b}}$ for the two incoming legs $\ell\in\{A,\,B\}$
still contain collinear poles. They enter the NLO cross section
through  a convolution over the momentum fraction $z$ and, in general,
an additional sum at fixed partonic channel over different flavours
arising from an initial-state splitting. They are absent when
there are no initial-state hadrons.

The real contribution $\mathcal R$ in Eq.~\eqref{eq:fks-nlo-cross-section} develops a singularity when an emitted gluon becomes soft or when two massless partons become collinear. In the FKS subtraction scheme, these singularities are isolated by partitioning the $\mathcal R$ into sectors,
\begin{equation}
 \mathcal R(\mathbf\Phi_{n+1})=\sum_\alpha\mathcal R_\alpha(\mathbf\Phi_{n+1}),\qquad
 \mathcal R_\alpha=\mathcal P_\alpha\mathcal R,\qquad
 \sum_\alpha\mathcal P_\alpha=1.
 \label{eq:fks-partition}
\end{equation}
A sector $\alpha=(i,k)$ is labelled by an emitted final-state parton $k$ and an initial- or final-state emitter $i$.
The sector functions $\mathcal P_\alpha$ form a partition of unity at every phase-space point and
are constructed such that each sector contains at most the soft singularity associated with $k$ and the collinear singularity
of the pair $(i,k)$.
Consequently, in any unresolved limit all sector functions not associated with that singularity vanish, and those of the surviving
sectors sum to one.
In the soft limit, only sectors in which the soft parton $k$ is identified as the emission contribute, and so
$\sum_i\,\mathcal P_{(i,k)}\to{}1$.
In a final-state collinear limit with $i\,\parallel\,k$,
the singular contribution can be shared between the two sectors in which either of the collinear partons is identified as the emission:
in this case both $\mathcal P_{(i,k)}\,\neq\,0$ and $\mathcal P_{(k,i)}\,\neq\,0$, but still $\mathcal P_{(i,k)}+\mathcal P_{(k,i)}\to{}\,1$.
When only one of the two collinear partons, e.g. $k$, can be identified as the emission, the corresponding sector function $\mathcal P_{(i,k)}\to{}\,1$
in the collinear limit, while $\mathcal P_{(k,i)}\,=\,0$.

A possible construction of sector functions satisfying these properties is based
on positive kinematic distances that vanish in the corresponding unresolved limits.
For an unordered pair of final-state partons $\{i,k\}$, one may
use a symmetric distance $d_{\{i,k\}}$ and split its weight between
the two orientations $(i,k)$ and $(k,i)$,
\begin{equation}
 \mathcal P_{(i,k)}=w_{\{i,k\}}\,h(E_i,E_k),\qquad
 w_{\{i,k\}}=\frac{d_{\{i,k\}}^{-1}}{\sum_{\{j,l\}}d_{\{j,l\}}^{-1}},
 \qquad h(E_i,E_k)+h(E_k,E_i)=1\,
 \label{eq:fks-sector-distances}
\end{equation}
with $0\leq h\leq1$ and  $h(E_i,E_k)\to1$ when
$E_k\to0$ at fixed $E_i$.
The sum
in the denominator runs over all sectors associated to the allowed unordered pairs,
including initial-state ones and pairs for which only one orientation is allowed
(which receive an unsplit weight $\mathcal P_{(i,k)}=w_{\{i,k\}}$).
The desired IR limits for the sector functions then follow directly:
for $i\parallel k$, $w_{\{i,k\}}\to1$ and hence
$\mathcal P_{(i,k)}+\mathcal P_{(k,i)}\to1$; for $E_k\to0$, all
$d_{\{j,k\}}$ vanish, so that $\sum_j w_{\{j,k\}}\to1$ and
$h_{(j,k)}\to1$, giving $\sum_j\mathcal P_{(j,k)}\to1$.
The behaviour of $d_{\{j,k\}}$ away from those limits is
not fixed by IR cancellation and can be adapted to the
application.

A massive coloured emitter $i$ participates in soft-gluon radiation,
but its mass regulates the collinear divergence; the corresponding
distance $d_{\{i,k\}}$ then needs to vanish only in the soft limit of
$k$, and the sector $(i,k)$ contains no collinear singularity.
Nevertheless, radiation close to the direction of $i$ is enhanced in
the quasi-collinear region when its energy is large compared to its
mass. Moreover, some processes contain no massless emitter at all
(\emph{e.g.} $e^+e^-\to t\bar t$). It can therefore be useful to
introduce sectors and radiation mappings tailored to massive
emitters, as in Refs.~\cite{Barze:2012tt,Buonocore:2017lry}.

For each sector $\alpha$, the real phase space $\mathbf\Phi^{\alpha}_{n+1}$
is built through dedicated \emph{mappings} starting from  an underlying Born configuration $\mathbf\Phi_n$ and
three radiation variables $(\xi,y,\phi)$. As detailed later in Sec.~\ref{sec:new-maps},
for an emitter parton with momentum $p_k^\mu$, $\xi$ and $y$ can be written in a covariant form as
\begin{equation}
 \xi=\frac{2\rpk\!\cdot \Qref}{\Qref^2},\qquad
 y=\frac{(\rpk\!\cdot \ea)\,\Qref^2}
 {(\rpk\!\cdot \Qref)\,(\ea\!\cdot \Qref)}.
 \label{eq:fks-radiation-variables}
\end{equation}
where $\Qref$ specifies the frame in which the energy and the angles of the radiation are measured.
In the original formulation, $\Qref^\mu=\rpa+\rpb$, i.e. the sum of the incoming parton momenta,
so that its rest frame is the partonic centre-of-mass (CM) frame\footnote{For radiation associated with a resonance decay, a resonance-aware parametrisation can instead use the resonance four-momentum as $\Qref$~\cite{Jezo:2015aia}. A resonance-aware treatment in \MGaMC is discussed in Ref.~\cite{Frederix:2016rdc}.}. Therefore, in the CM frame, $\xi=2E_k/\sqrt{\Qref^2}$ and $y=1-\cos\theta_{ek}$\footnote{Compared with the standard FKS convention one has $y_{\rm FKS}=\cos\theta_{ek}$, while we choose $y=1-y_{\rm FKS}$.}, where $\theta_{ek}$ is the angle
of the radiation with respect to a reference direction $\ea$. We immediately see that $\xi$ parametrises the soft limit, where $\xi\to{}\,0$.
For a massless emitter, where the standard choice is to set $\ea$ to the post-branching
emitter momentum $\rpi$, the collinear limit is approached for $y\to0$.
For a massive emitter, $\ea$ can be chosen to be a light-like four-vector whose spatial momentum is parallel to
$\vec{p}_i$ in the CM frame. In this case, the limit $y\to0$ describes the alignment with that direction, rather
than a collinear singularity.
As we will see, alternative choices of $\Qref$ and $\ea$ can be used to define different mappings,
which in turn will require to adapt (only) some finite contributions to the NLO subtraction
(provided all singular limits are preserved).

In a given sector $\alpha$, the map fixes the recoil prescription and factorises the phase space as
\begin{equation}
 \mathd\mathbf\Phi^{(\alpha)}_{n+1}
 =\mathd\mathbf\Phi_n\,
 \xi^{-2\epsilon}\mathd\xi^2\,
 y^{-\epsilon}\mathd y\,\mathd\phi\,
 J_{\rm rad}^{\{\alpha\}}(\xi,y,\phi,\mathbf\Phi_n;\epsilon)\,,
 \label{eq:fks-phase-space}
\end{equation}
where $J_{\rm rad}^{(\alpha)}$ is the sector-dependent Jacobian, which
also contains any remaining $d$-dimensional angular factors. Radiation variables
are integrated over their physical domain, namely $\phi\in\,[0,2\pi]$, $y\in\,[0,2]$,
and $\xi\in\,[0,\xi_{\max}^{\alpha}]$.
For $\epsilon<0$, the explicit factors $\xi^{-2\epsilon}$ and $y^{-\epsilon}$ in the phase space regulate the soft and collinear integrations.
In a sector containing both singularities, the real contribution behaves as $\mathcal R_\alpha\sim[\xi^2y]^{-1}$.
To isolate the singularities in the integration measure, we define
\begin{equation}
 {\mathcal F}_\alpha(\xi,y,\phi,\mathbf\Phi_n;\epsilon)
 =2\xi^2y\,
 J_{\rm rad}^{\{\alpha\}}\,
 \mathcal R_\alpha(\mathbf\Phi^{(\alpha)}_{n+1};\epsilon)\,.
 \label{eq:fks-regular-density}
\end{equation}
Note that the factor of two follows from $\mathd\xi^2=2\xi\mathd\xi$.
Contrary to $\mathcal R_\alpha$,  the function $F_\alpha$ is finite both in the soft and collinear limits.
which we denote by
\begin{equation}
 {\mathcal F}_\alpha^{\rm s}(y,\phi)=\lim_{\xi\to0}{\mathcal F}_\alpha,\qquad
 {\mathcal F}_\alpha^{\rm c}(\xi,\phi)=\lim_{y\to0}{\mathcal F}_\alpha,\qquad
 {\mathcal F}_\alpha^{\rm sc}=\lim_{\xi\to0}{\mathcal F}_\alpha^{\rm c}
 =\lim_{y\to0}F_\alpha^{\rm s},
 \label{eq:fks-limits}
\end{equation}
with the dependence on $\mathbf\Phi_n$ and $\epsilon$ understood.
They follow from the universal soft and collinear factorisation formulae together
with the limits of the sector function discussed above and of the
Jacobian; the $\phi$ dependence of ${\mathcal F}^{\rm c}_\alpha$ reflects
azimuthal correlations in gluon splittings. When both the soft and
the collinear subtraction terms are included, the soft-collinear term
${\mathcal F}^{\rm sc}_\alpha$ compensates their double subtraction in the
overlapping region.

If we restrict to a specific sector $\alpha$, and leave the measurement
function $\delta(O_m(\mathbf\Phi_m)-o)$ implicit, we can add and subtract
the limits in Eq.~\eqref{eq:fks-limits} to the real contribution and write
\begin{equation}
 \sigma_{R,\alpha}=\int\mathd\mathbf\Phi_n\,\mathd\phi
 \int_0^2\frac{\mathd y}{y^{1+\epsilon}}
 \int_0^\infty\frac{\mathd\xi^2}{2(\xi^2)^{1+\epsilon}}
 \left[\mathcal F^{\rm sub}_\alpha+\mathcal K_\alpha\right],
 \label{eq:fks-subtraction}
\end{equation}
where
\begin{align}
 \mathcal F^{\rm sub}_\alpha={}&
 {\mathcal F}_\alpha\Theta(\xi_{\max}^{\{\alpha\}}-\xi)
 -{\mathcal F}_\alpha^{\rm c}\Theta(\xi_{\max}^{\{\alpha\},{\rm c}}-\xi)\Theta(y_c-y)
 -{\mathcal F}_\alpha^{\rm s}\Theta(\xi_c-\xi)
 \nonumber\\
 &+{\mathcal F}_\alpha^{\rm sc}\Theta(\xi_c-\xi)\Theta(y_c-y),
 \\
 \mathcal K_\alpha={}&
 {\mathcal F}_\alpha^{\rm c}\Theta(\xi_{\max}^{\{\alpha\},{\rm c}}-\xi)\Theta(y_c-y)
 +{\mathcal F}_\alpha^{\rm s}\Theta(\xi_c-\xi)
 -{\mathcal F}_\alpha^{\rm sc}\Theta(\xi_c-\xi)\Theta(y_c-y).
 \label{eq:fks-subtrterms}
\end{align}
The first term of $\mathcal F^{\rm sub}_\alpha$ is the real
contribution restricted to the physical region, which allows the
$\xi$ integration in Eq.~\eqref{eq:fks-subtraction} to be extended to
infinity. The remaining terms are the local subtraction terms.
The collinear one is bounded by
$\xi_{\max}^{(\alpha),{\rm coll}}=\lim_{y\to0}\xi_{\max}^{(\alpha)}$,
which does not depend on $y$,
while $\xi_c>0$ and $0<y_c\leq2$ are arbitrary parameters,
which we dub \emph{UV cutoffs}, restricting
the subtraction terms to the unresolved regions. The soft subtraction term is
not restricted in $y$, since the soft approximation also covers
wide-angle radiation.
A crucial ingredient is that the measurement function $\delta(O_m(\mathbf\Phi_m)-o)$, understood in
Eq.~\eqref{eq:fks-subtraction}, is evaluated on the real configuration
$\mathbf\Phi^{(\alpha)}_{n+1}$ for $F_\alpha$ and on the corresponding
underlying Born configuration $\mathbf\Phi_n$ for each limiting term.
In so doing, for an IR observable, the contribution of
$\mathcal F^{\rm sub}_\alpha$ is finite and numerically
integrable in four dimensions ($\epsilon=0$).
The contribution of $\mathcal K_\alpha$ can instead be
integrated analytically over $\xi$ and $y$ in
$d$ dimensions and combined with $\mathcal V_{\rm b}$ and, where
applicable, $\mathcal G_{\ell,{\rm b}}$. The poles in $\epsilon$
cancel, leaving only finite contributions.
No dependence on the unphysical UV cutoffs survives in the final result,
since it cancels
between the subtracted real and the integrated subtraction terms.
It is worth noticing that sectors without a soft or collinear singularity require no
corresponding subtraction contribution, since the respective limits of $F_\alpha$
vanish; in particular, a sector with a massive emitter requires only
soft subtraction.

After integrating the subtraction terms and combining them with the $\mathcal V_{\rm b}$ and
$\mathcal G_{\ell,{\rm b}}$ contributions, as described above, the total NLO cross section
($O_m(\mathbf\Phi_m)=1$) reads
\begin{equation}
 \sigma_{\rm NLO}=\sigma_{\rm Born}+\sigma_{\rm sv}
 +\sigma_{\rm real,sub}+\sigma_{\rm coll},\qquad
 \sigma_{\rm coll}=\sigma_{\rm coll}^{A}+\sigma_{\rm coll}^{B},
 \label{eq:fks-final-nlo}
\end{equation}
where $\sigma_{\rm Born}$, $\sigma_{\rm sv}$, $\sigma_{\rm real,sub}$,
$\sigma^{A/B}_{\rm coll}$ refer to the integrated Born, soft-virtual,
subtracted-real, and collinear remnant (for both of the incoming legs)
cross sections.
For a general observable $O_m(\mathbf\Phi_m)$, each contribution
will include the measurement function evaluated on the appropriate kinematic
configuration.

\paragraph{Soft--virtual contribution.}
The Born and soft--virtual cross sections are $\sigma_{\rm Born}=\int\mathd\mathbf\Phi_n\,\mathcal B$ and $\sigma_{\rm sv}=\int\mathd\mathbf\Phi_n\,\mathcal V_{\rm sv}$, where $\mathcal V_{\rm sv}$ is the finite density obtained by combining the bare virtual term $\mathcal V_{\rm b}$
with the integrated soft and collinear subtraction terms.

The UV-renormalised bare virtual matrix element $V_{\rm b}$ reads
\begin{equation}
 V_{\rm b}(\epsilon)= \left(\frac{\mu_R^2}{Q_{\rm ES}^2}\right)^\epsilon
 \frac{\alpha_s(\mu_R)}{2\pi}\bigg[
 \frac{a}{\epsilon^2}B(\epsilon)
 +\frac{1}{\epsilon}\bigg(b(Q_{\rm ES})\,B(\epsilon)
 +\sum_{i\ne j}c_{ij}B_{ij}(\epsilon) \bigg) \bigg]
 +V_{\rm fin}(\mu_R, Q_{\rm ES}) +\mathcal O(\epsilon),
 \label{eq:fks-virtual-convention}
\end{equation}
with $Q_{\rm ES}$ as the Ellis--Sexton scale \cite{Frixione:1995ms}\footnote{
We renormalise the strong coupling according to the formula
\begin{equation}
\alpha_{s,0} \, \mu_0^{2\epsilon} \, S_\epsilon =
\alpha_s(\mu_R) \,
\mu_R^{2\epsilon} \left(1 + \mathcal O(\alpha_s)\right),
\end{equation}
where $\alpha_{s,0}$ is the bare coupling and $\mu_0$ gives the
correct dimension to the $d$-dimensional loop integrals.
Note that in the $\MSbar$ renormalisation scheme $S_\epsilon =
(4\pi)^\epsilon e^{-\gamma\epsilon}$, with $\gamma$ the
Euler-Mascheroni constant. Instead we adopt the convention of
Ref.~\cite{Frixione:2007vw}, where
\begin{equation}
  \label{eq:n_epsilon}
  S_\epsilon = \frac{(4\pi)^\epsilon}{\Gamma(1-\epsilon)}.
\end{equation}
}.
The coefficients $a$, $b$ and $c_{ij}$ are independent of $\epsilon$ and include the dependence on the parton masses and momenta; their explicit form follows from one-loop pole factorisation~\cite{Catani:1998bh,Catani:2000ef}. The pole terms also multiply the full $d$-dimensional Born $B(\epsilon)$ and colour-correlated Born matrix $B_{ij}(\epsilon)$ elements.
The latter is defined as
\begin{equation}
 B_{ij}(\epsilon)=-\langle\mathcal M_B(\epsilon)|\mathbf T_i\!\cdot\mathbf T_j|\mathcal M_B(\epsilon)\rangle\,,
 \label{eq:fks-colour-born}
\end{equation}
where $|\mathcal M_B\rangle$ is the Born amplitude, viewed as a vector in colour (and spin) space,
so that $B=\langle\mathcal M_B|\mathcal M_B\rangle$, and $\mathbf T_i$ is the colour-charge operator
of the external parton $i$ in the notation of Refs.~\cite{Catani:1996vz,Catani:1998bh}.
Colour conservation implies $\sum_{j\ne i}B_{ij}=C_i B$.
The sum over $i$ and $j$ in Eq.~\eqref{eq:fks-virtual-convention}
runs over ordered pairs of coloured external legs.
The remaining contribution $V_{\rm fin}$ in Eq.~\eqref{eq:fks-virtual-convention}
is the finite part of the interference term that includes the QCD strong
coupling $\alpha_s$.
We see that $\alpha_s$ is evaluated at the renormalisation scale $\mu_R$. We define $V_{\rm fin}$ in the conventional dimensional regularisation (CDR) scheme
as done in \POWHEGBOX~\cite{Alioli:2010xd}.

IR poles in Eq.~\eqref{eq:fks-virtual-convention}, together with
any explicit dependence on $Q_{\rm ES}$, are cancelled upon
the inclusion of the corresponding integrated subtraction terms. With
$\mathrm{FS}_m$ denoting the set of massive final-state partons, the
result is
\begin{equation}
 \mathcal V_{\rm sv}=\mathcal V_{\rm fin}
 +\left[
 \mathcal Q\,\mathcal B
 +\sum_{i\ne j}\mathcal I_{ij}\,\mathcal B_{ij}
 -\sum_{i\in{\rm FS}_m} C_i\mathcal I_i\,\mathcal B\right]\,.
 \label{eq:app-fks-softvirt}
\end{equation}
In our notation, the density $\mathcal B_{ij}$ is obtained from the colour-correlated Born squared matrix element $B_{ij}$
by including flux, symmetry and PDF factors.

The integrated eikonal functions $\mathcal I_i$ and $\mathcal I_{ij}$, together with their massive-case versions, are given in Appendix~A of Ref.~\cite{Alioli:2010xd}, and we do not report them here.
Note that compared to that reference, our integrated subtraction terms
contain a factor $\alpha_s(\mu_R)/(2\pi)$.
The same is true for the integrated collinear function $\mathcal Q$,
whose expression resulting from the standard FKS implementation
is explicitly given here for later convenience
\begin{align}
 \mathcal Q={}&\left(\frac{\mu_R^2}{Q_{\rm ES}^2}\right)^\epsilon\frac{\alpha_s(\mu_R)}{2\pi}\bigg\{\ln\frac{Q_{\rm ES}^2}{\mu_F^2}
 \sum_{i\in{\rm IS}}\left(\gamma_i+2C_i\ln\frac{\xi_c}{\widetilde\xi_i}\right)
 \nonumber\\
 &+\sum_{i\in{\rm FS}_0}\left[
 \gamma_i'-\ln\frac{\widetilde Q_{\rm ref}^{\,2}y_c}{2Q_{\rm ES}^2}
 \left(\gamma_i+2C_i\ln\frac{\xi_c}{\widetilde\xi_i}\right)
 +2C_i\left(\ln^2\widetilde\xi_i-\ln^2\xi_c\right)
 -2\gamma_i\ln\widetilde\xi_i\right]\bigg\},
 \label{eq:app-fks-Q}
\end{align}
with $\mu_F$ is the factorisation scale and the dependence on
the UV cutoffs has been retained. The two sums above
run over the sets ${\rm IS}$ and ${\rm FS}_0$ of incoming and
final-state massless coloured legs.
We have also introduced the energy fraction $\widetilde\xi_i$
\begin{align}
  \label{eq:fks-energy-fractions}
  \widetilde\xi_i=\frac{2\tpi\!\cdot\tQref}{(\tQref)^{\,2}}
\end{align}
for a generic Born momentum $\tpi$, where $\tQref$ is the reference vector computed on Born momenta. For the standard FKS
construction, $\tQref=\tpa+\tpb$, and, for an incoming leg $i=A$, one gets
\begin{align}
  \label{eq:fks-energy-fractions-incoming}
  \widetilde \xi_A = \frac{2 \tpa \cdot (\tpa+\tpb)}{(\tpa+\tpb)^2} =1.
\end{align}
The coefficients $\gamma_i$ and $\gamma_i'$ are the collinear constants and are given in Eq.~\eqref{eq:app-fks-gammas}.
As we will illustrate later, their definition is sensitive to the choice of the axis $\ea$ entering $y$.

\paragraph{Subtracted real contribution.}
We now rewrite Eq.~\eqref{eq:fks-subtraction} at $\epsilon=0$, where
the subtracted real contribution is finite, on a common integration
domain. For this purpose we rescale all energy integrations by
\begin{equation}
 \xi\,=\,t\,\xi_{\max}^{(\alpha)}(\mathbf\Phi_n,y,\phi)\qquad t\in[0,1],
\end{equation}
and use $\xi_{\rm max}^{(\alpha), \rm coll}$ for the collinear terms, which does not depend on $y$.
In this way all
terms are integrated over the same domain $(t,y,\phi)\in[0,1]\times[0,2]\times[0,2\pi]$,
and the $1/t$ and $1/y$ singularities cancel pointwise between them.
The real, soft, collinear and soft-collinear densities with respect to
$\mathd\xi\,\mathd y$ are
\begin{equation}
 \mathcal D_\alpha=\frac{\mathcal F_\alpha}{\xi y},\qquad
 \mathcal S_\alpha=\frac{\mathcal F_\alpha^{\rm s}}{\xi y},\qquad
 \mathcal C_\alpha=\frac{\mathcal F_\alpha^{\rm c}}{\xi y},\qquad
 \mathcal{SC}_\alpha=\frac{\mathcal F_\alpha^{\rm sc}}{\xi y},
 \label{eq:fks-real-densities}
\end{equation}
and the subtracted real contribution reads
\begin{align}
 \sigma_{\rm real,sub}={}&\sum_\alpha\int\mathd\mathbf\Phi_n
 \int_0^{2\pi}\mathd\phi\int_0^2\mathd y\int_0^1\mathd t\,
 \bigg\{
 \ximax\,\mathcal D_\alpha(\ximax t,y,\phi)
 \nonumber\\
 &-\ximaxcoll\,\mathcal C_\alpha(\ximaxcoll t,y,\phi)
 \left[1+\frac{y}{2}\ln\frac{y_c}{2}\right]
 \nonumber\\
 &-\ximax\,\mathcal S_\alpha(\ximax t,y,\phi)
 \left[1+t\ln\frac{\xi_c}{\ximax}\right]
 \nonumber\\
 &+\ximaxcoll\,\mathcal{SC}_\alpha(\ximaxcoll t,y,\phi)
 \left[1+\frac{y}{2}\ln\frac{y_c}{2}\right]
 \left[1+t\ln\frac{\xi_c}{\ximaxcoll}\right]\bigg\}.
 \label{eq:fks-real-sub-finite}
\end{align}
The explicit expressions for $\mathcal C_\alpha$, $\mathcal S_\alpha$ and $\mathcal{SC}_\alpha$ in the standard parametrisation are given in Appendix~\ref{app:fks-subtrterms}.
The logarithmic factors map the cutoffs of the subtraction terms onto the common
domain. Since $\mathcal F^{\rm c}_\alpha$ does not depend on $y$ and
$\mathcal F^{\rm s}_\alpha$ does not depend on $\xi$, the mismatch
between the cutoff and the common boundary is a pure logarithm, which
can be written as an integral over the full range up to
compensating weight.
Neglecting terms of order $\epsilon$, we can indeed write
\begin{equation}
 \int_{0}^{y_c}\frac{\mathd y}{y^{1+\epsilon}}
 =\int_{0}^2\frac{\mathd y}{y^{1+\epsilon}}\left[1+\frac{y}{2}\ln\frac{y_c}{2}\right],
 \quad
 \int_{0}^{\xi_c}\frac{\mathd\xi}{\xi^{1+2\epsilon}}
 =\int_{0}^{\ximax}\frac{\mathd\xi}{\xi^{1+2\epsilon}}\left[1+\frac{\xi}{\ximax}\ln\frac{\xi_c}{\ximax}\right].
\end{equation}
The second identity, with $\xi=\ximax t$, gives the factor
$1+t\ln(\xi_c/\ximax)$, and likewise with $\ximax\to\ximaxcoll$ for
the soft-collinear term. As we will further discuss in Sec~\ref{sec:wta},
the expressions above assume a single connected energy interval at fixed $(y,\,\phi)$ and Born kinematics.

\paragraph{Initial-state collinear remnant.}
The collinear remnant in Eq.~\eqref{eq:fks-final-nlo} is the sum of
the contributions $\sigma_{\rm coll}^{A}+\sigma_{\rm coll}^{B}$
of the two incoming legs. We give $\sigma_{\rm coll}^{A}$ for a hadronic
$A$ leg; $\sigma_{\rm coll}^{B}$ follows by exchanging $A\leftrightarrow\,B$.
A non-hadronic leg has no PDF factorisation remnant.
Let $a$ and $b$ be the flavours of the incoming Born partons on the
$A$ and $B$ legs, respectively, with momentum fractions
$\widetilde x_A$ and $\widetilde x_B$, and let $f_{c|C}(x)$
denote the PDF for a generic parton $c$ from leg $C=\{A,\,B\}$
at the factorisation scale $\mu_F$.
We define $\hat{B}^{(a,b)}$ the Born contribution for the incoming partons $(a,b)$
that includes flux,
spin and colour averages and symmetry factors but no PDFs, so
that $\mathcal B^{(a,b)}=f_{a|A}(\widetilde x_A)f_{b|B}(\widetilde x_B)\hat{B}^{(a,b)}$.
A collinear emission is parametrised by the energy fraction $z$ that in the
standard partonic CM formulation is related to $\xi$ through
\begin{equation}
 z=1-\xi,\qquad \xi_{\max}^{A}=1-\widetilde x_A,\qquad\text{such that}\qquad
 Q_{\rm ref}^2=\frac{\widetilde Q_{\rm ref}^{\,2}}{z}\,.
\end{equation}
We define $L(\xi,Q^2)=\ln[y_c Q^2\xi^2/(2\mu_F^2)]$, so that
we can write
\begin{align}
 \sigma_{\rm coll}^{A}={}&\sum_{a,b}\int\mathd\mathbf\Phi_n\,
 \widehat{\mathcal B}^{(a,b)}f_{b|B}(\widetilde x_B)\frac{\alpha_s(\mu_R)}{2\pi} \nonumber\\
 &\times\int_0^{\xi_{\max}^{A}}\mathd\xi\,
 \bigg\{\sum_c f_{c|A}(\widetilde x_A/z)\,
 \frac{\partial\ln(1/z)}{\partial\xi}
 \left[P_{ac}(z)L(\xi,\Qref^2)-P_{ac}^{(\epsilon)}(z)\right] \nonumber\\
 &-2C_a f_{a|A}(\widetilde x_A)\left[
 \frac{L(\xi,(\tQref)^{\,2})}{\xi}
 -\frac{\ln(\ximax^{A}/\xi_c)}{\ximax^{A}}
 L\left((\xi_c\ximax^{A})^{1/2},(\tQref)^{\,2}\right)
 %\ln\frac{y_c(\,\tQref)^{\,2}\xi_c\ximax^{A}}{2\mu_F^2}
 \right]\bigg\}\,.
 \label{eq:coll-remnant}
\end{align}
The first term in braces describes the splitting $c\to a$, summed
over the flavours $c$ that can split into $a$, with the PDF
evaluated at the rescaled momentum fraction
$\widetilde x_A/z$. The second term implements the soft
endpoint subtraction and its integrated counterpart; it is evaluated
on the Born configuration, hence the use of $\widetilde Q_{\rm ref}$,
and $C_a$ is the quadratic Casimir of parton $a$.
Here $P_{ac}$ and $P_{ac}^{(\epsilon)}$ are the coefficients of the
expansion of the $d$-dimensional splitting kernel,
$P_{ac}(z,\epsilon)=P_{ac}(z)+\epsilon\,P_{ac}^{(\epsilon)}(z)+\mathcal O(\epsilon^2)$,
given in Eq.~\eqref{eq:app-fks-splitting-kernels}; as discussed in
Appendix~\ref{app:fks-subtrterms}, the same kernels apply to
initial- and final-state splittings in CDR.
In Eq.~\eqref{eq:coll-remnant} we have kept the Jacobian factor
$\partial\ln(1/z)/\partial\xi=1/(1-\xi)=1/z$ (which evaluates to $1/z$ for the standard FKS implementation)
explicit, since its value directly depends on the choice of $Q_{\rm ref}$, as shown in Sec.~\ref{sec:beam-frame}.

\subsection{\Standard FKS map and \powheg ordering variable}\label{sec:standard-fks-map}
The FKS subtraction allows freedom in the phase-space map connecting the underlying Born phase space $\mathbf{\Phi}_n$ to the real-emission phase space ${\mathbf{\Phi}}_{n+1}$.
A map is characterised by three choices: (A) which momentum inherits the direction of the Born emitter, (B) the axis from which the emission angle $\theta$, and therefore $y=1-\cos\theta$, is measured, and (C) the reference vector $\Qref$ that fixes the frame in which the radiation variables $\xi$ and $y$ and $\phi$ are defined.
For NLO matching, a fourth choice (D) specifies the ordering variable used to interface the hardest emission with the shower.

The standard implementation in the \POWHEGBOX~\cite{Frixione:2007vw} makes the following choices.
\begin{itemize}
\item[(A)] For a final-state splitting, the sum of the daughter momenta after the splitting $p_i+p_k$ maintains the direction of the Born emitter $\widetilde p_i$ in the partonic CM frame. The post-branching emitter therefore absorbs the transverse recoil locally. For an initial-state splitting, the transverse momentum of the emission is absorbed by the whole final state, whose invariant mass and rapidity are preserved.
\item[(B)] For both initial-state radiation (ISR) and final-state radiation (FSR), the angle $\theta$ is the one between the emitted parton and the post-branching emitter.
\item[(C)] The FKS radiation variables are defined in the partonic CM frame of the real-emission configuration, with $\Qref=\ptot=p_A+p_B$.
For ISR, $\Qref$ differs from its Born value $\tQref=\tpa+\tpb$: if the parton entering the underlying Born subprocess retains a momentum fraction $z$ after a splitting off beam $A$, the real-emission frame shifts in rapidity towards that beam by $\Delta Y=\tfrac12\ln(1/z)$.
\item[(D)] The \POWHEG hardness is the transverse momentum $\kappa_t$ of the emission relative to the emitter, evaluated in the $\Qref$ rest frame. This hardness orders the matched emission with respect to the subsequent shower.
\end{itemize}
We however stress that in Ref.~\cite{Hamilton:2023dwb} a \POWHEGbeta{} variant, where the ordering variable was
\begin{equation}
  v^2 = \kappa_t^2 e^{-2\beta \eta} \label{eq:vgeneric}
\end{equation}
with $\eta$ the rapidity of the emission and $0\leq \beta <1$ w.r.t. the emitting leg and $\beta \geq 0$, was introduced for matching with the \PanScales showers for $e^+e^-$ collisions~\cite{Dasgupta:2020fwr}. %vanBeekveld:2022zhl}

The properties (A)--(D) enter the NLL tests of Sec.~\ref{sec:fks-failures}, where we will show once again that transverse-momentum ordering and local transverse-momentum conservation is not compatible with NLL accuracy, as already discussed in Refs.~\cite{Dasgupta:2018nvj,Dasgupta:2020fwr}.
In Sec.~\ref{sec:fks-failures-frame} we will demonstrate that switching to a different ordering variable with $\beta>0$ in Eq.~\eqref{eq:vgeneric} also induces NLL failures for the \Standard FKS map, unless a different choice for the frame in which the FKS variables are measured is made.\footnote{The only dipole showers with $\beta >0$ for hadron (and electron--hadron) colliders are \Deductor~\cite{Nagy:2014mqa} and
\PanScales~\cite{vanBeekveld:2022zhl,vanBeekveld:2022ukn,vanBeekveld:2023chs}, where angles are always measured in the original Born CM (or Breit) frame.}

\subsection{Sector functions for matching}
\label{sec:sector-functions}
The FKS subtraction partitions the real-emission contribution into
sectors, each containing at most one collinear ($y\to 0$) singular limit, while the soft singularity ($\xi \to 0$) is shared among all the sectors~\cite{Frixione:1995ms,Frixione:1997np}.
As discussed in Sec.~\ref{sec:fks-overview}, one introduces a sector distance $d_{\{i,k\}}$ which vanishes if and only if $\xi \to 0$ or $y\to 0$.
The original FKS calculation used the Ellis--Soper $k_t$ algorithm~\cite{Ellis:1993tq} to define such distances, and the sector with the smallest distance $d_{\{i,k\}}$ was selected by step functions~\cite{Frixione:1995ms}.

However, step functions induce sharp boundaries which can be inconvenient for numerical integration: a VEGAS integrator~\cite{Lepage:1977sw} may sample across a discontinuity without resolving it efficiently, particularly when the boundary is correlated with other integration variables. Smooth partitions avoid this discontinuity while preserving the same singular limits. The smooth inverse-distance partition defined in Eq.~\eqref{eq:fks-sector-distances} is used in both the \POWHEGBOX~\cite{Frixione:2007vw,Alioli:2010xd} and the \MadFKS~\cite{Frederix:2009yq} module of \MGaMC~\cite{Alwall:2014hca}. Their roles in matching differ, as discussed in the next section.

We also remind the reader that one needs to introduce a function $0\leq h(E_i,E_k)\leq 1 $ as in Eq.~\eqref{eq:fks-sector-distances}, where $E_i$ and $E_k$ are the daughter energies in the $Q_{\rm ref}$ frame, to isolate the soft singularity for a $g\to gg$ splitting. Such a function must satisfy the following properties
\begin{equation}
     h(E_i,E_k)+h(E_k,E_i)= 1, \qquad \lim_{E_k \to 0} h(E_i,E_k) = 1,
\end{equation}
where $k$ is the emitted parton.
Thus, the orientation in which the softer gluon is emitted receives unit weight in its soft limit.
In the original formulation of Refs.~\cite{Frixione:1995ms,Frixione:2007vw}
\begin{equation}
  h(E_i,E_k) = \Theta(E_i-E_k). \label{eq:hsharp}
\end{equation}
For $q\to qg$ and $g\to q\bar q$ splittings, $h=1$.
The \POWHEGBOX and \MGaMC frameworks opt for a different choice of $h$, as discussed in the following.

\subsubsection{Multiplicative matching}
In the \POWHEG method, the first emission is generated  from the real-emission density divided by the underlying-Born density.
If its ordering variable evaluates to $v^2_\star$,
a Sudakov form factor will correctly reproduce the probability of no emission with an ordering variable harder than $v_\star^2$~\cite{Nason:2004rx,Frixione:2007vw}. The generated emission is therefore the hardest with respect to this variable,
and the subsequent shower is restricted
to softer emissions, by setting its starting scale or by vetoing
harder ones.
The assignment of an emission to an FKS sector and the shower veto must use compatible definitions to preserve the intended ordering.

For example, in $pp \to Z g_1 g_2$ the hardest jet must belong to the Born kinematics, so the sector functions should favour the underlying Born $pp \to \tilde Z \tilde g$ obtained by undoing the most singular emission: initial-state emission of $g_1$ or $g_2$, or the splitting $\tilde g \to g_1 g_2$. This preserves the ordering between the underlying-Born branching and the subsequent \POWHEG emission.
Accordingly, for matching to a transverse-momentum-ordered shower, the sector distance should track the transverse momentum of the emission in the soft-collinear limit.

In the \POWHEGBOX, the standard sector distances are~\cite{Frixione:2007vw,Alioli:2010xd}
\begin{equation}
  \label{eq:powheg-sector-distances}
  d_{\{i,k\}} =
  \begin{cases}
    \left[2 E_k^2 (1-\cos \theta_{ik})\right]^p \quad &i \text{ incoming parton,} \\
    \left[2 \frac{E_i^2 E_k^2}{(E_i+E_k)^2} (1-\cos \theta_{ik})\right]^p \quad &i,k \text{ outgoing partons},
  \end{cases}
\end{equation}
where energies and angles are measured in the partonic CM
frame and $p>1$.\footnote{Here we are separating the two ISR sectors, while in \POWHEGBOX they are merged and $2(1-\cos \theta_{ik})\to \sin^2 \theta_{ik}$.}
The $p$-th root of either distance scales as the emitted parton's transverse momentum squared in its soft-collinear limit. For a final-state $g\to gg$ pair, the two orientations are weighted by a function
\begin{equation}
  h_{\rm POWHEG}(E_i,E_k) = \frac{E_i^c}{E_i^c+E_k^c}, \qquad c>0,
\end{equation}
which tends to one when the emitted gluon $k$ becomes soft. In the dijet implementation, the same two-orientation split is applied to $g\to q\bar q$~\cite{Alioli:2010xa,Nason:2013uba}. Although neither daughter has a soft-fermion singularity, this split lets the sector distance follow the transverse-momentum ordering variable in either orientation. Without it, an asymmetric transverse scale under exchange of the daughter momenta can produce spikes in matched distributions.

For $V+2$-jet production, the sector weights were further modified using the singularity structure of the projected underlying Born~\cite{Campbell:2013vha}. The modification sums inverse underlying-Born distances over the singular regions compatible with a real region, suppressing real configurations when their underlying-Born projection is singular. This reduces large event weights while preserving the real-emission limits and enforces the correct ordering
  between the underlying-Born and the real emission.

\subsubsection{Additive matching}
In additive matching, as in \MCatNLO~\cite{Frixione:2002ik}, the shower first-emission kernel is subtracted from the real contribution (hard events) and its integral is included with the opposite sign in the Born-kinematics contribution (soft events).
The shower is started from
the real-emission kinematics for the former events and from the
Born-projected kinematics for the latter ones.
Their sum reproduces the NLO cross section upon expansion to first order, while avoiding double counting of emissions generated both by the fixed-order calculation and by the shower.

In \MGaMC~\cite{Alwall:2014hca}, this construction is built on top of
the NLO FKS subtraction of \MadFKS~\cite{Frederix:2009yq}.
Each FKS pair defines a real-to-Born mapping and a set of radiation variables on
which the NLO subtraction term is evaluated, while the shower
kernel for that pair is built from the branching approximation of the
shower to which the calculation is matched, which
depends on that shower's evolution variables and recoil map.
The FKS sector functions play a different role than in
\POWHEG: they only determine how the real and subtraction
contributions are distributed among the singular pairs, and hence
their local cancellation, but they do not select a hardest emission.
In the standard \MGaMC construction, the sector factor
$\mathcal P_{(i,k)}$ multiplies the real contribution and the FKS
subtraction terms, which by construction reproduce the complete soft
and collinear limits of the real matrix element in the sector. The
shower contribution for the pair $(i,k)$ is instead the first-emission
kernel of the shower, which only approximates these limits (for
instance, it does not contain the full eikonal factor with exact
colour correlations), and it is not restricted to the sector in the
same way. As a consequence, outside the region where $(i,k)$ is the singular pair,
the real contribution of the sector is damped by $\mathcal P_{(i,k)}$
while the shower one is not, so they no longer cancel locally,
and the fraction of negative-weight events can increase.
An alternative
partition of the shower kernel using the sector functions is discussed
in Ref.~\cite{Alwall:2014hca}.

For massless partons, the sector functions of \MadFKS are built from
the distance~\cite{Frederix:2009yq}
\begin{equation}
  d_{(i,k)}=\left(\frac{2E_i}{\sqrt{s}}\right)^{a_S}
        \left(\frac{2E_k}{\sqrt{s}}\right)^{a_S}
        \left(1-\cos\theta_{ik}\right)^{b_S},
\end{equation}
where $E_{i,k}$ are the parton energies, $\theta_{ik}$ is their
relative angle and $s$ is the partonic CM energy squared.
The positive exponents $a_S$ and $b_S$ are free parameters; the
fixed-order result is independent of them, while their ratio changes
the distribution of weight among the sectors: $a_S=2b_S$ gives a
transverse-momentum-like ordering and $a_S=b_S$ a virtuality-like
ordering~\cite{Frederix:2009yq}. The matching does not require these
distances to reproduce the shower ordering variable, but their choice
can affect numerical cancellations and the distribution of event
weights.

\section{Failures of the standard FKS subtraction for multiplicative matching}
\label{sec:fks-failures}
In multiplicative matching, the real-emission kinematics is generated
from the underlying Born one through dedicated maps and
with a probability density which depends on the correct real matrix
element~\cite{Nason:2004rx, Frixione:2007vw}.
As discussed in Refs.~\cite{Hamilton:2023dwb, Hoche:2025gsb,
  vanBeekveld:2026vbp},
to preserve the logarithmic accuracy of the parton shower,
the organisation of the real phase space in
the underlying NLO calculation must follow the one of the parton
shower.
This is particularly important if one wants to perform multi-jet
merging or NNLO matching and handle Born events that might already
contain a soft or collinear emission.
In this case, the map must act as one parton shower step on an event
that already contains one emission.
This happens for example in the multi-scale improved NLO
(\MiNLO)~\cite{Hamilton:2012np, Hamilton:2012rf},
\MiNNLOps~\cite{Monni:2019whf} and \GENEVA~\cite{Alioli:2012fc,
  Alioli:2013hqa} methods, which rely on NLO calculations for the Born
process with an extra emission using the FKS subtraction.

The map must then satisfy the same requirement as a
logarithmically accurate shower~\cite{Dasgupta:2018nvj,
  Dasgupta:2020fwr}: a soft emission must neither change the
kinematics of an earlier soft emission widely separated from it in
rapidity, nor have its own variables depend on that emission.

For a global observable $O$, let $\Sigma(O_{\rm cut})$ denote the
cumulative cross section for events with $O<O_{\rm cut}$. In the limit
$O_{\rm cut}\ll\mu_H$, where $\mu_H$ is the hard scale of the process,
its logarithm has the following expansion with $L=\ln(\mu_H/O_{\rm cut})$
\begin{equation}
  \ln\Sigma = L\,g_1(\alpha_s L) + g_2(\alpha_s L) + \mathcal{O}(\alpha_s^n L^{n-1}) +\mathcal{O}(e^{-L}),
  \label{eq:nll-counting}
\end{equation}
where the omitted terms are power suppressed or of
next-to-next-to-leading-logarithmic (NNLL) order. This counting
assumes $\alpha_s L = \mathcal{O}(1)$.  Therefore, if the NLO matching procedure
introduces  spurious terms  $\alpha_s^n L^n$, the NLL accuracy of the prediction for $\ln\Sigma$
would be violated.

To test whether a mapping can be used in an NLL shower, we consider the
emissions of two gluons $g_1$ and $g_2$, with momenta $k_1$ and $k_2$
from a Born hard event.
The two emissions are described by the ordering
variables~\eqref{eq:vgeneric} $v_1$ and $v_2$.
For our NLL accuracy tests, we will consider the case in which $v_2
\lesssim v_1$, but the two emissions are largely separated in
rapidity.
Colour coherence ensures that the two emissions are independent of
each other, so
\begin{enumerate}
  \item a soft emission $g_1$ should not be modified through recoil after the generation of another soft
    emission $g_2$ widely separated in rapidity;
  \item the ordering variable $v_2$ for a soft emission $g_2$ should
    not depend on the kinematics of an earlier soft or collinear
    emission $g_1$.
\end{enumerate}
Recoil changes whether an event passes the cut only if it shifts the
observable across the observable boundary. Likewise, a finite shift in $\ln
v_2$ can change the ordering only for emissions near $v_2=v_1$.
In both cases, if this happens over an interval of order $L$ for the rapidity $\eta_2$ of $g_2$, the integral over $\eta_2$ gives one logarithmic enhancement.
A second logarithm can come from the integration over the rapidity of a soft $g_1$ (recoil effect of Sec.~\ref{sec:fks-failures-recoil}), or over the transverse momentum of a hard-collinear $g_1$ ($\ln v_2$ change of Sec.~\ref{sec:fks-failures-frame}).
If the mismatch survives the real--virtual
cancellation for the observable under study, it can generate
a spurious $\alpha_s^2L^2$ term and spoil NLL accuracy.
Appendix~\ref{app:recoil-laws} derives the recoil shifts and discusses
their logarithmic scaling, while Appendix~\ref{app:plain-beta}
computes the $\alpha_s^2L^2$ coefficient deriving from a shift in the ordering variable due to an earlier hard-collinear emission.

\subsection{Local recoil with transverse-momentum ordering}
\label{sec:fks-failures-recoil}
We first test whether a radiation generated according to
the \Standard FKS map preserves the momentum of
an earlier emission when the two are widely separated in
rapidity. We use transverse-momentum ordering ($\beta=0$) and the
standard sector functions of Sec.~\ref{sec:sector-functions}.

We consider $q\bar q\to Z$ as the Born process, fixing without loss of generality $y_Z=0$ and
$m_Z=\sqrt{S}\,e^{-4}$.
\begin{figure}[!tb]
  \centering
  % Generated in code/dev_test/nll_map/runs-paper (make_all.sh),
  % commands in
  % runs-paper/log/lund_contours_dy_plain_x00183156_beta0_gap6_yeff2_no-sat_sect-smooth_Escheme_no-colour.cmnd:
  % cmd: build-paper/bin/test_nll_lund_contours_DY --map plain
  % --beta 0 --yeff two --eta1-gap 6 --rec e_scheme --colour off
  % --x0 0.0183156 cmd: ./lund_contours_paper.py
  % runs-paper/dat/lund_contours_dy_plain_x0.0183156_beta0.0_yeff2_gap6.0.dat
  % --fig-dir runs-paper/pdf --cmd-dir runs-paper/log
  % --driver-cmd 'build-paper/bin/test_nll_lund_contours_DY
  % --map plain --beta 0 --yeff two --eta1-gap 6 --rec e_scheme
  % --colour off --x0 0.0183156' --xlim -20 20
  \includegraphics[width=\linewidth]{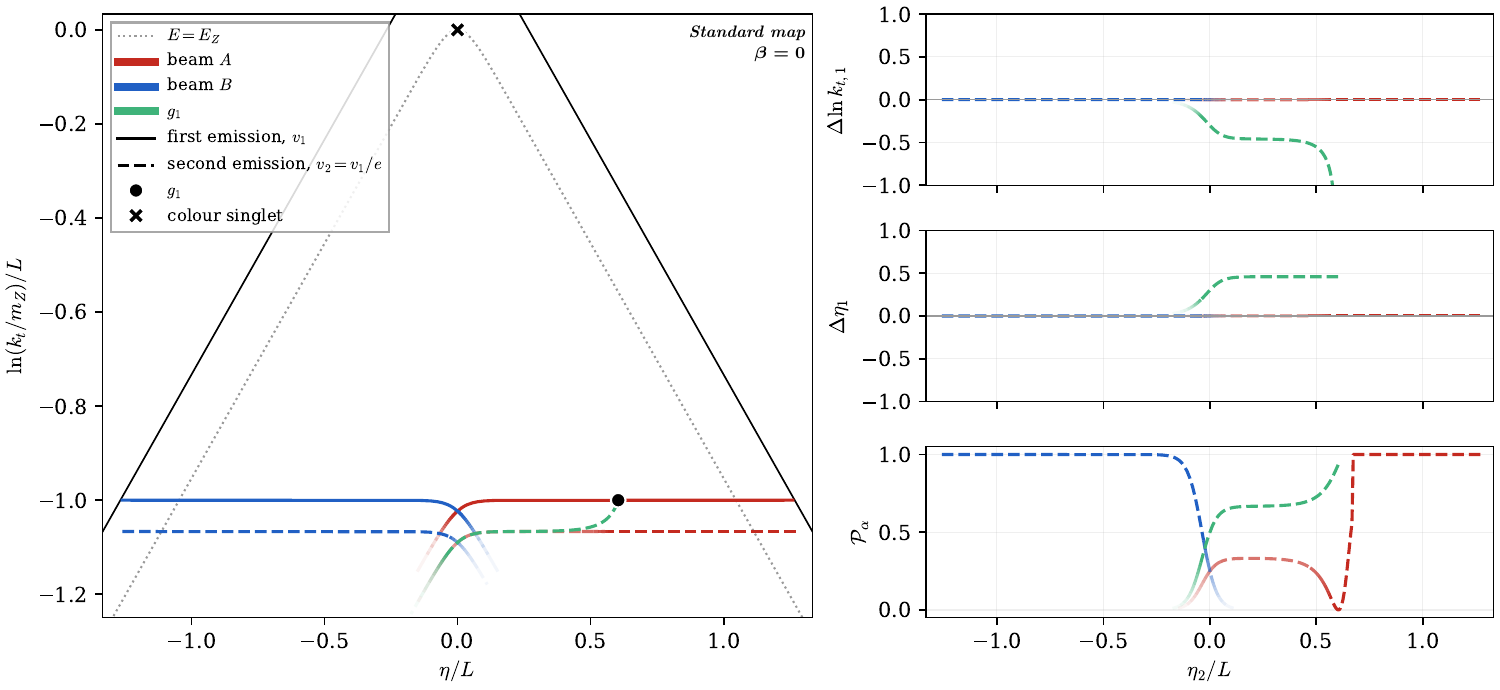}
  \caption{Two successive emissions in $q\bar q\to Z$ with the
    \Standard FKS map and transverse-momentum ordering ($\beta=0$).
    The Lund-plane axes are $\eta/L$ and $\ln(k_t/m_Z)/L$. \emph{Left
    panel.} The solid coloured curves show the first-emission contour
    $\ln(v_1/m_Z)=-L=-15$. The black dot marks the chosen first
    emission at $\tilde\eta_1=0.6L$. The dashed curves show the
    second-emission contour $v_2=v_1/e$ for that configuration. Red
    and blue denote emission from beams $A$ and $B$, respectively, and
    green denotes emission from the first gluon.  The cross marks the
    colour singlet, the solid black curve bounds the phase space, and
    the dotted curve marks emissions with energy $m_Z$.  The curve
    opacity represents the product of the sector function,
    real-emission phase-space factor and squared matrix element,
    relative to the soft-collinear density $\alpha_s C_F/\pi^2$.
    \emph{Right panels.} The changes in $\ln k_{t,1}$ and $\eta_1$
    after the second emission (top and middle), and the sector weight
    ${\cal P}_\alpha$ for the emitter of $g_2$ (bottom), are shown as
    functions of $\eta_2/L$.}
  \label{fig:standard-recoil}
\end{figure}
The Lund plane~\cite{Andersson:1988gp} represents an emission by its
rapidity $\eta$ and logarithmic transverse momentum
$\ln(k_t/m_Z)$.
The left panel of Fig.~\ref{fig:standard-recoil} shows
these coordinates on the horizontal and vertical axes, respectively.  The solid red and blue curves show the
first-emission contour $\ln(v_1/m_Z)=-L$ for emissions from beams $A$
and $B$, respectively, with $L=15$.
Note that the ordering variable is $v^2=\kappa_t^2= y\xi^2 Q^2/2 $, and coincides with the physical $k_t^2$ for collinear and soft-collinear emissions.
We fix the first emission $\tilde
g_1$ at $\tilde\eta_1=0.6L$, marked by the black dot.  We then
generate $g_2$ from each candidate emitter at $v_2=v_1/e$ and
$\phi_2=\tilde\phi_1$, varying its rapidity. The dashed curves show
the resulting second-emission contours, with red and blue again
referring to the emission from the two beams and green to the emission from $\tilde g_1$.
We denote the first gluon after recoil by $g_1$.  The solid
black curve bounds the kinematically-allowed phase space, the dotted curve marks emissions
with energy $m_Z$, and the cross marks the colour singlet. The contour
weight, encoded in the curve opacity, corresponds to the product of the sector function, the
real-emission phase-space factor and the squared matrix element, relative to the
  soft-collinear density $\alpha_s C_F/\pi^2$.

The right panels show that $g_1$ is essentially unchanged when $g_2$
is emitted from either beam, as derived in
App.~\ref{app:recoil-beam}. However, when $g_2$ is emitted from the first
gluon, a local recoil, as the one employed in \Standard FKS maps (see Sec~\ref{sec:standard-fks-mappings-fsr}),
makes the latter gluon absorb the transverse
momentum of $g_2$. For the aligned-azimuth configuration used in the figure,
$k_{t,1}=\widetilde k_{t,1}-k_{t,2}$ at leading power, giving
\begin{equation}
  \Delta \ln{k_{t,1}}
  \equiv
  \ln\frac{k_{t,1}}{\widetilde k_{t,1}}
    \simeq \ln\!\left(1-\frac{v_2}{v_1}\right) \simeq -0.46.
\end{equation}
At large rapidity separation, the rapidity shift $\Delta\eta_1$ is
approximately equal and opposite to this logarithmic shift. Note that the shifts
depend on the relative azimuth and generally remain finite at large
separation (App.~\ref{app:recoil-g1-local}).

To isolate the recoil effect at $\mathcal{O}(\alpha_s^2)$, we compare
the cumulative cross section with and without recoil on the first
gluon,
\begin{equation}
  \delta\Sigma_{\rm rec}
    = \Sigma(g_1,g_2) - \Sigma(\tilde g_1,g_2),
  \label{eq:delta-sigma-recoil}
\end{equation}
where the second term uses the momentum of the first gluon before
recoil.  At fixed $v_2/v_1\lesssim 1$, the shifts persist over a range
in $\eta_2$ that grows with $L$ (App.~\ref{app:recoil-laws}). For an
observable sensitive to the recoil, this range supplies one logarithm
and the rapidity integration of the first soft gluon supplies the
other. The
recoil can therefore generate a spurious $\mathcal{O}(\alpha_s^2L^2)$
contribution.

\subsection{\texorpdfstring{$\beta>0$}{beta>0} ordering and frame dependence}
\label{sec:fks-failures-frame}
The recoil problem discussed in Sec.~\ref{sec:fks-failures-recoil} is
suppressed by choosing $\beta>0$ in Eq.~\eqref{eq:vgeneric}. With this
ordering, the transverse momentum of the second emission decreases at
large rapidity separation along a fixed ordering
contour~\cite{Dasgupta:2020fwr}. We first illustrate this suppression
and then examine the dependence of the ordering variable on the
reference frame.
In terms of the FKS variables $\xi$ and $y$, one defines
\begin{equation}
  v^2_{\beta} \equiv \frac{\xi^2 Q^2_{\rm ref}}{2^{1+\beta}} y^{1+\beta}.
  \label{eq:vbetasimple}
\end{equation}
\begin{figure}[!tb]
  \centering
  % Generated in code/dev_test/nll_map/runs-paper (make_all.sh),
  % commands in
  % runs-paper/log/lund_contours_dy_plain_x00183156_beta05_gap4_yeff2_no-sat_sect-smooth_Escheme_no-colour.cmnd:
  % cmd: build-paper/bin/test_nll_lund_contours_DY --map plain --beta
  % 0.5 --yeff two --eta1-gap 4 --rec e_scheme --colour off --x0
  % 0.0183156 cmd: ./lund_contours_paper.py
  % runs-paper/dat/lund_contours_dy_plain_x0.0183156_beta0.5_yeff2_gap4.0.dat
  % --fig-dir runs-paper/pdf --cmd-dir runs-paper/log --driver-cmd
  % 'build-paper/bin/test_nll_lund_contours_DY --map plain --beta 0.5
  % --yeff two --eta1-gap 4 --rec e_scheme --colour off --x0
  % 0.0183156'
  \includegraphics[width=\linewidth]{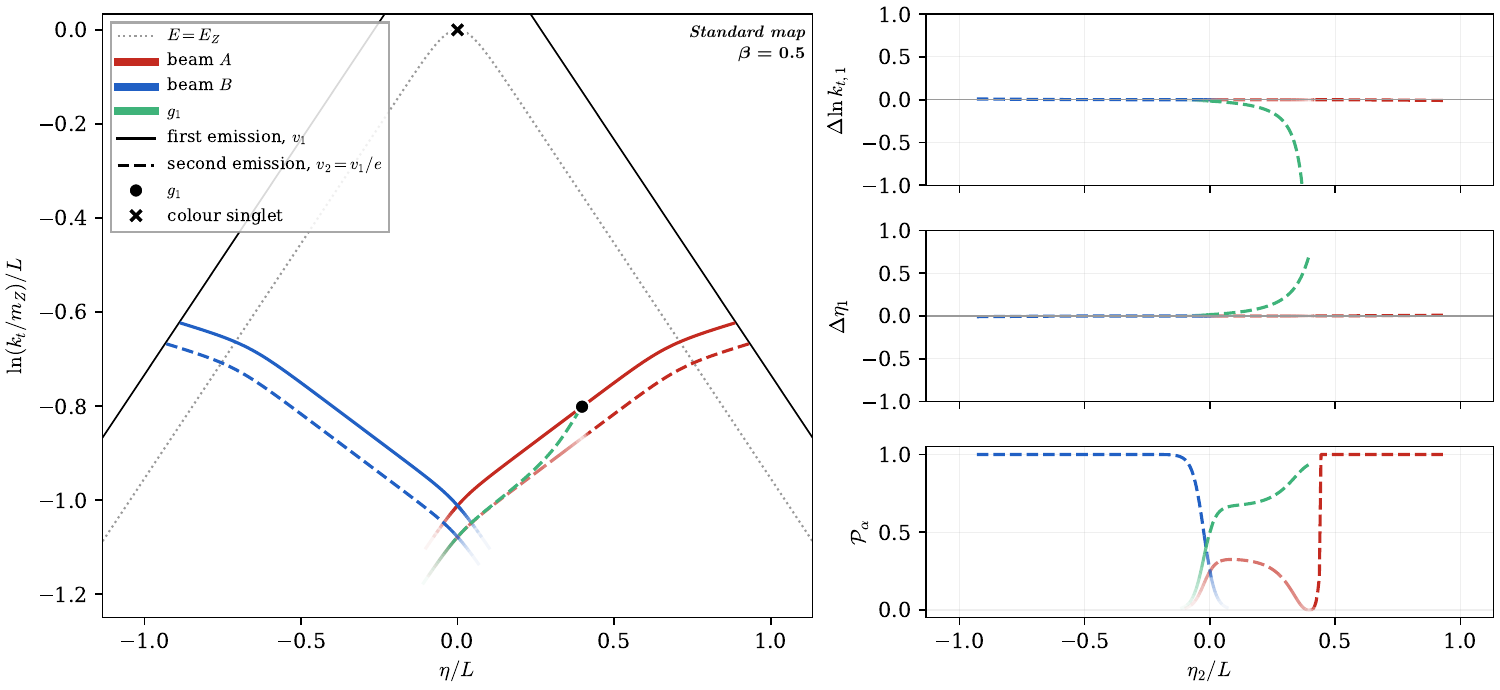}
  \caption{Same as Fig.~\ref{fig:standard-recoil}, for $\beta=1/2$,
    with $g_1$ on the contour $\ln(v_1/m_Z)=-L$ at rapidity
    $\eta_1=0.4\,L$, and $L=15$.}
  \label{fig:standard-frame-contours}
\end{figure}
Figure~\ref{fig:standard-frame-contours} repeats the recoil test of
Sec.~\ref{sec:fks-failures-recoil} with $\beta=1/2$:
$\Delta\ln k_{t,1}$ and $\Delta\eta_1$ become negligible for $\eta_2-\eta_1|\gg1$.

However, the recoil test does not investigate change in $\ln v_2$ induced by an earlier radiation which modifies the frame where the FKS variables are defined.
In hadronic collisions, a soft $g_1$ boosts the partonic CM frame by a
power-suppressed amount, whereas a hard-collinear radiation $g_1$
off beam $A$, with momentum fraction $1-z=\mathcal{O}(1)$,
changes the rapidity of the system by $\Delta Y=\tfrac12\ln(1/z)$
(Sec.~\ref{sec:standard-fks-map}), which stays finite as
$k_{t,1}\to0$.
Since the \Standard map preserves the rapidity of the colour singlet, we can
measure $\eta_2$ in the fixed frame where the colour singlet has zero
rapidity, while the partonic CM frame defined by $\Qref$ is boosted by the first emission.
For a second emission of fixed momentum, let $v_2'$ and $v_2$ be the
ordering variable evaluated in the partonic CM frame with and without the emission of $g_1$, respectively. In absence of $g_1$, this frame coincides with the
colour-singlet frame. In the soft-collinear limit and for
$|\eta_2|\gg\Delta Y$,
\begin{equation}
  \Delta_2\equiv\ln\frac{v_2'}{v_2}=\beta\,\Delta Y\,\mathrm{sign}(\eta_2),
\end{equation}
which we derive in App.~\ref{app:plain-beta}.
\begin{figure}[tb!]
  \centering
  % Generated in code/dev_test/nll_map/runs-paper (make_frame.sh),
  % commands in runs-paper/log/frame_dy_plain_beta1.cmnd: cmd: (in
  % runs-paper) ./make_frame.sh (8 parallel seeds of 15M events) cmd:
  % = build-paper/bin/test_nll_frame_DY --mode mc --map plain --beta 1
  % --z 0.2|0.5|0.8 --bminus 1 --bplus 2 --emitter1 A --n 15000000
  % --seed 1..8 cmd: (controls at z=0.5: --bplus 1 --emitter1 A, and
  % --bplus 2 --emitter1 B; probe: --mode probe --z 0.5) cmd: (in
  % runs-paper/frame) ../../frame_paper.py --beta 1 --out
  % ../pdf/frame_dy_plain_beta1.pdf
  \includegraphics[width=.56\linewidth,trim=0 0 361bp
    0,clip]{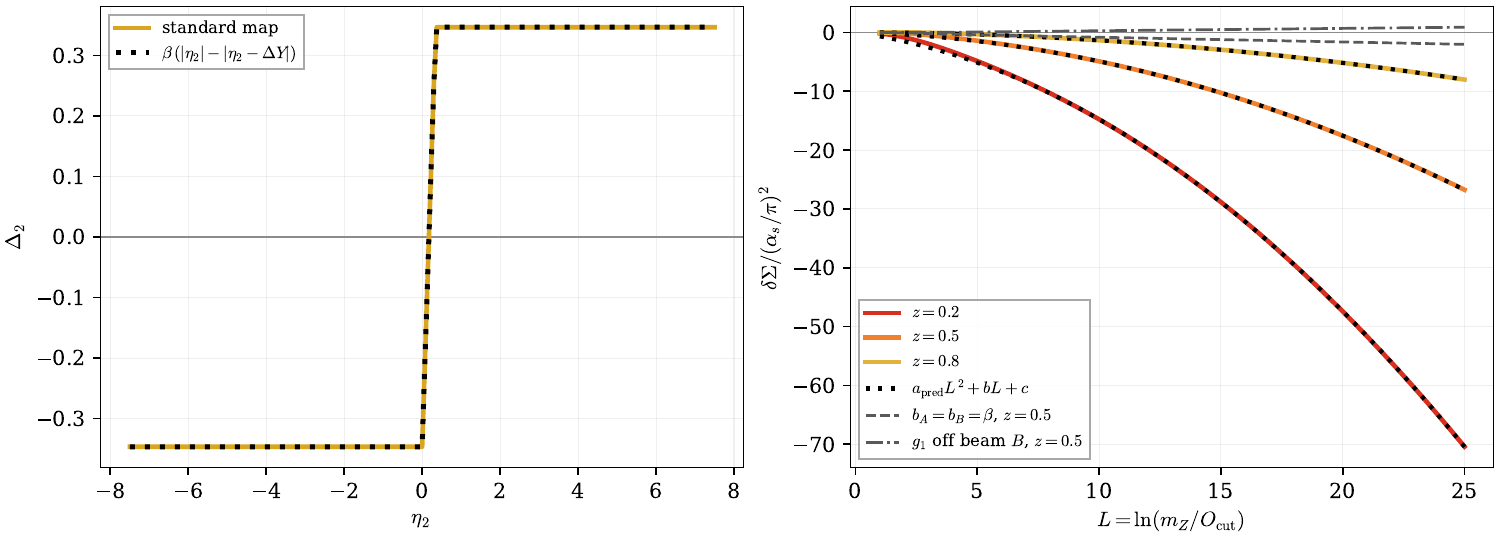}
  \caption{Frame effect with $\beta=1$.  Shift $\Delta_2$ of the
    ordering variable of an emission $g_2$ of fixed momentum after a
    hard-collinear emission $g_1$ off beam $A$ with $z=1/2$, against
    the rapidity of $g_2$ in the frame where the colour singlet has
    zero rapidity, compared with $\beta(|\eta_2|-|\eta_2-\Delta Y|)$.}
  \label{fig:standard-frame-shift}
\end{figure}
Figure~\ref{fig:standard-frame-shift} shows that this shift is ${\cal
  O}(1)$ and approaches opposite constants in the two hemispheres at
large $|\eta_2|$.
The ordering condition $v_2'<v_1$ of the \Standard map differs from the
condition $v_2<v_1$ of an independent emission within a band of width
$\beta\Delta Y$ around the contour $v_2=v_1$ that extends over a
rapidity range of order $L$. Combined with the collinear logarithm of
$g_1$, this can lead to a spurious $\alpha_s^2L^2$ term.
To isolate the frame effect, we compare two calculations of the
$\mathcal{O}(\alpha_s^2)$ cumulative distribution,
\begin{equation}
  \delta\Sigma_{\rm frame}
    = \Sigma(g_1,g_2;v_2') - \Sigma(g_1,g_2;v_2).
    \label{eq:delta-sigma-frame}
\end{equation}
The two terms evaluate the ordering variable with and without the
  emission of $g_1$, respectively, but keep the kinematics fixed.

\begin{figure}[!tb]
 \centering
 \includegraphics[width=.84\linewidth]{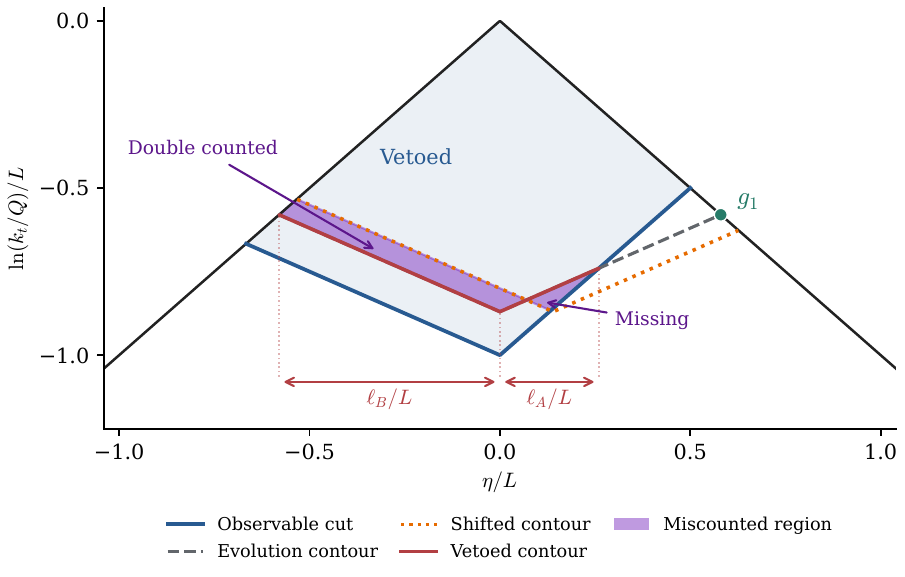}
 \caption{Lund plane for $b_B=\beta$, $b_A=2\beta$. The
   black lines mark the phase-space boundary and the blue lines
   the observable cut; the light blue region is vetoed. The green
   point denotes the accepted hard-collinear emission $g_1$. The
   dashed grey and dotted orange lines are the contours $v_2=v_1$ and
   $v_2'=v_1$, respectively. The red part of the unshifted contour
   lies in the vetoed region, with rapidity lengths $\ell_B$ and
   $\ell_A$. The purple region between the contours is
   miscounted, with opposite contributions on either side.}
 \label{fig:geometry}
\end{figure}

We now show that one can construct observables for which $\delta\Sigma_{\rm frame}$
can contain spurious NLL contributions.
We consider an asymmetric version of the maximum Lund-tree shape of
Ref.~\cite{vanBeekveld:2025zjh}.
For $|\eta_2-\eta_1|\gg 1$, we have
\begin{equation}
  O(\{k_i\})=\max_i O(k_i), \qquad \mbox{with }O(k_i) = k_{t,i}\left[e^{-b_A|\eta_i|}\,
    \Theta(\eta_i)+e^{-b_B|\eta_i|}\, \Theta(-\eta_i)\right],
  \label{eq:nll-observables}
\end{equation}
where $b_{A,B}$ are free parameters that satisfy $0 < b_B \le \beta < b_A$.
If we consider a large rapidity separation, one can factorise the measure as
\begin{equation}
  \Theta(O_{\rm cut } - O(k_1,k_2)) = \Theta(O_{\rm cut } -
  O(k_1))\Theta(O_{\rm cut } - O(k_2)).
\end{equation}
Starting from this, appendix~\ref{app:plain-beta} shows that $\delta\Sigma_{\rm frame}$
  does not vanish only when
  a hard-collinear emission $g_1$ falls in the acceptance region of the Lund plane
  (namely passing the observable cut with $O(k_1)<O_{\rm cut}$) and is followed by
  a second emission $g_2$ inside the vetoed region (i.e. $O(k_2)>O_{\rm cut}$). The two
hemispheres contribute with opposite signs, weighted by the rapidity
lengths of the vetoed parts of the contour $v_2=v_1$. These lengths
are equal for a symmetric observable, so the contributions cancel at
NLL. However, by choosing $b_A\neq b_B$, the frame
effect becomes manifest, with unequal vetoed lengths, as
illustrated in Figure~\ref{fig:geometry}.
The exponent $\beta$ of the ordering variable and the exponents
$b_A$ and $b_B$ of the observable are chosen independently.

For $b_B=\beta$ and $b_A=2\beta$, the derivation in
App.~\ref{app:plain-beta} gives, for a gluon emission off a quark from beam $A$
\begin{equation}
  \delta\ln\Sigma=-\left(\frac{\alpha_s}{\pi}\right)^2
  \frac{C_F\,\beta^2L^2}{2(1+\beta)^2(1+2\beta)} \int_{x_A}^1
  dz\,P_{qq}^{\rm real}(z)\,
  \frac{f_q(x_A/z)}{z\,f_q(x_A)}\,\ln\frac1z
  +\mathcal{O}(\alpha_s^2L),
  \label{eq:delta-ln-sigma-frame}
\end{equation}
which is non-zero for every $\beta>0$.
\begin{figure}[tb!]
  \centering \includegraphics[width=.56\linewidth,trim=359bp 0 0
    0,clip]{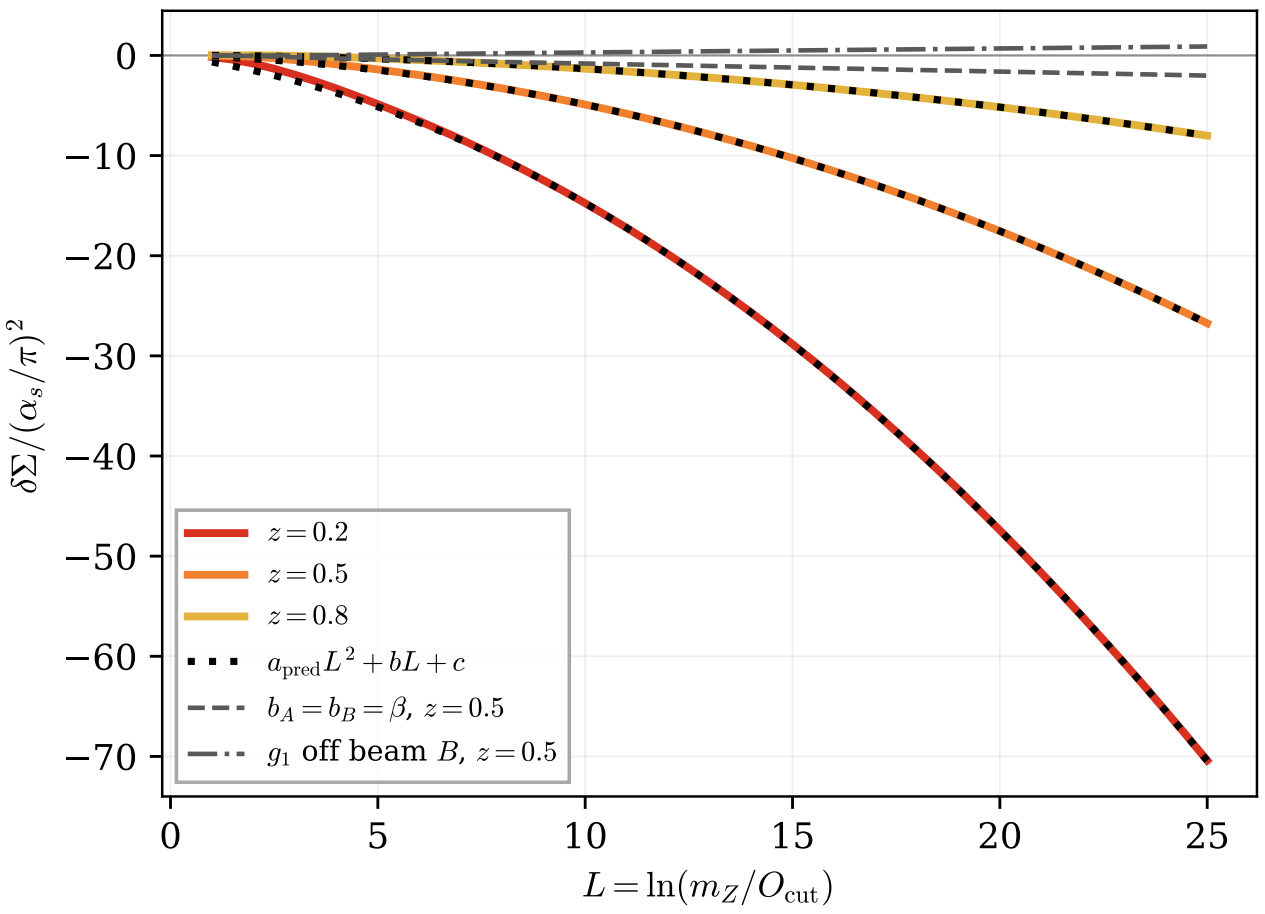}
  \caption{Numerical check of the frame contribution for $\beta=1$.
    $\delta\Sigma_{\rm frame}$ of Eq.~\eqref{eq:delta-sigma-frame} for
    the observable of Eq.~\eqref{eq:nll-observables} with
    $b_B=\beta$, $b_A=2\beta$, at fixed $z$, with the band
    giving the statistical error; the dotted lines are $aL^2+bL+c$
    with $a$ from Eq.~\eqref{eq:delta-ln-sigma-frame} and $b$, $c$ fitted.  The grey
    lines are the symmetric observable $b_A=b_B=\beta$ (dashed) and
    $g_1$ off beam $B$ (dash-dotted), which have no $L^2$ term.}
  \label{fig:standard-frame-check}
\end{figure}
We checked this coefficient numerically (Fig.~\ref{fig:standard-frame-check}).
The check uses the \Standard FKS map at fixed $z$, without PDFs,
and fits $\delta\Sigma/(\alpha_s/\pi)^2=aL^2+bL+c$ for
$10\leq L\leq25$.
For $\beta=1$ and $z=1/2$ we find $a=-0.03853(13)$, against the analytic expectation\footnote{
This is what our numerical check does: $g_1$ is generated at the single value $z=z_0$ with unit weight, which corresponds to the replacement
\[
  dz\,P^{\rm real}_{qq}(z)\,\frac{f_q(x_A/z)}{z\,f_q(x_A)}\ \longrightarrow\ \delta\big(z-z_0\big)\,dz
\]
in Eq.~\eqref{eq:delta-ln-sigma-frame}, so that the $z$ integral reduces to $\ln 2$, for the choice $z_0=1/2$.
Since the $z$ weight is independent of $L$, this choice only changes the coefficient of the $L^2$ term, not the logarithmic structure.}
$a_{\rm pred} = -C_F\ln2/24=-0.03851$.
As a further consistency check for our tests, we observe that the
coefficient vanishes within errors for the symmetric observable
$b_A=b_B$ (dashed grey line in Fig.~\ref{fig:standard-frame-check})
and for $g_1$ emitted off beam $B$ (dash-dotted grey line), where
$g_1$ does not pass the observable cut $O_{\rm cut}$.

\subsection{Colour flow and sector partition}
\label{sec:fks-failures-colour}

The lower-right panels of Figs.~\ref{fig:standard-recoil}
and~\ref{fig:standard-frame-contours} show another source of NLL
accuracy violation: the standard sector functions are colour-blind.
By giving different weights to singular regions through distances $d_{\{i,k\}}$
such as those in Eq.~\eqref{eq:powheg-sector-distances}, they effectively
select the emitter of a radiated parton $g_2$ on the basis of kinematic
criteria alone, while the colour structure of the real amplitude
might prefer a specific colour assignment. This is particularly
relevant when an event is passed to a dipole shower, which needs the list of
colour-connected partons as a starting point for its evolution.

Let us consider our $q\bar q\to Z$ process, with the quark $q$ at positive rapidity, in
a configuration where $0<\eta_2<\eta_1$ with $\eta_1\gg0$,
independently of the chosen $\beta$ value.
The two smallest distances are then comparable,
$d_{\{q,g_2\}}\approx d_{\{g_1,g_2\}}$, while all the others are
parametrically larger. Hence $g_2$, which is softer than $g_1$ in this
rapidity range, is identified as the emitted parton, and the emitter
can be either the quark beam or $g_1$, with comparable weights,
although the two choices correspond to different colour flows.

\begin{figure}[t!]
\includegraphics[width=\textwidth]{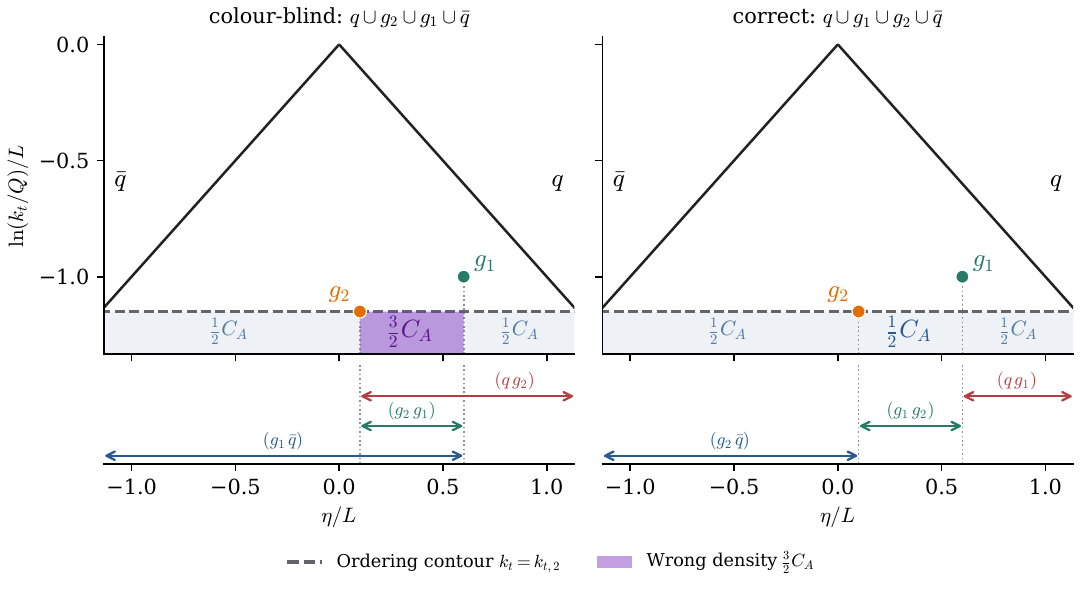}
\caption{Emission density below the ordering contour of $g_2$ in
  $q\bar q\to Z$, with $g_1$ collinear to $q$ and $g_2$ softer and
  more central, in units of $L$ as in Fig.~\ref{fig:standard-recoil}.
  {\it Left}: colour flow $q\cup g_2\cup g_1\cup\bar q$ selected when
  the sector functions assign $g_2$ to $q$; the dipoles $(q\,g_2)$,
  $(g_2\,g_1)$ and $(g_1\,\bar q)$ overlap between $\eta_2$ and
  $\eta_1$, where the density is $\tfrac32C_A$.  {\it Right}: colour
  flow of the event $q\cup g_1\cup g_2\cup\bar q$, whose dipoles tile
  the rapidity axis with density $\tfrac12C_A$.}
\label{fig:colour_blind_sectors}
\end{figure}

When interfacing an NLO calculation to a dipole shower via multiplicative matching, the colour flow
of the real event is typically inferred from the splitting applied to the Born
event. For the event with just one gluon there is only one
possibility, $q\cup g_1\cup\bar q$, where $\cup$ denotes a colour
connection in the large-$N_c$ limit. In the rapidity range considered in our example,
the leading-colour real amplitude favours the radiation of $g_2$ from the dipole
$(g_1\,\bar q)$, whose rapidity range contains $\eta_2$, giving the colour structure
$q\cup g_1\cup g_2\cup\bar q$. If instead $g_2$ is emitted from $q$,
the dipole $(q\,g_1)$ is split and we obtain
$q\cup g_2\cup g_1\cup\bar q$, a colour assignment that is suppressed in
the real amplitude. When the shower radiates from the dipoles
$(q\,g_2)$, $(g_2\,g_1)$ and $(g_1\,\bar q)$, since they all cover the
rapidity range between $\eta_2$ and $\eta_1$, it overpopulates this region
with a density $\tfrac32C_A$ instead of $\tfrac12C_A$, as illustrated
in Fig.~\ref{fig:colour_blind_sectors}. Although the area in that
figure may suggest a leading-logarithmic (LL) violation, the effect starts only at
$\mathcal O(\alpha_s^3L^3)$ and is an NLL violation. Indeed,
an amplitude-suppressed colour assignment can arise if
$g_1$ and $g_2$ are emitted at large angles
and with a sufficient rapidity separation, but one also needs a
third emission, radiated by the shower from the wrongly connected
dipoles and with $k_t$ commensurate with those of $g_1$ and $g_2$, to actually generate these spurious terms in an IR-safe observable.

A related issue arises even when $g_1$ is correctly chosen as the
emitter of $g_2$. The splitting then admits two colour assignments,
which should be sampled according to their relative weights in the
leading-colour decomposition of the real squared matrix element.
Choosing them with equal probability, as in the \POWHEGBOX and \MGaMC
prescriptions for this splitting, discards this information.

\subsection{Requirements for recoil-safe maps and colour-aware sector functions}\label{sec:fks-failures-summary}
The preceding sections identify three requirements for preserving NLL
accuracy in multiplicative matching. For a given ordering variable
(D), the recoil prescription (A) and the reference frame (C) must
satisfy the conditions below. The sector functions must also respect
the ordering variable and the leading-colour flow.
\begin{itemize}
\item[(i)] \emph{Recoil, property} (A). An emission $g_2$ must not
  change the momentum of an earlier emission $g_1$ widely separated
  from it in rapidity: at fixed $v_2/v_1$, $\Delta\ln k_{t,1}$ and
  $\Delta\eta_1$ must vanish for $|\eta_1-\eta_2|\to\infty$.
  The local recoil of the \Standard map satisfies this condition only
  for $\beta>0$, where $k_{t,2}/k_{t,1}$ falls with the rapidity
  separation along the ordering contour.
\item[(ii)] \emph{Frame, property} (C). At fixed momentum $k_2$, the
  ordering variable must satisfy $v_2'/v_2\to1$ in the collinear
  limit of the earlier emission $g_1$. For $\beta=0$, this condition
  is automatic for the longitudinal boosts considered here, since
  $k_t$ is invariant under them.
\item[(iii)] \emph{Sector partition}. The sector functions select the
  emitter of the \POWHEG emission, hence the colour dipoles from which
  the shower starts.
  In the strongly ordered limit, the underlying-Born projection should
  undo the branching with the smallest $v$. For a soft gluon, the
  sector weights should suppress emitter assignments that are
  incompatible with the leading-colour flow
  (Sec.~\ref{sec:fks-failures-colour}).
\end{itemize}
Conditions (i) and (ii) remove the $\alpha_s^2L^2$ terms of
$\delta\Sigma_{\rm recoil}$, which we tested by looking at the $\Delta\ln k_{t,1}$ and $\Delta\eta_1$
displacements,
and of $\delta\Sigma_{\rm frame}$, respectively.
Condition (iii) only concerns the partition of the real-emission phase
space: since the sector functions sum to one, it leaves the NLO cross
section unchanged, but it fixes which emitter, and hence which colour
dipoles, is passed to the shower by the matched event.

If these conditions are met, the map acts as one step of an
NLL-accurate shower and the matching procedure preserves the NLL
accuracy of the shower it is combined with.
In Sec.~\ref{sec:new-maps} we construct two maps that satisfy (i) and
(ii).
Both measure the radiation variables in the beam frame,
$\Qref=P_A+P_B$, the sum of the beam momenta, which satisfies (ii) for
every $\beta$.
The \GlobalKt map preserves the Born direction of the emitter after
the splitting and distributes the transverse recoil of $g_2$ over the
rest of the event. It satisfies (i) for every $\beta\geq0$.
The \LocalKt map keeps the local recoil of the \Standard map, and
satisfies (i) for $\beta>0$.
Condition (iii) is addressed by the kinematically- and colour-improved
sector functions of Secs.~\ref{sec:new-kin-sectors}
and~\ref{sec:colour-sectors}.

\section{New recoil-safe mappings}
\label{sec:new-maps}
In this section we introduce new variants of the FKS mappings and we
summarise the one used in the
\powhegbox{}~\cite{Frixione:2007vw, Buonocore:2017lry}.

The new mappings will probe the singularity of an event using energy
and angle variables measured in the beam frame.
We will consider two map variants: one in which the emitter direction is unchanged by an emission
and one in which the spectator direction is unchanged.
We dub the first variant \GlobalKt, because the transverse momentum is shared globally with the rest of the final state,
and the second one \LocalKt, since the transverse momentum is absorbed by the emitter.
The \LocalKt{} map and the \Standard FKS one coincide, but they differ in the definition of the $\xi, y, \phi$ radiation variables.

The mappings take an underlying Born configuration
$\widetilde{\bm{\Phi}}_n$ and a set of radiation variables to a
real-emission configuration $\bm{\Phi}_{n+1}$.
Boldface indicates that the phase space includes the incoming parton momentum
fractions $x_A$ and $x_B$. At fixed $x_A$ and $x_B$, the incoming parton
momenta are $x_A P_A$ and $x_B P_B$, where $P_A$ and $P_B$ are the hadron
momenta. The phase-space measures are
\begin{equation}
  \begin{aligned}
    \mathd\bm{\Phi}_m &= \mathd x_A\,\mathd x_B\,\mathd\Phi_m,\\
    \mathd\Phi_m &=
      (2\pi)^4 \delta^{(4)}\!\left(x_A P_A + x_B P_B - \sum_{i=1}^m p_i\right)
      \prod_{i=1}^{m}
      \frac{\mathd^4 p_i}{(2\pi)^3}\,\delta_+(p_i^2-m_i^2),
  \end{aligned}
\end{equation}
where $p_i$ and $m_i$ are the momentum and mass of final-state particle $i$,
and $\delta_+$ restricts $p_i$ to the positive-energy mass shell.

\subsection{FSR mappings}\label{sec:general-mapping-features-fsr}

For FSR, both mappings preserve the incoming parton
momenta, $\widetilde{p}_A=p_A$ and $\widetilde{p}_B=p_B$.
At fixed $x_A$ and $x_B$, the radiation variables therefore specify how the
Born final state $\widetilde{\Phi}_n$ is mapped to the real-emission final
state $\Phi_{n+1}$.
We denote by $\rpk$ the momentum of the emitted parton,
with $\tpi$ the momentum of the Born pre-branching emitter, 
$\rpi$ its post-branching value, and with $\tpj$ ($\rpj$) the momentum of the pre-branching (post-branching) recoiler, which in general 
comprises all particles not directly involved in the emission,
i.e.~$\tpj = p_A + p_B - \tpi$
and $p_j = p_A + p_B - \rpi - \rpk$. 

We parametrise the splitting kinematics in a Sudakov basis consisting of
two light-like reference vectors $(\li,\,\lj)$ and two space-like
vectors $(\nperppo,\,\nperppt)$. We fix the reference vectors as follows.
\begin{itemize}
\item[(a)] Their sum is the total momentum,
  $\li+\lj=\tpi+\tpj\equiv\ptot$, so that
  $2\li\cdot\lj=\ptot^2=\widetilde{s}$, where $\widetilde{s}$ is the (Born) partonic CM energy squared.
\item[(b)] In the rest frame of $\ptot$, $\vec{\ell}_i$ points in the
  same direction as $\vec{\widetilde{p}}_i$.
\end{itemize}
A pair $(\li,\,\lj)$ fulfilling the above requirements can be constructed
starting from the Born momenta $\tpi$ and $\tpj$. We introduce
the normalised invariants
$\rhoi\equiv \tpi^2/\widetilde{s}$ and $\rhoj\equiv \tpj^2/\widetilde{s}$,
such that the physical Born region is defined by
$\sqrt{\rhoi}+\sqrt{\rhoj}\leq 1$. Then we can write
\begin{align}
  \label{eq:lightlike_vectors}
  \li=c_i\tpi+(1-c_j)\tpj\,,\quad\quad
  \lj=(1-c_i)\tpi+c_j\tpj\,.
\end{align}
By requiring $\li$ and $\lj$ to be massless, and imposing property (b), the resulting system of quadratic equations gives
\begin{align}
  \label{eq:massified-coeffiecients}
  c_i = \frac{1-\rhoi+\rhoj+\sqrt{\lambda(1,\rhoi,\rhoj)}}{2\sqrt{\lambda(1,\rhoi,\rhoj)}}\quad\quad
  c_j =	\frac{1+\rhoi-\rhoj+\sqrt{\lambda(1,\rhoi,\rhoj)}}{2\sqrt{\lambda(1,\rhoi,\rhoj)}}
\end{align}
where $\lambda(a,b,c)\equiv a^2+b^2+c^2-2ab-2ac-2bc$ is the K\"{a}ll\'{e}n
function. By choosing the positive roots as in Eq.~\eqref{eq:massified-coeffiecients},
one sees that in the partonic CM frame, where $\vec{\widetilde{p}}_i=-\vec{\widetilde{p}}_j$,
$\vec{\ell}_i=(c_i-1+c_j)\vec{\widetilde{p}}_i$ with $(c_i-1+c_j)>0$,
which satisfies condition (b). The system in Eq.~\eqref{eq:lightlike_vectors}
can be inverted to get the Sudakov parametrisation of the Born momenta:
\begin{align}
  \label{eq:born_momenta_sudakov_parametrisation}
  \tpi=d_i\li+\frac{\rho_i}{d_i}\lj \quad\quad \tpj=\frac{\rho_j}{d_j}\li+d_j\lj\quad\quad \text{with}\quad d_{i/j}=\frac{1\pm\rho_i\mp\rho_j+\sqrt{\lambda(1,\rhoi,\rhoj)}}{2}\,.
\end{align}

The transverse vectors are orthogonal to each other and to $\li$ and
$\lj$, and each has squared norm $-1$. Their time components therefore
vanish in the rest frame of $\ptot$. We fix their orientation using the
Born momentum $p_B$ of the incoming parton on beam $B$, \emph{i.e.} the one that sits at negative rapidity.
\begin{itemize}
\item[(a$^\prime$)] The in-plane vector $\nperppo$ is the normalised
  transverse projection of $p_B$,
  \begin{equation}
    p_{B,\perp}=p_B-
    \frac{2\,p_B\cdot\lj}{\widetilde{s}}\,\li-
    \frac{2\,p_B\cdot\li}{\widetilde{s}}\,\lj,
    \qquad
    \nperppo=\frac{p_{B,\perp}}{\sqrt{-p_{B,\perp}^2}}\,.
  \end{equation}
  If the spatial directions of $p_B$ and $\li$ are nearly parallel or
  antiparallel in the $\ptot$ rest frame ($\sin^2\theta<10^{-16}$ in the
  implementation), we use the transverse projection of the seed
  $(0,\vec{\ell}_i\times\hat{\mathbf e})$ in that frame. We choose
  $\hat{\mathbf e}=\hat{\mathbf x}$ if $|\ell_i^x|<|\ell_i^y|$ and
  $\hat{\mathbf e}=\hat{\mathbf y}$ otherwise, and normalise the result
  to squared norm $-1$.
\item[(b$^\prime$)] In the $\ptot$ rest frame, the out-of-plane vector is
  \begin{equation}
    \nperppt=\bigl(0,\hat{\boldsymbol\ell}_i\times
      \vec{n}^{\,\prime}_{\perp,1}\bigr)\,,
    \qquad
    \hat{\boldsymbol\ell}_i=\frac{\vec{\ell}_i}{|\vec{\ell}_i|}\,.
  \end{equation}
  This makes $(\vec{n}^{\,\prime}_{\perp,1},
  \vec{n}^{\,\prime}_{\perp,2},\hat{\boldsymbol\ell}_i)$ a right-handed
  orthonormal triad.
\end{itemize}
This construction ensures that $\nperppt$ does not carry any energy component also in the beam frame, while $\nperppo$ can in general develop an energy component in this frame.

Once a Sudakov basis has been chosen, 
the kinematics of a final-state splitting can be parametrised as
follows:
\begin{subequations}
\begin{align}
  &\rpk = a_k \li + b_k \lj + \sqrt{a_k\,b_k\,\widetilde{s}}\,\nperpp
  \label{eq:sudakov-decomposition-radiation}\\
  &\rpi = a_i \li + b_i \lj - r\,\sqrt{a_k\,b_k\,\widetilde{s}}\,\nperpp\label{eq:sudakov-decomposition-emitter}\\
  &\rpj = a_j \li + b_j \lj - (1-r)\,\sqrt{a_k\,b_k\,\widetilde{s}}\,\nperpp \,,\label{eq:sudakov-decomposition-spectator}
\end{align}
\end{subequations}
where $\nperpp = \cos\varphi\,\nperppo + \sin\varphi \,\nperppt$.
The coefficient of $\nperpp$ is fixed by the on-shell condition $\rpk^2=0$ for the emission.
The integer $r\in\{0,\,1\}$ determines whether the emitter or the recoiler is absorbing
the emission recoil, and depends on the mapping.
All Sudakov coefficients $a_k$, $b_k$, $a_i$, $b_i$, $a_j$, and $b_j$ must be positive, and
\begin{equation}
 \label{eq:sudakov-on-shell-constraints}
 a_k+a_i+a_j=b_k+b_i+b_j=1,\qquad
 a_i b_i-r^2 a_k b_k=\rho_i,\qquad
 a_j b_j-(1-r)^2 a_k b_k=\rho_j,
\end{equation}
so this fixes all Sudakov coefficients but two.
The radiation degrees of freedom $a_k$, $b_k$, and the azimuthal variable $\varphi$
can be fully parametrised in terms of the Born kinematics and three
radiation variables (the \emph{FKS variables}) $\xi$, $y$, and $\phi$.

The FKS variables can be written in a Lorentz-covariant form as
\begin{subequations}
\begin{align}
  &\xi \equiv \frac{2\,p_k \cdot \Qref}{\Qref^2},\label{eq:general-fks-xi} \\
  &y\equiv \frac{(\rpk\cdot\ea)\,\Qref^2}{(\rpk\cdot\Qref)\,(\ea\cdot\Qref)}\label{eq:general-fks-y}\\
  &\cos\phi \equiv -\frac{2\,\rpk\cdot\nperpo}{\xi\sqrt{\Qref^2}\sqrt{y(2-y)}}\quad\quad  \sin\phi \equiv -\frac{2\,\rpk\cdot\nperpt}{\xi\sqrt{\Qref^2}\sqrt{y(2-y)}}\,\label{eq:general-fks-phi}.
  \end{align}
  \label{eq:general-fks}
\end{subequations}
The expressions above introduce two additional ingredients. On the one
hand, the $\Qref$ four-vector, which specifies the frame where the
radiation degrees of freedom are measured; on the other, a light-like
angle axis $\ea$.  In the rest frame of $\Qref$,
$\xi=2E_k/\sqrt{\Qref^2}$ and $y=1-\cos\theta$ for $\ea$, where
$\theta$ is the angle between the radiation and the direction
$\eavec$.  Similarly, the FKS variable $\phi$ in
Eq.~\eqref{eq:general-fks-phi} can be interpreted as the radiation
azimuthal angle around $\eavec$ in the $\Qref$ rest frame provided
that the transverse vectors $(\nperpo,\,\nperpt)$ have zero energy
components in that frame.  The primed vectors have zero time
components in the $\ptot$ rest frame.  In a different $\Qref$ rest
frame, the transverse basis used for $\phi$ can differ from the
Sudakov basis, so $\varphi$ and $\phi$ can differ.

We can now summarise the three structural features that can be used to distinguish
different mapping constructions.
\begin{itemize}
\item[(A)] The assignment of transverse recoil, controlled by $r$ in
  Eqs.~\eqref{eq:sudakov-decomposition-emitter} and
  \eqref{eq:sudakov-decomposition-spectator}.
For $r=1$, this is conserved locally and $p_i+p_k$ are aligned with the pre-branching emitter $\tpi$, while for $r=0$ it is instead $p_i$ to be aligned with $\tpi$.
  The previous statement holds only in the rest frame of $\ptot$, but can be formulated in a covariant way by introducing the concept of
  \emph{Born axis}, namely the plane generated by the span of $\li$ and $\lj$.
  A map leaves the momentum $p$ either of the emitter or the spectator on the Born axis,
  which consequently could be written as $p=a_p\li+b_p\lj$ for some positive coefficients $a_p$ and $b_p$.
  In the $\ptot$ rest frame, where $\vec{\ell}_i$ and $\vec{\ell}_j$ are back-to-back,
  we see that $\vec{p}$ is aligned or anti-aligned to $\vec{\ell}_i$.
\item[(B)] The angle axis $\ea$ that enters the definition of the FKS
  variable $y$ in Eq.~\eqref{eq:general-fks-y}. For a massless $p_i$, the
  choice of $\ea$ must ensure that $y\to 0$ as the Sudakov coefficient
  $b_k$ in Eq.~\eqref{eq:sudakov-decomposition-radiation} tends to zero
  at fixed $a_k>0$.
\item[(C)] The reference vector $\Qref$ that fixes the frame where the FKS variables
  assume their physical meaning. Its actual choice also impacts the definition
  of the pair $(\nperpo,\,\nperpt)$ in Eq.~\eqref{eq:general-fks-phi}.
\end{itemize}

\subsubsection{\Standard FKS mappings}\label{sec:standard-fks-mappings-fsr}
The original FKS mappings
that have been used in the context of \POWHEG and defined in Ref.~\cite{Frixione:2007vw} can be recovered
as follows. The FKS variables are defined by setting $\Qref=\ptot$ (C), i.e.~they are measured in the
partonic CM frame. This enables us to identify the FKS azimuth $\phi$ with the angle $\varphi$ of the Sudakov decomposition,
since $\nperpo=\nperppo$ and $\nperpt=\nperppt$. The angle axis is light-like
and points along the post-branching emitter $\rpi$ in the CM frame (B),
so that $y=1-\cos\theta_{ik}$ for $\iota_i>0$ (see
Eq.~\eqref{eq:fks-standard-emitter-momentum}), where $\theta_{ik}$ is the angle between the emitter and
the emission in the CM frame. The post-branching emitter is also the one absorbing the radiation
recoil ($r=1$ in Eq.~\eqref{eq:sudakov-decomposition-emitter}), meaning $\rpi+\rpk$ keeps the Born spatial direction of $\tpi$ in the CM frame (A). The angle axis and the Born axis do not coincide for this map.

Using Eqs.~\eqref{eq:general-fks} and the
Sudakov decomposition in Eq.~\eqref{eq:sudakov-decomposition-radiation} with $Q_{\rm ref} = \ptot = \li+\lj$,
and Eq.~\eqref{eq:sudakov-decomposition-emitter}, we obtain
\begin{subequations}
\label{eq:xiystandard}
\begin{align}
  \xi &\equiv \frac{2\,\rpk\cdot\ptot}{\widetilde{s}}=a_k+b_k\,,\\
  y &=1-\frac{(a_i-b_i)(a_k-b_k)-4a_kb_k}{(a_k+b_k)\,\iota_i}\,,\\
  \cos\phi&=\cos\varphi, \qquad \sin\varphi=\sin\phi.
\end{align}
\end{subequations}
where $\iota_i$, given in Eq.~\eqref{eq:fks-standard-emitter-momentum} below, is
the signed momentum of the emitter in units of $\sqrt{\widetilde s}/2$.
At fixed Born kinematics, $a_i$ and $b_i$ follow from
Eq.~\eqref{eq:sudakov-on-shell-constraints} with $r=1$, on the branch
connected to the Born momenta in the soft limit.
Inverting Eq.~\eqref{eq:xiystandard}, we find
\begin{subequations}
\begin{align}
  a_k &= \frac{\xi}{2}\left(
    1+\frac{\xi+(1-y)\,\iota_i}
             {\sqrt{(2-\xi_i-\xi)^2-4\rho_j}}\right)\,,\\
  b_k &= \frac{\xi}{2}\left(
    1-\frac{\xi+(1-y)\,\iota_i}
             {\sqrt{(2-\xi_i-\xi)^2-4\rho_j}}\right)\,\\
  \phi &=\varphi.
\end{align}
\end{subequations}
with
\begin{align}
  \label{eq:fks-standard-emitter-energy}
  \xi_i\equiv \frac{2p_i \cdot \ptot}{\ptot^2} =&\frac{
    2(2-\xi)(\widetilde{\xi}_i-\xi)
    -2\xi(1-y)\sqrt{(\widetilde{\xi}_i-\xi)^2
        -\rho_i\bigl[(2-\xi)^2-\xi^2(1-y)^2\bigr]}}
  {(2-\xi)^2-\xi^2(1-y)^2}\,,\\
  \label{eq:fks-standard-emitter-momentum}
  \iota_i\equiv&\frac{
    2(2-\xi)\sqrt{(\widetilde{\xi}_i-\xi)^2
        -\rho_i\bigl[(2-\xi)^2-\xi^2(1-y)^2\bigr]}
    -2\xi(1-y)(\widetilde{\xi}_i-\xi)}
  {(2-\xi)^2-\xi^2(1-y)^2}\,,
\end{align}
with $\widetilde{\xi}_i=1+\rho_i-\rho_j$ and $\iota_i^2=\xi_i^2-4\rho_i$.
For a massless emitter these reduce to
$\iota_i=\xi_i=2(\widetilde{\xi}_i-\xi)/(2-\xi y)$.
For a massive emitter, $\iota_i<0$ when $y<1$ and
$\xi>1-\sqrt{\rho_i}-\rho_j/(1-\sqrt{\rho_i})$: the emitter has reversed its
direction, and $y=1+\cos\theta_{ik}$ instead of $1-\cos\theta_{ik}$.
Using $\rpj^2=\rho_j\widetilde{s}$ and momentum conservation in
Eq.~\eqref{eq:sudakov-on-shell-constraints}, we obtain the remaining
Sudakov coefficients,
\begin{align}
  a_i &= \frac{\xi_i+\xi+\sqrt{(2-\xi_i-\xi)^2-4\rho_j}}{2}-a_k\,,
  & b_i &= \xi_i-a_i\,,\\
  a_j &= 1-a_i-a_k\,,
  & b_j &= 1-b_i-b_k\,.
\end{align}

If both FKS angular variables are unconstrained, i.e.~$\phi\in [0,\,2\pi[$
and $y\in[0,2]$, requiring the positivity of all Sudakov coefficients
generates an upper bound $\ximax=\ximax(\mathbf\Phi_n,y,\phi)$ for $\xi$,
whose physical domain will be $[0,\,\ximax(\mathbf\Phi_n,y,\phi)]$. For the \Standard
mapping one obtains:
\begin{align}
  \label{eq:fks-standard-ximax}
  \ximax=\frac{\lambda(1,\rhoi,\rhoj)}{1-\rho_i-\rho_j+\sqrt{4\,\rho_i\,\rho_j+\rho_i\,y(2-y)\,\lambda(1,\rhoi,\rhoj)}}\,.
\end{align}
For a massless emitter, $\ximax=1-\rho_j$.

\subsubsection{Recoil-safe FKS mappings}\label{sec:recoil-safe-fks-mappings-fsr}
We now introduce two alternative mappings that differ from the \Standard one in
two structural choices. The reference vector $\Qref$ is set to the sum of the beam
momenta $P_A + P_B$ (C), i.e.~the FKS variables are now measured in the beam frame.
As a consequence, the pair $(\nperpo,\,\nperpt)$ must be properly
constructed in order for Eq.~\eqref{eq:general-fks-phi} to describe
an azimuthal angle in the $\Qref$ rest frame. This requires choosing
two transverse vectors orthogonal to $\li$ and $\Qref$, and no longer to $\li$ and $\lj$ ($\ptot$). 
Since $\Qref$ lies in the span of $p_A$ and $p_B$, i.e.~$\Qref=p_A/x_A+p_B/x_B$, we can identify $\nperpt=\nperppt$.
We can instead build
$\nperpo$ from $\nperppo$ by removing its component parallel to $\Qref$:
\begin{align}
  \nperpo=\nperppo - \frac{\nperppo\cdot\Qref}{\li\cdot\Qref}\,\li\,,
\end{align}
which automatically gives $\nperpo\cdot\Qref=0$. 
Moreover, differently from the \Standard map, the angle axis and Born axis coincide.
Indeed, both recoil-safe mappings measure the radiation angle entering the definition of
$y$ with respect to
$\li$ (B), i.e.~$\ea=\li$.

This is all we need to know to derive expressions for the Sudakov coefficients of the radiation, which are the same for all FSR recoil-safe mappings. 

Combining the radiation decomposition in
Eq.~\eqref{eq:sudakov-decomposition-radiation} with the FKS variables in
Eq.~\eqref{eq:general-fks}, we obtain
\begin{subequations}
\begin{align}
  a_k &= \xi\,\alpha_k, & b_k &= \xi\,\beta_k,\\
  \cos\varphi &= \frac{\sqrt{2-y}\,\cos\phi-\sqrt{y}\,\zeta_i}{\sqrt{W}}, &
  \sin\varphi &= \frac{\sqrt{2-y}\,\sin\phi}{\sqrt{W}}.
\end{align}
\end{subequations}
Here we have introduced
\begin{align}
  \hat{c}_i & \equiv 1-\frac{4\,\li\cdot p_A}{\widetilde{s}}\\
  \mathcal{D}_+ &\equiv x_A(1+\hat{c}_i)+x_B(1-\hat{c}_i), &
  \mathcal{D}_- &\equiv x_A(1-\hat{c}_i)+x_B(1+\hat{c}_i),
  \label{eq:general-fks-symbols-1}\\
    \alpha_k &\equiv \frac{W}{\mathcal{D}_+}, &
  \beta_k &\equiv \frac{\mathcal{D}_+\,y}{4\,x_A\,x_B},\label{eq:general-fks-symbols-2}\\
  \zeta_i &\equiv \frac{x_B-x_A}{2\sqrt{x_Ax_B}}\sqrt{1-\hat{c}_i^2}, &
  W &\equiv \bigl(\sqrt{2-y}\,\cos\phi-\sqrt{y}\,\zeta_i\bigr)^2
    +(2-y)\sin^2\phi.
  \label{eq:general-fks-symbols-3}
\end{align}
We notice that, consistently, when $\zeta_i\to\,0$, namely when
$\Qref$ tends to $\ptot$, we recover the usual identity
between the Sudakov and FKS azimuthal angles, i.e.~$\phi\to\,\varphi$.

The main difference between the two maps lies in the choice
of which real particles remain aligned with the Born axis (A).
\begin{itemize}[leftmargin=*, labelsep=0.4em, itemsep=0em]
\item In a first map, which we name \GlobalKt{}, the radiation recoil
is absorbed by the spectator ($r=0$ in Eq.~\eqref{eq:sudakov-decomposition-spectator}): the momentum $\rpi$ of the post-branching emitter
is kept on the Born axis, so that in the CM frame $\vec{p}_i$ is aligned with $\vec{\widetilde{p}}_i$,
i.e.~the direction of the emitter is preserved in the CM frame (and, for a massless
emitter, in any frame).
\item In a second map, dubbed \LocalKt{},
the post-branching emitter compensates for the radiation recoil ($r=1$) as in the \Standard
map, and the pre-branching emitter momentum $\rpik$ is the one kept on the Born axis.
However, now the angular variable $y$ is no longer defined with respect to $\rpi$, but with $\tpi$ (up to $\rho_i$ corrections).
\end{itemize}

\paragraph{\GlobalKt mapping} Since the post-branching emitter has no transverse component,
while the recoiler absorbs the radiation $k_\perp=\sqrt{a_k\,b_k\,\widetilde{s}}\,\nperpp$, we can
write
\begin{align}
  \rpi&=a_i\,\li+\frac{\rho_i}{a_i}\,\lj, \label{map:eq:G-pi}\\
  \rpj&=(1-a_k-a_i)\,\li+\Bigl(1-b_k-\frac{\rho_i}{a_i}\Bigr)\,\lj-\sqrt{a_kb_k\widetilde{s}}\,\nperpp\,. \label{map:eq:G-pj}
\end{align}
By enforcing the on-shell condition $\rpj^2=\widetilde{s}\,\rho_j$ and solving the resulting
quadratic equation, one gets:
\begin{align}
  \label{eq:global_ai}
 \!\! a_i=\frac{1-a_k-b_k+\rho_i-\rho_j+\sqrt{\Delta^{\mathrm G}}}{2(1-b_k)},\;\;\;
  \Delta^{\mathrm G}=(1-a_k-b_k+\rho_i-\rho_j)^2-4\,(1-a_k)(1-b_k)\rho_i .
\end{align}
The positive root has been selected to ensure that $a_i$ is continuously connected to
the Born Sudakov coefficient $d_i$ of Eq.~\eqref{eq:born_momenta_sudakov_parametrisation} for $(a_k,\,b_k)\to{}\,(0,\,0)$.
Ensuring that the map is well defined amounts to requiring $\Delta^{\mathrm G}>0$,
  which yields an upper bound on $\xi$:
  \begin{align}
    \label{eq:global_ximax}
  \ximax=\frac{\lambda(1,\rhoi,\rhoj)}{(\alpha_k+\beta_k)\,(1-\rho_i-\rho_j)+2\sqrt{(\alpha_k+\beta_k)^2\,\rho_i\,\rho_j +\alpha_k\,\beta_k\,\rho_i\,\lambda(1,\rhoi,\rhoj)}}\,.
\end{align}

\paragraph{\LocalKt mapping} Since the recoiler has no transverse component, as for the
\Standard map, we can write
\begin{align}
  \rpi&=a_i\,\li+\frac{\rho_i+a_kb_k}{a_i}\,\lj-\sqrt{a_kb_k\widetilde{s}}\,\nperpp, \label{map:eq:L-pi}\\
  \rpj&=(1-a_k-a_i)\,\li+\Bigl(1-b_k-\frac{\rho_i+a_kb_k}{a_i}\Bigr)\,\lj .  \label{map:eq:L-pj}
\end{align}
Applying the on-shell condition $\rpj^2=\widetilde{s}\,\rho_j$, we find $a_i$
as solution of a quadratic equation
\begin{subequations}
  \begin{align}
  a_i=&\frac{(1-a_k)(1-b_k)+\rho_i+a_kb_k-\rho_j+\sqrt{\Delta^{\mathrm L}}}{2(1-b_k)},\\
  \Delta^{\mathrm L}=&((1-a_k)(1-b_k)+\rho_i+a_kb_k-\rho_j)^2-4\,(1-a_k)(1-b_k)\,(\rho_i+a_kb_k)
  \end{align}
  \label{eq:local_ai}
\end{subequations}
where the positive root has been chosen again. The condition
$\Delta^{\mathrm L}>0$ gives the kinematic bound
\begin{align}
  \label{eq:local_ximax_kin}
\ximax^{\rm kin}=\frac{\lambda(1,\rhoi,\rhoj)}{(\alpha_k+\beta_k)\,(1-\rho_i-\rho_j)+2\sqrt{(\alpha_k+\beta_k)^2\,\rho_i\,\rho_j +\alpha_k\,\beta_k\,\rho_j\,\lambda(1,\rhoi,\rhoj)}}\,,
\end{align}
which follows from Eq.~\eqref{eq:global_ximax} by interchanging $i$ and $j$.
As we will discuss in Sec.~\ref{sec:new-kin-sectors}, we build sector functions that vanish when $\xi > \widetilde{\xi}_{\ell}$, with
\begin{align}
  \label{eq:local_ximax}
  \widetilde\xi_\ell\equiv\frac{2(1-\rho_j)\,\li\cdot\Qref}{\Qref^2}
  =\frac{\mathcal{D}_+\,(1-\rho_j)}{2}\,.
\end{align}
Therefore in our map we use $\ximax=\min\bigl(\ximax^{\rm kin},\,\widetilde\xi_\ell\bigr)$.

\subsubsection{Winner-take-all prescription}\label{sec:wta}
For FSR, when considering a massless emitter-radiation pair, one may wish to select the emitter based on which of the two particles is more energetic, independently of the nature of the splitting, rather than relying on the FKS sector functions to kinematically suppress the contribution of a given splitting a posteriori. We refer to this energy-ordering prescription as \emph{winner-take-all} (WTA).

To implement this prescription, we can restrict the radiation domain by requiring the energy of the emitter to be larger than that of the radiated particle in the $\Qref$ rest frame, i.e.
\begin{align}
  \label{wta:eq:master}
  \rpi\cdot\Qref\,\geq\,\rpk\cdot\Qref\,.
\end{align}
The complementary region is accounted for by the sector where the flavours of the
emitter and radiation are exchanged, which guarantees a full phase-space
coverage. The condition in Eq.~\eqref{wta:eq:master} only affects the integration
domain of the $\xi$ variable, as we will show in the following.

\paragraph{\GlobalKt} For the \GlobalKt map, where for a massless
emitter $\rpi=a_i\li$ (see Eq.~\eqref{map:eq:G-pi}),
the condition in Eq.~\eqref{wta:eq:master} gives the new bound
\begin{align}
   \xi\le\xi'_{\max}=\frac{2\mathcal{D}_+(1-\rho_j)}{2+(\alpha_k+\beta_k)\,\mathcal{D}_++\sqrt{(2+(\alpha_k+\beta_k)\,\mathcal{D}_+)^2-8\beta_k \mathcal{D}_+(1-\rho_j)}}\,,
  \label{bd:eq:wta-G}
\end{align}
with $\mathcal{D}_+$ given in Eq.~\eqref{eq:general-fks-symbols-1}.
Since $\xi_{\max}'$ in Eq.~\eqref{bd:eq:wta-G} is smaller than the
bound in Eq.~\eqref{eq:global_ximax}, the WTA domain is
$\xi\in\mathcal X_\xi=[0,\xi'_{\max}]$.
Notice that in the collinear limit $y\to 0$,
$\ximax^\prime\to{}\ximaxcoll/2$ with 
\begin{equation}
  \ximaxcoll = \lim_{y\to 0} \xi_{\max} = \frac{\mathcal{D}_+\,(1-\rho_j)}{2}.
  \label{eq:ximaxcoll}
\end{equation}

\begin{figure}[t!]
  \includegraphics[width=\textwidth]{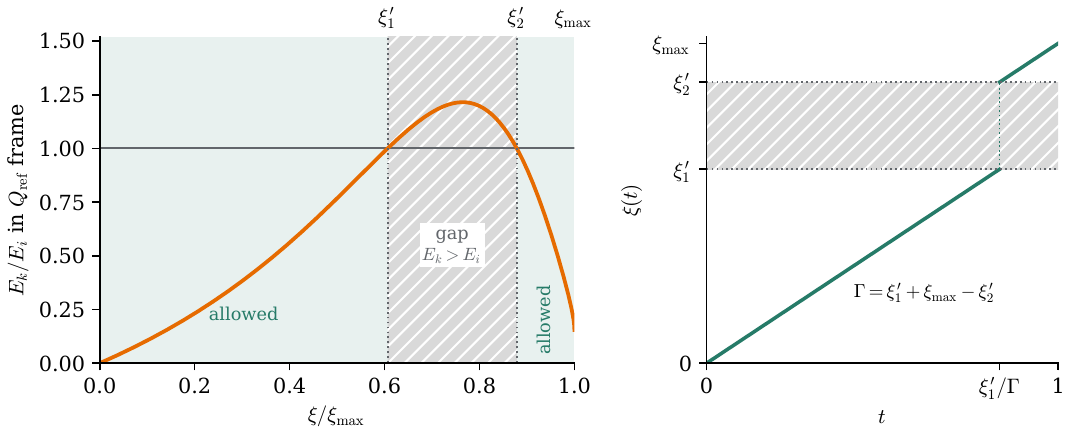}
  \caption{\label{wta:fig} On the left the function
    $f(\xi/\ximax)\,\equiv\,E_k/E_i$ is shown for the \LocalKt map
    for an exemplary phase-space point  where the $\xi$ interval
    $\mathcal X_\xi$ turns out to be disconnected.
    In particular, the plot has been obtained using
    $\hat{c}_i=-0.98$, $(x_A, x_B)=(0.5,\,0.02)$,
    $\rho_j=0.03$, and $(y,\,\phi)=(0.2,\,1.3)$.
    The parametrisation
    of this interval in terms of a variable $t\in[0,\,1]$ as in
    Eq.~\eqref{eq:fks-xi-piecewise} is reported on the right.}
\end{figure}

\paragraph{\LocalKt} For the \LocalKt map, solving the condition
in Eq.~\eqref{wta:eq:master} requires more care. By making use of the
parametrisation defined in Eqs.~\eqref{map:eq:L-pi} and~\eqref{map:eq:L-pj},
and replacing $a_i=\xi\,\gamma$,
one finds a quadratic equation in $\gamma$
\begin{align}
  \label{wta:eq:gamma_equation}
  \mathcal{D}_+\gamma + \frac{\alpha_k\beta_k\,\mathcal{D}_-}{\gamma}=H\quad\text{with }
  H\equiv 2+2\sqrt{y(2-y)}\,\zeta_i\cos\phi-2y\zeta_i^2\,,
\end{align}
with $\mathcal{D}_-$ and $\zeta_i$ given in Eqs.~\eqref{eq:general-fks-symbols-1} and~\eqref{eq:general-fks-symbols-3}.
The two solutions of Eq.~\eqref{wta:eq:gamma_equation} read
\begin{align}
  \gamma_\pm\equiv\frac{H\pm\sqrt{H^2-4\mathcal{D}_+\mathcal{D}_-\alpha_k\beta_k}}{2\mathcal{D}_+}\,
\end{align}
which require $H^2-4\mathcal{D}_+\mathcal{D}_-\alpha_k\beta_k\,\geq\,0$. For each candidate $\gamma$,
the pre-branching emitter and the recoiler read
\begin{align}
&  p_{ik}=\xi(C_i \li+C_j \lj),\qquad
  C_i=\alpha_k+\gamma,\quad C_j=\beta_k+\frac{\alpha_k\beta_k}{\gamma}\,,\\
  &\rpj=(1-\xi C_i)\li+(1-\xi C_j)\lj\,.
\end{align}
Then, the mass-shell condition $\rpj^2=\rho_j\widetilde{s}$ gives a quadratic equation in
$\xi$
\begin{align}
  (1-\xi C_i)(1-\xi C_j)=\rho_j\,.
\end{align}
For each $\gamma$ candidate, the smaller $\xi$ solution gives
\begin{align}
  \xi^\prime(\gamma)=\frac{2(1-\rho_j)}
 {C_i+C_j+\sqrt{(C_i-C_j)^2+4\rho_j C_iC_j}}\,.
\end{align}
Enforcing $a_i=\gamma\,\xi^\prime(\gamma)$ to be the positive root
of Eq.~\eqref{eq:local_ai}, and imposing that
$\xi^\prime(\gamma)$ does not exceed $\xi_{\max}$, set the two conditions
\begin{align}
  \begin{cases}
    &\gamma^2(1-\xi^\prime\beta_k)\geq(1-\xi^\prime\alpha_k)\,\alpha_k\beta_k\,\,\\
    &0\,\leq\,\xi^\prime\,\leq \,\ximax\,.
    \end{cases}
\end{align}
The constraints above apply to both $\xi^\prime(\gamma_+)$ and $\xi^\prime(\gamma_-)$ at fixed $(y,\phi)$ values.
Therefore,
the equation $E_i\,=\,E_k$ with $E_i=2\,\rpi\cdot\Qref/\Qref^2$ and
$E_k\,=2\,\rpk\cdot\Qref/\Qref^2$
for the \LocalKt map can have: no solution in $\xi$
(in which case the emitter is always more energetic than the radiated particle);
a single solution, defining the region $\xi \in \mathcal X_\xi = [0,\xi^\prime]$; at most two solutions,
determining the disconnected domain
$\xi \in \mathcal X_\xi = [0,\xi^\prime_1] \cup [\xi^\prime_2,\ximax]$. For this last case, the function
$f(\xi/\ximax)\,\equiv\,E_k/E_i$ is illustrated in Fig.~\ref{wta:fig}
on the left.
In the collinear limit, $\gamma_-\to{}\,0$, while $\gamma_+\to{}2/\mathcal{D}_+$,
so that one finds again $\xi^\prime(\gamma_+)\to{}\ximaxcoll/2$
with $\ximaxcoll$ identical to the one in Eq.~\eqref{eq:ximaxcoll}

\paragraph{Implications for the subtraction procedure}
The WTA prescription effectively replaces $h(E_i,E_k)$ by
$\Theta(E_i-E_k)$, which is unity in the interior of the allowed $\xi$
domain once the bounds derived above are imposed.
Since the condition in Eq.~\eqref{wta:eq:master} can generate for our
\LocalKt map for some values of $y$ and $\phi$ a disconnected
integration domain $X_\xi$ for $\xi$, and since
Eq.~\eqref{eq:fks-real-sub-finite} assumes $X_\xi$ to be
a single connected interval, the expression of the subtracted real
contribution must be adapted accordingly.

We first map $t\in[0,1]$ onto $\mathcal X_\xi$ by removing the gap,
\begin{equation}
  \xi(t)=
  \begin{cases}
    \Gamma\,t, & \Gamma\,t\leq\xi^\prime_1,\\
    \Gamma\,t+\xi^\prime_2-\xi^\prime_1, & \Gamma\,t>\xi^\prime_1,
  \end{cases}
  \qquad
  \text{with }\Gamma=\xi^\prime_1+\ximax-\xi^\prime_2,
  \label{eq:fks-xi-piecewise}
\end{equation}
so that $\mathd\xi=\Gamma\,\mathd t$ on both intervals,
and the connected case is recovered for $\xi^\prime_1=\xi^\prime_2$.
The $\xi$ parametrisation of Eq.~\eqref{eq:fks-xi-piecewise} is shown
in Fig.~\ref{wta:fig} on the right.
In Eq.~\eqref{eq:fks-real-sub-finite} the real and soft terms must now be evaluated at $\xi(t)$, with the prefactor $\ximax$ replaced by $\Gamma$.
The soft compensation term must reproduce the $1/\xi$ integral
of the eikonal behaviour over the corrected $\mathcal X_\xi$ domain,
\begin{equation}
  \int_{\mathcal X_\xi}\frac{\mathd\xi}{\xi}-\int_0^{\xi_c}\frac{\mathd\xi}{\xi}
  =-\ln\frac{\xi_c}{\ximax^{\rm s}},
  \qquad
  \ximax^{\rm s}=\frac{\xi^\prime_1}{\xi^\prime_2}\,\ximax,
  \label{eq:fks-xi-soft-endpoint}
\end{equation}
where the divergences at $\xi\to0$ cancel between the two integrals.
The soft term of Eq.~\eqref{eq:fks-real-sub-finite} therefore becomes
\begin{equation}
  -\Gamma\,\mathcal S_\alpha\big(\xi(t),y,\phi\big)
  \left[1+\frac{\xi(t)}{\Gamma}\ln\frac{\xi_c}{\ximax^{\rm s}}\right].
  \label{eq:fks-soft-term-disconnected}
\end{equation}
Since $\xi\,\mathcal S_\alpha$ is finite as $\xi\to0$ and $\int_{\mathcal X_\xi}\mathd\xi=\Gamma$, the logarithmic term integrates to the required endpoint contribution.
In the connected case, $\Gamma=\ximax^{\rm s}=\ximax$ and $\xi(t)/\Gamma=t$, and the standard expression is recovered.
The collinear and soft--collinear terms are unaffected, since in the collinear limit the domain is always connected, with upper bound $\ximaxcoll/2$, with $\ximaxcoll$ the upper bound without the WTA requirement.

The WTA prescription is optional for the \GlobalKt{} map. For the
\LocalKt{} map it removes the spurious branch in which the daughters
become anti-aligned as the emission approaches the Born axis
($y\to0$).

%%%%%%%%%

\subsubsection{Real-phase-space factorisation in FKS FSR}\label{sec:real-phase-space-factorisation-fsr}

A crucial ingredient of NLO subtraction is the factorisation of the real
phase space into Born and radiation factors. The same derivation applies
to the \Standard and recoil-safe mappings.

\paragraph{Proof of factorisation} We work in the partonic CM frame,
which is common to the Born and real configurations for these FSR maps.
The two- and three-body phase-space measures are
\begin{align}
  \label{ps:eq:dphi23}
  \dPhi_2=\frac{\sqrt{\lambda(1,\rhoi,\rhoj)}}{32\pi^2}\,\dd\widetilde\Omega,\quad\quad
  \dPhi_3=\frac{\widetilde{s}}{1024\,\pi^5}\,\dd\Omega_K\,\dd\widetilde\varphi\,\dd x_k\,\dd x_i\,,
\end{align}
where $\widetilde\Omega$ is the solid angle of the Born emitter, and
$x_k$ and $x_i$ are the real energy fractions,
\begin{equation}
  x_k = \frac{2p_k\cdot \ptot}{\widetilde{s}}, \qquad x_i=\frac{2p_i\cdot \ptot}{\widetilde{s}}.
\end{equation}
For the \Standard FKS map, $x_k=\xi$ and $x_i=\xi_i$, with $\xi_i$
given by Eq.~\eqref{eq:fks-standard-emitter-energy}.

For the real configuration, $\Omega_K$ is the solid angle of a direction
$K$, and $\widetilde\varphi$ is the azimuth of $\vec p_k$ about it. At fixed
$x_k$ and $x_i$ the angles between the final-state momenta are fixed, so
$\dd\Omega_K\,\dd\widetilde\varphi$ only describes the overall orientation and
does not depend on the choice of $K$. We take $K$ along the momentum that the
map keeps on the Born axis: $\vec p_i$ for the \GlobalKt map, and $\vec p_{ik}$
for the \Standard and \LocalKt maps. Then $\dd\Omega_K=\dd\widetilde\Omega$ and
\begin{align}
  \label{eq:phase_space_ratios_xi}
  \frac{\dPhi_3}{\dPhi_2}=\frac{\widetilde{s}}{32\pi^3\,\sqrt{\lambda(1,\rhoi,\rhoj)}}\dd\widetilde\varphi\,\dd x_k\,\dd x_i\,.
\end{align}
Let $\hat{c}_E$ denote the cosine of the angle, in the partonic CM frame,
between $\vec p_k$ and the emitter used to define $y$: $\vec p_i$ for the
\Standard and \GlobalKt maps, $\vec p_{ik}$ for the \LocalKt map.
Changing variables from $x_i$ to $\hat{c}_E$ at fixed $x_k$ gives
\begin{align}
  \label{eq:phase_space_ratios_ce}
  \frac{\dPhi_3}{\dPhi_2}=\frac{\widetilde{s}}{(4\pi)^3}\,x_k\,J_E\,\dd\widetilde\varphi\,\dd x_k\,\dd \hat{c}_E\,,\quad\quad
  J_E\equiv \frac{2}{\sqrt{\lambda(1,\rhoi,\rhoj)}\,x_k}\left|\frac{\partial x_i}{\partial \hat{c}_E}\right|_{x_k}\,.
\end{align}
Expressing the Lorentz-invariant one-particle phase-space measure in
the $\Qref$ rest frame gives
\begin{align}
\frac{\dPhi_3}{\dPhi_2}=\frac{\Qref^2}{(4\pi)^3}\xi\,J_E\,\dd\phi\,\dd \xi\,\dd y.
\end{align}
The CM cosines entering $J_E$ follow from the on-shell conditions and
momentum conservation at fixed $x_i$ and $x_k$.
\begin{itemize}
  \item \Standard and \GlobalKt maps
  \begin{equation}
    \hat{c}_E
      = \frac{\vec p_k\cdot\vec p_i}{|\vec p_k|\,|\vec p_i|}
      = \frac{2(1+\rho_i-\rho_j-x_k)-(2-x_k)x_i}
              {x_k\sqrt{x_i^2-4\rho_i}}\,.
  \end{equation}
  \item \LocalKt map
  \begin{equation}
    \hat{c}_E
      = -\frac{\vec p_k\cdot\vec p_j}{|\vec p_k|\,|\vec p_j|}
      = \frac{2(1+\rho_i-\rho_j)-(2-x_k)(x_i+x_k)}
              {x_k\sqrt{(2-x_i-x_k)^2-4\rho_j}}\,.
  \end{equation}
\end{itemize}
The three-vectors are evaluated in the partonic CM frame, where
$\vec p_{ik}=-\vec p_j$.
Differentiating $\hat{c}_E$ with respect to $x_i$ at fixed $x_k$ and
taking the reciprocal gives
\begin{equation}
  \left|\frac{\partial x_i}{\partial \hat{c}_E}\right|_{x_k}
  = \begin{cases}
    \dfrac{x_k(x_i^2-4\rho_i)^{3/2}}
      {\bigl|2x_i(1+\rho_i-\rho_j-x_k)-4\rho_i(2-x_k)\bigr|},
      & \mbox{\Standard and \GlobalKt},\\[6pt]
    \dfrac{x_k(x_j^2-4\rho_j)^{3/2}}
      {\bigl|2x_j(1+\rho_j-\rho_i-x_k)-4\rho_j(2-x_k)\bigr|},
      & \mbox{\LocalKt},
  \end{cases}
\end{equation}
where $x_j=2-x_i-x_k$.
The \LocalKt{} result follows from the post-branching result by
interchanging $i$ and $j$, as now it is $j$ that stays aligned with the Born axis.
The Sudakov decompositions in Eqs.~\eqref{eq:sudakov-decomposition-emitter}
and~\eqref{eq:sudakov-decomposition-radiation} give the energy fractions
$x_i=a_i+b_i$ and $x_k=a_k+b_k$, respectively. Their dependence on
the FKS variables $\xi$, $y$, and $\phi$ follows from the Sudakov
coefficients of each map.

%%%%%%%%%

\subsection{ISR mappings}\label{sec:general-mapping-features-isr}

We describe here the minimal changes that are needed to the
\Standard FKS mappings presented in Ref.~\cite{Frixione:2007vw}
to guarantee that NLO matching preserves the NLL accuracy of
a parton shower. The main difference consists in the choice
of the reference vector $\Qref$ used for the definition of the
radiation variables of Eq.~\eqref{eq:general-fks},
which remain valid also for the ISR case. In the following,
we denote by $j$ the recoiler formed by the entire final state apart
from the emitted parton. We will give formulas for an emission from
the beam $A$: expressions for an emission from the beam $B$ can be
obtained by interchanging $A$ and $B$ and measuring the angle from beam
$B$. In each case $y=1-\cos\theta$, where $\theta$ is the radiation
angle relative to the emitting beam in the $\Qref$ rest frame.

\subsubsection{\Standard FKS mappings}\label{sec:standard-fks-mappings--isr}
Since the radiation variables
are measured in the partonic CM frame, the reference vector
is $\Qref=\rpa+\rpb$, with $\Qref^2=\hat{s}=x_Ax_B\,S$ (with $S$ the
hadronic invariant mass squared). This differs from $\tQref=\tpa+\tpb$,
with $(\tQref)^2=\widetilde{x}_A\widetilde{x}_B\,S=m_j^2$, where
$\widetilde{x}_A$ and $\widetilde{x}_B$ are the Born parton momentum
fractions and $m_j$ the invariant mass of $j$. All FKS variables
must be defined using the real quantity $\Qref$.

The splitting kinematics is parametrised using as reference
vectors the real incoming parton momenta $(\rpa,\,\rpb)$:
\begin{subequations}
\begin{align}
  \label{isr:eq:sudakov_parametrisation}
  \rpa=\frac{\tpa}{\alpha}\,,\quad\quad\quad\rpb=\frac{\tpb}{\beta}\,,
  \quad\quad\quad \rpk=a_k\rpa+b_k\rpb+k_\perp\,,\\
  \rpj=\rpa+\rpb-\rpk=(1-a_k)\,\rpa + (1-b_k)\,\rpb - k_\perp\,.
\end{align}
\end{subequations}
From the definition of $\xi$ and $y$ in Eqs.~\eqref{eq:general-fks},
it immediately follows that
\begin{align}
  \label{isr:eq:sudakov_coefficients}
  a_k=\xi\,\frac{2-y}{2}\,, \quad\quad   b_k=\xi\,\frac{y}{2}\,,
\end{align}
so that the remaining unknowns are the coefficients $\alpha$
and $\beta$ that describe how the parton momentum fractions are
affected by the emission. By imposing the preservation of
the invariant mass and rapidity of $j$, one finds
\begin{align}
  \alpha=\sqrt{\frac{(1-\xi)\bigl(2-\xi(2-y)\bigr)}{2-\xi y}},\qquad
  \beta=\sqrt{\frac{(1-\xi)\bigl(2-\xi y\bigr)}{2-\xi(2-y)}},
  \label{isr:eq:alphabeta}  
\end{align}
By imposing that $x_A\leq\, 1$ and $x_B\leq\, 1$, one obtains
the physical bound $\ximax$ on $\xi$
\begin{align}
  &\ximax = 1-\max(\zeta_{{\rm max},A},\zeta_{{\rm max},B}) \quad\text{with}\quad
    \label{isr:eq:bound-plain}\\
    \zeta_A&=\frac{2(2-y)\widetilde x_A^2}{y(1-\widetilde x_A^2)+\sqrt{y^2(1-\widetilde x_A^2)^2+4\widetilde x_A^2(2-y)^2}},
  \nonumber\\
  \zeta_B&=\frac{2y\widetilde x_B^2}{(2-y)(1-\widetilde x_B^2)+\sqrt{(2-y)^2(1-\widetilde x_B^2)^2+4\widetilde x_B^2y^2}}\,.\nonumber
\end{align}
Notice that in the collinear
limit $y\to 0$, $\ximax\to1-\widetilde{x}_A$.

\subsubsection{Recoil-safe FKS mappings}\label{sec:recoil-safe-fks-mappings-isr}
The recoil-safe mappings
fix $\Qref=P_A+P_B$, whose definition is unaffected by the emission of
radiation. The reference vectors are chosen to be
the beam momenta $(P_A,\,P_B)$, so that one can write
\begin{subequations}
\begin{align}
  \rpa=x_A\,P_A\quad\quad\quad\rpb=x_B\,P_B \quad\quad\quad
  \rpk=a_k\,P_A+b_k\,P_B+k_\perp\,,\\
  \rpj=\rpa+\rpb-\rpk=(x_A-a_k)\,P_A + (x_B-b_k)\,P_B - k_\perp\,.
  \label{isr:eq:recoil-safe-recoiler}
\end{align}
\end{subequations}
The relations in Eq.~\eqref{isr:eq:sudakov_coefficients} also apply here,
$a_k=\xi(2-y)/2$ and $b_k=\xi y/2$, with $y=1-\cos\theta$ and $\theta$ the
emission angle relative to beam $A$ in the beam frame.
Moreover, we notice that both transverse bases defined by
the pair $(\nperpo,\,\nperpt)$ and $(\nperppo,\,\nperppt)$
are orthogonal to $P_A$ and $P_B$, due to the choice of the
Sudakov reference vectors. Therefore, $\varphi=\phi$.

We notice that no distinction between a \GlobalKt and \LocalKt
map is necessary for ISR at this stage.
The two maps just differ in the way the constituents of $j$
are treated, as discussed in Sec.~\ref{sec:boost-recoiler}.

To fix $x_A$ and $x_B$, we still require the map to preserve
the invariant mass of $j$, which leads to
\begin{align}
  \label{isr:eq:x_mass_constraint}
  (x_A-a_k)(x_B-b_k)-a_kb_k=\widetilde{x}_A\,\widetilde{x}_B\,.
\end{align}
Nonetheless, a second condition is needed to fully determine
the real parton momentum fractions. This additional constraint
fixes how the radiation recoil is distributed across the event,
and defines different recoiling prescriptions.
Even if the fixed-order
results must be insensitive to this parametrisation freedom, different
prescriptions might be more convenient numerically or when performing
the matching to the parton shower. As a confirmation that
the physics is not affected by the specific prescription, one
sees that all recoiling schemes give the same upper bound on
$\xi$ in the collinear limit $y\to 0$,
as for the \Standard map, namely $\ximax\to{}\,1-\widetilde{x}_A$.

\paragraph{Other-beam prescription} One option is to require the
mapping to preserve the momentum fraction of the non-emitting beam:
\begin{align}
  x_B=\widetilde{x}_B \quad\rightarrow\quad
    x_A=\frac{\widetilde x_B(\widetilde x_A+a_k)}{\widetilde x_B-b_k}
     =\frac{\widetilde x_B\bigl(2\widetilde x_A+\xi(2-y)\bigr)}{2\widetilde x_B-\xi y} .
  \label{isr:eq:other}
\end{align}
For a $2\to{}1$ Born process, where $j$ comprises only one particle,
so that the details of the recoil boost (see Sec.~\ref{sec:boost-recoiler}) do
not play a role, this prescription reduces to the Catani--Seymour
condition for ISR with an initial-state spectator~\cite{Catani:1996vz}.

Once the splitting kinematics has been fully parametrised,
one must guarantee that the FKS variables vary only in a
physical domain. This is achieved by imposing the positivity
of all Sudakov coefficients $(x_A-a_k)\geq\,0$ and $(x_B-b_k)\geq\,0$
(the positivity of $a_k$ and $b_k$ being ensured
by Eq.~\eqref{isr:eq:sudakov_coefficients}), and restricting
the real momentum fraction to be $x_A\leq\,1$ and $x_B\leq\,1$.
The combination of all these constraints gives:
\begin{align}
  \ximax=\frac{2\widetilde x_B(1-\widetilde x_A)}{y+\widetilde x_B(2-y)}\,.
  \label{isr:eq:bound-other}
\end{align}

\paragraph{Rapidity prescription} One can ask to keep the
rapidity of $j$ untouched by the additional radiation.
For a $2\to{}1$ Born process, this matches the \Standard FKS ISR
prescription described above. One can write
\begin{align}
  \label{isr:eq:rapidity}
  \frac{x_A-a_k}{x_B-b_k}=\frac{\widetilde x_A}{\widetilde x_B} \quad
  \rightarrow\quad \begin{cases}
    x_A=&a_k+\widetilde{x}_A \, \widetilde{r}_R \\
    x_B=&b_k+\widetilde{x}_B \, \widetilde{r}_R
    \end{cases}
  \quad\text{with}\quad \widetilde{r}_R=\sqrt{1+\frac{a_kb_k}{\widetilde{x}_A\widetilde{x}_B}}\,.
\end{align}
  The usual positivity conditions on Sudakov coefficients and
  $x_A\leq\,1$ and $x_B\leq\,1$ now give
  $\ximax=\min(\xi_{{\rm max},A},\xi_{{\rm max},B})$ with
  \begin{subequations}
  \begin{align}
    \xi_{{\rm max},A}&=\frac{2(1-\widetilde x_A^2)\,\widetilde x_B}
       {\widetilde x_B(2-y)+\sqrt{\widetilde x_A\widetilde x_B(2-y)\bigl(\widetilde x_A\widetilde x_B(2-y)+y(1-\widetilde x_A^2)\bigr)}},
       \label{isr:eq:bound-rapA}\\
       \xi_{{\rm max},B}&=\frac{2(1-\widetilde x_B^2)\,\widetilde x_A}
         {\widetilde x_Ay+\sqrt{\widetilde x_A\widetilde x_By\bigl(\widetilde x_A\widetilde x_By+(2-y)(1-\widetilde x_B^2)\bigr)}} .
          \label{isr:eq:bound-rapB}
  \end{align}
  \end{subequations}

  \paragraph{Longitudinal-momentum prescription} It is also possible
  to retain the longitudinal component of $j$ in the $\Qref$ rest frame.
  This simply reduces to
  \begin{align}
    &\quad\quad\quad\quad (x_A-a_k)-(x_B-b_k)=\widetilde{x}_A\,-\,\widetilde{x}_B\quad\rightarrow\quad\nonumber\\
    &\label{isr:eq:long}\begin{cases}
      x_A=&\widetilde x_A+a_k+\Delta\\
      x_B=&\widetilde x_B+b_k+\Delta
    \end{cases}
    \quad\text{with}\quad \Delta=\frac{\xi^2 y(2-y)}{2(r+\widetilde{x}_A+\widetilde{x}_B)}\,\,\text{and}\,\, {r}=\sqrt{(\widetilde{x}_A+\widetilde{x}_B)^2+\xi^2 y(2-y)}
  \end{align}
  Physical requirements similar to those of the other prescriptions
  force $0\leq\,\xi\,\leq\,\ximax$, with $\ximax=\min(\xi_{{\rm max},A},\xi_{{\rm max},B})$  
  and
  \begin{subequations}
  \begin{align}
    \xi_{{\rm max},A} &= \frac{4(1-\widetilde x_A)(1+\widetilde x_B)}
      {(2-y)(2-\widetilde x_A+\widetilde x_B)
       +\sqrt{(2-y)^2(2-\widetilde x_A+\widetilde x_B)^2
              -8(1-y)(2-y)(1-\widetilde x_A)(1+\widetilde x_B)}}\,,
      \label{isr:eq:bound-longA}\\
    \xi_{{\rm max},B} &= \frac{4(1+\widetilde x_A)(1-\widetilde x_B)}
      {y(2+\widetilde x_A-\widetilde x_B)
       +\sqrt{y^2(2+\widetilde x_A-\widetilde x_B)^2
              +8(1-y)y(1+\widetilde x_A)(1-\widetilde x_B)}}\,.
      \label{isr:eq:bound-longB}
  \end{align}
  \end{subequations}
  
  \subsubsection{Real-phase-space factorisation in FKS ISR}\label{sec:real-phase-space-factorisation-isr}

  We use the notation of Eq.~\eqref{eq:fks-nlo-cross-section}, in
  which $\dd\mathbf{\Phi}_n$ and $\dd\mathbf{\Phi}_{n+1}$ include the
  incoming momentum-fraction differentials. In the factorisation of
  Eq.~\eqref{eq:fks-phase-space}, the fixed-fraction real measure
  separates into the one-particle measure for the emission and the
  $n$-body measure for $j$. The latter equals the Born $n$-body
  measure because the ISR map relates the constituents of $j$ by a
  Lorentz transformation. Expressing the one-particle measure in
  the $\Qref$ rest frame and changing variables from
  $(x_A,x_B,\xi,y,\phi)$ to $(\widetilde x_A,\widetilde x_B,\xi,y,\phi)$ gives
  \begin{equation}
    \frac{\dd\mathbf{\Phi}_{n+1}}{\dd\mathbf{\Phi}_n}
      = \frac{\Qref^2}{(4\pi)^3}\,\xi\,J\,\dd\xi\,\dd y\,\dd\phi\,,
    \qquad
    J=\left|\frac{\partial(x_A,x_B)}
                   {\partial(\widetilde x_A,\widetilde x_B)}\right|_{\xi,y,\phi}\,.
    \label{isr:eq:master}
  \end{equation}
  The Jacobian $J$ depends on the recoil prescription and on the frame where $\xi$ and $y$ are defined.
  \begin{itemize}[leftmargin=*, labelsep=0.4em, itemsep=0em]
  \item \emph{\Standard map}: since $x_A=\widetilde x_A/\alpha$ and $x_B=\widetilde x_B /\beta$, one has
    \begin{align}
      J=\frac{1}{\alpha\beta}=\frac{1}{1-\xi},\qquad \Qref^2=\hat{s}=\frac{(\tQref)^2}{1-\xi}.
    \end{align}
    Written in terms of the Born reference momentum $\tQref$, the measure in Eq.~\eqref{isr:eq:master}
    reads
    \begin{align}
      \frac{\dd\mathbf{\Phi}_{n+1}}{\dd\mathbf{\Phi}_n}=\frac{(\tQref)^2}{(4\pi)^3}\;\frac{\xi}{(1-\xi)^2}\;\dd\xi\,\dd y\,\dd\phi .
    \label{isr:eq:J-plain-B}
    \end{align}
  \item \emph{Other-beam prescription}: from Eq.~\eqref{isr:eq:other}, one finds
    \begin{align}
      J=\frac{\widetilde x_B}{\widetilde x_B-b_k}=\frac{2\widetilde x_B}{2\widetilde x_B-\xi y},\qquad \Qref^2=S .
    \label{isr:eq:J-other}
    \end{align}
  \item \emph{Rapidity prescription}: from Eq.~\eqref{isr:eq:rapidity},
    one sees that the Jacobian simplifies to
    \begin{align}
      J=1,\qquad \Qref^2=S .
    \end{align}
  \item \emph{Longitudinal-momentum prescription}: from Eq.~\eqref{isr:eq:long}, one can derive
    \begin{align}
      J=\frac{\widetilde x_A+\widetilde x_B}{\sqrt{(\widetilde x_A+\widetilde x_B)^2+\xi^2 y(2-y)}},\qquad \Qref^2=S \,,
    \label{isr:eq:isr-J-pz}
    \end{align}
  \end{itemize}
  We notice that in the soft limit $\xi\to{}\,0$ one has $J\to{}\,1$
  independently of the recoiling prescription, as the phase space for a soft emission is factorised.
  In the collinear limit $y\to0$, $J\to1$ for all beam-frame
  prescriptions, while the \Standard map gives $J=1/(1-\xi)$.

%%%%%%%%%%%

\subsection{Treatment of composite recoilers}\label{sec:boost-recoiler}
In the ISR and FSR maps described so far we have always assumed the recoiler to be just one massive object, $j$, whose invariant mass is preserved by the map.
If the recoiling system comprises more than one particle, the mappings defined so far
only describe how the total momentum $\tpj=\sum_{l\in\mathcal C} \widetilde{p}_l$
of the system is modified, with $\mathcal C$ the set of
constituents of $j$. To specify the action of the mappings on the
constituents, we introduce a Lorentz transformation $\Lambda$
such that $\rpj=\Lambda\,\tpj$, and define
\begin{align}
  \label{boost:eq:starting_condition}
  p_l=\Lambda\,\widetilde{p}_l
\end{align}
for all $l\in\mathcal C$. However, the condition in
Eq.~\eqref{boost:eq:starting_condition} only fixes $\Lambda$ up to
the little group $SO(3)$ of $\tpj$ leaving it unchanged.

One possibility is to define $\Lambda$ such that it does not
modify the four-vectors orthogonal to both $\tpj$ and $\rpj$:
\begin{align}
    \Lambda(\rpj,\tpj)^{\mu}{}_{\nu}
  =g^{\mu}{}_{\nu}-\frac{2\,(\rpj+\tpj)^\mu(\rpj+\tpj)_\nu}{(\rpj+\tpj)^2}
  +\frac{2\,\rpj^\mu\,\widetilde{p}_{j,\nu}}{\tpj^2},
  \qquad \rpj^2=\tpj^2 \,,
  \label{bst:eq:standard}
\end{align}
whose inverse is $\Lambda(\rpj,\tpj)^{-1}=\Lambda(\tpj,\rpj)$.
This is the boost used in the context of Catani--Seymour subtraction
for dipoles with an initial-state emitter and an initial-state
spectator~\cite{Catani:1996vz}.
We use this boost for the \Standard map, both for ISR and FSR.

The recoil-safe maps preserve a direction fixed by the Born
kinematics. In \LocalKt{} FSR, the Born and real recoilers are aligned
in the partonic CM frame, so the boost in Eq.~\eqref{bst:eq:standard} suffices. In \GlobalKt{} FSR and in both recoil-safe
ISR maps, the recoiler also acquires transverse momentum. To describe
these cases, we denote the light-like direction to be preserved by
$\ell_1$ and take $\ell_2$ to be the second light-like direction in
the plane spanned by $\ell_1$ and $\tpj$. The Born and real recoiler
momenta then take the form
\begin{equation}
  \tpj=\widetilde x_1\ell_1+\widetilde x_2\ell_2\,,
  \qquad
  \rpj=x_1\ell_1+\widetilde x_2(b\ell_2+q_\perp)\,,
  \qquad q_\perp\cdot\ell_1=q_\perp\cdot\ell_2=0\,.
\end{equation}
Here $b=x_2/\widetilde x_2$ and $q_\perp=p_\perp/\widetilde x_2$, where
$x_2$ is the coefficient of $\ell_2$ in $\rpj$ and $p_\perp$ is its
transverse component.
\begin{itemize}
  \item For \GlobalKt{} FSR, we take $(\ell_1,\ell_2)=(\li,\lj)$.
    The Born coefficient $d_j$ is defined in
    Eq.~\eqref{eq:born_momenta_sudakov_parametrisation}, which gives
    $\widetilde x_1=\rho_j/d_j$ and $\widetilde x_2=d_j$. The real recoiler
    momentum in Eq.~\eqref{map:eq:G-pj} gives $x_1=a_j$ and the boost
    parameters
    \begin{equation}
      b=\frac{b_j}{d_j}=\frac{1-b_k-\rho_i/a_i}{d_j}\,,
      \qquad q_\perp=-\frac{k_\perp}{d_j}\,.
    \end{equation}
  \item For \GlobalKt{} ISR from beam $A$, we take
    $(\ell_1,\ell_2)=(P_A,P_B)$. The Born coefficients are
    $(\widetilde x_1,\widetilde x_2)=(\widetilde x_A,\widetilde x_B)$.
    Equation~\eqref{isr:eq:recoil-safe-recoiler} gives $x_1=x_A-a_k$
    and
    \begin{equation}
      b=\frac{x_B-b_k}{\widetilde x_B}\,,
      \qquad q_\perp=-\frac{k_\perp}{\widetilde x_B}\,.
      \label{bst:isr:global}
    \end{equation}
  \item For \LocalKt{} ISR from beam $A$, we take
    $(\ell_1,\ell_2)=(P_B,P_A)$. The Born coefficients are
    $(\widetilde x_1,\widetilde x_2)=(\widetilde x_B,\widetilde x_A)$.
    Equation~\eqref{isr:eq:recoil-safe-recoiler} gives $x_1=x_B-b_k$
    and
    \begin{equation}
      b=\frac{x_A-a_k}{\widetilde x_A}\,,
      \qquad q_\perp=-\frac{k_\perp}{\widetilde x_A}\,.
      \label{bst:isr:local}
    \end{equation}
\end{itemize}
For ISR from beam $B$, we interchange $A$ and $B$.
The boost $\Lambda_{\ell_1}[b,q_\perp]$ is defined by its action on
the light-like pair and on any vector $v_\perp$ orthogonal to that pair,
\begin{equation}
  \label{bst:eq:family}
  \begin{aligned}
    \Lambda\ell_1
      &= \frac{\ell_1}{b}\,,\\
    \Lambda\ell_2
      &= b\ell_2+q_\perp
          -\frac{q_\perp^2}{2b\,\ell_1\cdot\ell_2}\,\ell_1\,,\\
    \Lambda v_\perp
      &= v_\perp-\frac{q_\perp\cdot v_\perp}{b\,\ell_1\cdot\ell_2}\,\ell_1\,.
  \end{aligned}
\end{equation}
Applying this boost to each constituent therefore gives the required
total recoil momentum.

The ISR recoil transformation used by Nagy and Soper in their study of
the $Z$-boson transverse-momentum spectrum~\cite{Nagy:2009vg} shares
the direction-preserving property of our \LocalKt{} ISR map.
The maps for the \PanScales{} deep-inelastic scattering (DIS)
showers~\cite{vanBeekveld:2023chs} use similar boosts to preserve the direction of the beam and assign the transverse momentum recoil to partons in the opposite direction in the Breit frame.

\section{Reformulation of the FKS subtraction}
\label{sec:fks-reformulation}
In Sec.~\ref{sec:new-subtr-ingr} we describe how the ingredients entering the FKS subtraction change when we employ the new recoil-safe maps introduced in Sec.~\ref{sec:new-maps}.
In Sec.~\ref{sec:new-sector} we instead revisit the definition of the sector functions, organising the soft radiation phase space as an NLL dipole shower requires.

\subsection{New subtraction ingredients}
\label{sec:new-subtr-ingr}
Changing the frame used to define energies and angles
requires us to revisit the NLO ingredients associated with ISR.
This is done in Sec.~\ref{sec:beam-frame}.
Our \LocalKt{} map also employs a new definition of the angular FKS variable $y$ for a final-state splitting. In Sec.~\ref{sec:axis-daughter-sum} we discuss how this modifies the soft-virtual cross section, which contains the integrated subtraction terms.

\subsubsection{Beam frame}
\label{sec:beam-frame}
Conventionally, the FKS subtraction is parametrised using energy fractions and angles defined in the partonic CM frame.
As discussed in Sec.~\ref{sec:standard-fks-mappings-fsr}
and Sec.~\ref{sec:standard-fks-mappings--isr},
in this case the Born reference vector both for ISR and FSR
is given by
\begin{equation}
  \label{eq:nlo-subtraction-qref}
  \widetilde{Q}_{\rm ref}^\mu = \widetilde p_A^\mu + \widetilde p_B^\mu.
\end{equation}

For FSR, the maps typically preserve the incoming momenta and therefore $Q_{\rm ref}^{\mu} = \widetilde{Q}_{\rm ref}^\mu$.
In the DIS adaptations of Refs.~\cite{Banfi:2023mhz,Buonocore:2024pdv} this is no longer true in general, but it still holds in the soft and collinear limits, where $Q_{\rm ref}^{\mu} \to \widetilde{Q}_{\rm ref}^\mu$
regardless of the frame choice.
Adopting another definition for $Q_{\rm ref}$ therefore does not change the analytic expression of soft and final-state collinear subtraction terms, provided
that energies and angles are written in a Lorentz-invariant way,
\begin{equation}
  E_i = \frac{p_i \cdot Q_{\rm ref}}{\sqrt{Q_{\rm ref}^2}}, \qquad \cos\theta_{ij} =\frac{E_i E_j - p_i\cdot p_j}{\sqrt{E_i^2-m_i^2}\sqrt{E_j^2-m_j^2}}\,,
\end{equation}
as it can be derived from Eqs.~\eqref{eq:general-fks-xi} and~\eqref{eq:general-fks-y}.

Instead, the parametrisation of ISR depends on the frame.
Denoting by $\widetilde x_A$ the momentum fraction of the incoming Born
parton $A$, Eq.~\eqref{eq:nlo-subtraction-qref} for the Born reference vector
still holds, but the real reference vector and its collinear limit
for the standard FKS construction reads
 \begin{align}
   \Qref^{\mu}&=p_A^\mu+p_B^\mu\quad\quad
   \lim_{y\to{}0}\Qref^{\mu}=\frac{\widetilde p_A^\mu}{z}+\widetilde p_B^\mu,
 \quad\quad\text{with}\quad
  \lim_{y\to{}0}\Qref^2=\frac{\tQref^2}{z},
  \label{eq:fks-isr-standard-qref-momenta}
 \end{align}
 leading to the following expressions for the energy fraction $z$ (see Eq.~\eqref{eq:app-fks-isr-z}),
 $\widetilde\xi_A$ (as in Eq.~\eqref{eq:fks-energy-fractions-incoming}),
 and the energy bound $\ximaxcoll$ in the collinear
 limit:
 \begin{align}
   z&=1-\xi\,,
    &
  \widetilde\xi_A&=\frac{2\,\widetilde p_A\cdot\tQref}{\tQref^2}=1\,,
  &
  \ximaxcoll&=1-\widetilde{x}_A\,.
  \label{eq:fks-isr-standard-qref-fractions}
 \end{align}
 If we instead use the beam momenta to define $\Qref$, as done in the recoil-safe
 mappings of Sec.~\ref{sec:recoil-safe-fks-mappings-isr}, the equality
 $\Qref=\tQref$ is always true, also in the collinear limit, and one has
\begin{align}
  \label{eq:fks-isr-new-qref}
  z&= \frac{\widetilde x_A}{\xi +\widetilde x_A}\,,
  &
  \widetilde\xi_A&=\frac{2\,\widetilde p_A\cdot\tQref}{\tQref^2}= \widetilde{x}_A\,, &
  \ximaxcoll& = 1-\widetilde{x}_A\,.
\end{align}
The new definition of $z$ in terms of $\xi$ affects
the expression of the initial-state collinear subtraction terms
implicitly and through a modified Jacobian factor,
as discussed in Appendix~\ref{app:isr-subtr}.
Moreover, since the Born energy fractions $\widetilde \xi_i$ of
Eq~\eqref{eq:fks-energy-fractions} depends on $\Qref$,
the expression of $\mathcal{Q}$ in Eq.~\eqref{eq:app-fks-Q},
entering the soft--virtual cross section, is also sensitive to
the frame choice.
In particular, by comparing Eqs.~\eqref{eq:fks-isr-standard-qref-fractions}
and~\eqref{eq:fks-isr-new-qref},
we see that $\widetilde \xi_A$ (and similarly $\widetilde \xi_B$)
for incoming partons,
which is conventionally equal to 1, now becomes equal
to the Born momentum fraction $\widetilde x_A$ (or $\widetilde x_B$).
Finally, the energy fraction $z$ and the value of $\Qref^2$
entering the collinear remnant of Eq.~\eqref{eq:coll-remnant}
must also be adapted according to Eq.~\eqref{eq:fks-isr-new-qref}.

\subsubsection{Axis along the sum of the daughter momenta}
\label{sec:axis-daughter-sum}
When energy fractions are defined in a frame other than the partonic CM one and transverse momentum is conserved locally,
the invariant $p_i\cdot p_k$ of the emitter--radiation pair (forming an angle $\theta_{ik}$)
acquires a complicated dependence on the azimuthal angle of the radiation, which prevents a closed-form inversion of the map.
It is then more convenient to measure the emission angle with respect to the direction of the sum of the daughter momenta,
as done in the \LocalKt map discussed in Sec.~\ref{sec:recoil-safe-fks-mappings-fsr}.
In general, in the collinear limit, this direction $n_i^\mu$
can be constructed starting from real momenta as
\begin{equation}
  n_i^\mu = p_i^\mu + p_k^\mu + \alpha P^\mu
  \label{eq:fks-daughter-axis}
\end{equation}
where $P^\mu$ is an arbitrary time-like vector and $\alpha$
is chosen such that $n_i^2=0$.
We can identify $n_i=\li$ for the \LocalKt, which sets $\ea=\li$.
Therefore, $1-y$ will be
the cosine of the angle $\theta_{\widetilde ik}$ between $p_k$ and $\li$
in the $Q_{\rm ref}$ rest frame.

This choice does not modify the four-dimensional collinear subtraction term. As shown in Appendix~\ref{sec:along_daughter_mom},
the conventional and alternative definitions of $y$ are related at leading power by
$\theta_{\widetilde ik}=z\,\theta_{ik}$, which leaves the subtraction term of Eq.~\eqref{eq:app-fks-fsr-born-axis-subtr} with the same functional
form as the standard one of Eq.~\eqref{eq:app-fks-complete-coll}. It does, however, affect the $\mathcal O(\epsilon)$ part of this term:
compared to Eq.~\eqref{eq:app-fks-coll-phase-space}, the $d$-dimensional radiation phase space of Eq.~\eqref{eq:app-fks-fsr-born-axis-phase-space}
lacks the factor $z^{-2\epsilon}$, which regulates the endpoint $z\to0$ where the emitter $i$ becomes soft. Consequently, the integrated collinear
subtraction term, and hence the constants $\gamma_i'$ entering $\mathcal Q$ in Eq.~\eqref{eq:app-fks-Q}, must be adapted.

The absence of the factor $z^{-2\epsilon}$ has two consequences. First of all,
the phase space is no longer symmetric under the exchange of the two daughters $i$ and $k$,
and the individual integrated subtraction term depends on the function $h(E_i,E_k)$ of Eq.~\eqref{eq:fks-sector-distances}, which splits the collinear
region between the two orientations $(i,k)$ and $(k,i)$ of the pair. Only after summing the integrated subtraction terms over the two regions,
the physical independence of the function $h(E_i,E_k)$ is recovered.
Moreover, the regularisation of the soft endpoint $z\to0$ must now be ensured by $h$, which must vanish when the emitter $i$ becomes soft,
so that each orientation contains only the soft singularity of its own emitted parton.
We choose
\begin{equation}
  \label{eq:theta-h}
  h(E_i,E_k)=\Theta(E_i-E_k)\quad
  \overset{y\to 0}{\longrightarrow}%\Longrightarrow
  \quad h(z,1-z)=\Theta\!\left(z-\tfrac12\right),
\end{equation}
so that in each sector the emitted parton carries the smaller energy fraction, $1-z<1/2$. This restriction is imposed only when the emitter $i$ is a massless final-state parton; for a massive or initial-state emitter, the sector $(k,i)$ is absent and the $z$ range is unrestricted. After summing over the two orientations, the integrated collinear subtraction term involves the moments of the splitting functions weighted by $[\min(z,1-z)]^{-2\epsilon}$, Eq.~\eqref{eq:app-fks-moments-born-axis}, instead of $[z(1-z)]^{-2\epsilon}$, Eq.~\eqref{eq:app-fks-moments}.
Performing the integrations shows that choosing $h$ as in Eq.~\eqref{eq:theta-h}
requires to replace the constants $\gamma_i'$ in Eq.~\eqref{eq:app-fks-Q} with $\gamma_i''$, which are given in Eq.~\eqref{eq:app-fks-gammas-born-axis}.

We have seen that the definition of the FKS variable $y$ as for our \LocalKt mappings require
to split each FKS sector $\alpha$ into its two orientations to individually account for the two
daughter's soft singularities. Where these singularities are present, a proper form of the sector
function must be chosen. We remark that,
although each sector now only accounts for the range $1-z<1/2$,
the sum of the two orientations still cover the full range $0<z<1$.
Therefore, the other terms in $\mathcal Q$, as well as the soft and initial-state contributions, remain
unchanged.

\subsection{Improved sector functions}
\label{sec:new-sector}
In Sec.~\ref{sec:new-kin-sectors} we discuss how we modify the definitions of the sector distances, so that they coincide with the ordering variable that can be used to generate the hardest emission.
We also extend the energy ordering between the two daughters to every final-state branching with a massless emitter, and introduce a partition function that interpolates between the sharp and smooth sector implementations.
In Sec.~\ref{sec:colour-sectors} we use the colour structure of the matrix elements to build colour-aware sector functions that more closely reproduce the organisation of soft radiation in dipole
parton showers.

\subsubsection{Ordering variable and kinematically improved sector distances}
\label{sec:new-kin-sectors}

The sector distances determine the relative weights of the FKS sectors associated with each emitter–emitted pair, and thus govern how the real-emission contribution is partitioned among them.
For matching beyond the first emission, it is useful for this assignment to follow the same ordering measure as the shower.
We therefore construct the distances to resemble the $\beta$-dependent ordering variable defined in Eq.~\eqref{eq:vgeneric}, i.e.~$v^2=\kappa_t^2\,e^{-2\beta \eta}$, with $\beta \geq 0$.
Thus $\beta=0$ gives a transverse-momentum-like measure, while increasing $\beta$ moves it towards a more angle-weighted ordering.
For the \LocalKt{} map, only $\beta>0$ is allowed.

We define the auxiliary variables $\kappa_t$ and $\eta$ entering the definition of $v$ as
\begin{subequations}
  \begin{align}
  \kappa_t^2 \,\equiv \,& \frac{\xi^2 Q_{\rm ref}^2}{4} y_{\rm eff}\,Y_{\rm eff} \label{eq:kteff}\\
e^{-2\eta} \,\equiv\, & \max\left(\frac{y_{\rm eff}}{Y_{\rm eff}}, \frac{\kappa_t^2}{\mu_{\rm sat}^2} \right), \label{eq:etaeff}
\end{align}
\end{subequations}
where $\xi$ is the FKS variable defined in Eq.~\eqref{eq:general-fks-xi}, i.e. the energy fraction of the emitted
parton $k$, while $y_{\rm eff}$ is related
through Eq.~\eqref{eq:fks-yeff} (see below)
to $y$ of Eq.~\eqref{eq:general-fks-y}, i.e. one minus the cosine of parton $k$ to the axis $\ea$.
Both are measured in the  $\Qref$ rest frame.

The effective angular variable $y_{\rm eff}$ is related to $y$ by
\begin{equation}
  y_{\rm eff}\equiv\begin{cases}
    \dfrac{y}{(1-\xi/\widetilde{\xi}_{\ell})^2} & {\text{\LocalKt FSR}},\\
    y &\text{otherwise},
  \end{cases}
  \label{eq:fks-yeff}
\end{equation}
where $\widetilde{\xi}_{\ell}$ is defined in Eq.~\eqref{eq:local_ximax}.
For the \Standard and \GlobalKt maps, $y$ directly measures $1-\cos\theta_{ik}$: since the collinear singularity is controlled by the opening angle $\theta_{ik}$ between the two daughters, for these maps $y\to{}0$ correctly parametrises the collinear limit.
For the \LocalKt FSR map, $y$ is instead written in terms of the angle between the radiated parton $k$ and the light-like direction $\li$, which coincides with the one of the pre-branching emitter $\widetilde p_i$.
In the soft limit, the directions of $\widetilde p_i$ and $p_i$ agree.
However, when $k$ is a hard collinear parton, $\theta_{\widetilde i k}$ can differ significantly from $\theta_{ik}$.
This mismatch justifies the introduction of $y_{\rm eff}$.
Since in the soft or collinear limit one has at leading power (see discussion in Sec.~\ref{sec:axis-daughter-sum}
or in Appendix~\ref{sec:along_daughter_mom}) $\theta_{\widetilde ik}=z\,\theta_{ik}$, using Eq.~\eqref{eq:app:z-alp} we
can write $z=1-\xi/\widetilde{\xi}_{i}$. For a massless emitter $\tpi=(1-\rho_j)\,\li$ and $\widetilde{\xi}_{i}=2\,(1-\rho_j)(\li\cdot\tQref)/\tQref^2$.
Since for a massive emitter hard collinear emissions are non-singular, instead of using the correct $\widetilde{\xi}_i$ value, we can use its massless projection $\widetilde{\xi}_{\ell}$ defined in Eq.~\eqref{eq:local_ximax}.
Therefore $y_{\rm eff}$ coincides with $1-\cos\theta_{ik}$ in the soft and in the collinear limits for all the maps.

In Eqs.~\eqref{eq:kteff} and~\eqref{eq:etaeff} we also introduce $Y_{\rm eff}$,  defined as
\begin{equation}
  Y_{\rm eff}\equiv\begin{cases}
    1+|1-y_{\rm eff}| & \text{absolute-angle convention},\\
    2 & \text{symmetric convention},
  \end{cases}
  \label{eq:Yeff}
\end{equation}
such that $\kappa_t$ does not vanish in the anti-collinear limit.
For $Y_{\rm eff}=2$, $\kappa_t$ coincides with the physical transverse momentum for collinear and soft-collinear emissions, while the absolute-angle convention ensures this also for soft wide-angle emissions.

The saturation scale \(\mu_{\rm sat}\) in Eq.~\eqref{eq:etaeff} ensures that hard-collinear emissions are ordered in transverse momentum, with \(v=\kappa_t(\kappa_t/\mu_{\rm sat})^\beta\) in the saturated region.
The transition to transverse-momentum ordering for hard-collinear ISR was introduced by the \PanScales{} collaboration in Ref.~\cite{vanBeekveld:2022zhl}, and refined in Ref.~\cite{vanBeekveld:2025lpz}, to minimise recoil effects induced by hard-collinear emissions more energetic than the hard scale of the Born process.

We are now ready to build the sector distance $d_{\{i,k\}}$ to reproduce the same angular and energy dependence as $v^2$:
\begin{equation}
  d_{\{i,k\}} = k_{t,ik}^{2}\,e^{-2\beta\eta_{\{i,k\}}},
  \label{eq:kinematic-sector-distance}
\end{equation}
with
\begin{subequations}
\begin{align}
  k_{t,ik}^{2}
    &= (1-c_{ik})(1+C_{ik})
       \begin{cases}
         E_k^2 & \text{if \(i\) is incoming or massive}\\
         \min(E_i^2,E_k^2)
           & \text{if \(i,k\) are massless final-state partons}
       \end{cases}
       \\[4pt]
  e^{-2\eta_{\{i,k\}}}
    &= \max\!\left(
         \frac{1-c_{ik}}{1+C_{ik}},
         \frac{k_{t,ik}^{2}}{\mu_{\rm sat}^{2}}
       \right).
\end{align}
\end{subequations}
The angles and energies in these expressions are again measured in the $Q_{\rm ref}$ rest frame.
The cosine $c_{ik}$ of the opening angle $\theta_{ik}$ is defined from the light-like axis $\ell_i$,
obtained starting from the real kinematics using an inverse map or, for ISR,
simply from the corresponding emitting beam. It reads
\begin{equation}
  1-c_{ik}\equiv
  \frac{p_k\cdot\ell_i\,Q_{\rm ref}^2}
       {(p_k\cdot Q_{\rm ref})(\ell_i\cdot Q_{\rm ref})}\,Z_{ik}^2,
  \quad
  Z_{ik}^{-1}=\begin{cases}
    \displaystyle\left[1-\frac{p_k\cdot Q_{\rm ref}}
    {(\ell_i\cdot Q_{\rm ref})(1-p_j^2/\widetilde s)}\right]
    & \text{\LocalKt FSR}\\
    1 & \text{otherwise}\\[2pt]
  \end{cases}
  \label{eq:kinematic-sector-angle}
\end{equation}
where $p_j$ the recoiler momentum.
The factor $Z_{ik}$ is the \LocalKt rescaling that we need in order for $1-c_{ik}$ to match
the effective angular variable $y_{\rm eff}$ entering $v^2$.
Finally, the behaviour of $Y_{\rm eff}$ of Eq.~\eqref{eq:Yeff} is achieved through $C_{ik}$, defined as $C_{ik}=|c_{ik}|$
in the absolute-angle convention and as $C_{ik}=1$ in the symmetric convention.

For final-state pairs with a massless emitter $i$, we also distinguish the two orientations using
\begin{equation}
  h(E_i,E_j)=\Theta(E_i-E_j),
  \label{eq:kinematic-sector-energy-ordering}
\end{equation}
with energies measured in the $Q_{\rm ref}$ rest frame.
This was present in the original FKS papers to disentangle the two $g\to gg$ soft singularities, but here we apply it to every final-state branching with a massless emitter.

To combine the theoretical robustness of a {\it sharp} implementation
with the computational advantages of a {\it smooth} one, we adopt a modified version of
Eq.~\eqref{eq:fks-sector-distances}, where, after defining
\begin{equation}
  d_{\min} \equiv \min_{\{i,k\}}\!\left(d_{\{i,k\}}\right),
\end{equation}
as the minimum among the QCD-allowed sector distances, we apply a
function $\mathcal{T}$ to both the numerator and denominator of the
sector function, such that
\begin{equation}
  \mathcal{P}_{(i,k)} = w_{\{i,k\}} \, h(E_i,E_k),
  \qquad
  w_{\{i,k\}} =
  \frac{\mathcal{T}\!\left(\frac{d_{\min}}{d_{\{i,k\}}}\right)}{\sum_{\{j,l\}}
    \mathcal{T}\!\left(\frac{d_{\min}}{d_{\{j,l\}}}\right)}.
  \label{eq:sharp-sector-function}
\end{equation}
The choice $\mathcal{T}(x) = \Theta(x-1)$ corresponds to the original sharp implementation of Ref.~\cite{Frixione:1995ms}, while the choice $\mathcal{T}(x) = x^p$ corresponds to the smooth implementation used \emph{e.g.}\ in Refs.~\cite{Frixione:2007vw,Frederix:2009yq}. Instead, we define
\begin{equation}
  \mathcal{T}\!\left(x\right) =
  \tilde{\Theta}\!\left(\frac{2(x-T)}{1-T}\right)
  \qquad
  \tilde{\Theta}\!\left(y\right) =
  \begin{cases}
    0, & y<0,
    \\
    \dfrac{y^2}{2}, & 0 \leq y < 1,
    \\
    1-\dfrac{(2-y)^2}{2}, & 1 \leq y < 2,
    \\
    1, & y \geq 2.
  \end{cases}
  \label{eq:kinematic-sector-smooth-theta}
\end{equation}
This means the sector weight is zero for $d_{\{i,k\}}\geq d_{\min}/T$, and $\mathcal T$ rises continuously to 1, reached at $d_{\{i,k\}}= d_{\min}$.

\subsubsection{Colour-improved sector functions}\label{sec:colour-sectors}
As discussed in Sec.~\ref{sec:fks-failures-colour}, standard FKS sector functions might lead to a selection of the wrong colour dipole from which the parton shower will start its evolution.
This is due to the fact that standard FKS sector distances depend only on the kinematics of the external particles. When several candidate emitters have comparable distances to an emission, the sector functions can give appreciable
weight to assignments that are incompatible with the leading-colour
flow. These assignments can give the shower the wrong set of
starting dipoles. We therefore modify the sector distances to
suppress assignments that are incompatible with the colour flow.

After writing the leading-colour (LC) squared amplitude
$R^{\scriptscriptstyle(\mathrm{LC})}$ for the real process as a sum over
the contributions $R^{\{c\}}$ from the different leading-colour flows
$c$
\begin{equation}
  R^{\scriptscriptstyle(\mathrm{LC})} = \sum_c R^{\{c\}},
\end{equation}
we change the sector distance definition to
\begin{equation}
  \label{eq:coloured_sector_function}
  \mathcal{T}\left(\frac{d_{\min}}{d_{\{i, k\}}}\right) \to \mathcal{T}\left(\frac{d_{\min}}{d_{\{i, k\}}}\right) {R_{ik}^{\scriptscriptstyle(\mathrm{LC})}}
  \qquad
  R_{ik}^{\scriptscriptstyle(\mathrm{LC})} =
  \begin{cases}
    \sum_{c \colon i \cup k} R^{\{c\}} & \text{$i$ or $k$ is a
      gluon},
    \\
    \sum_{c \colon i \not\mathrel{\cup} k} R^{\{c\}} & \text{$i$ and
      $k$ are not gluons},
  \end{cases}
\end{equation}
where $i \cup k$ means that $i$ and $k$ are colour connected, as it happens for a gluon emission, while $i \not\mathrel{\cup} k$ means they are not colour-connected, as it happens for a $g\to q \bar{q}$ splitting.
In this way, each sector distance is weighted with the inverse of the
sum of the $R^{\{c\}}$ terms whose colour flow $c$ is compatible with
$i$ and $k$ originating from the same QCD splitting.

This modification needs to be propagated to the soft limit of the sector functions, while their collinear limit stays unchanged.
If we consider the emission of a soft gluon $k$, the squared real matrix element becomes
\begin{equation}
  R_s = \frac{g_s^2}{2} \sum_{\substack{i,j \\ i \neq j}} B_{ij}
  \left( \frac{2 \widetilde p_i \cdot \widetilde p_j}{(\widetilde p_i \cdot k) (\widetilde p_j \cdot k)} -
  \frac{m_i^2}{(\widetilde p_i \cdot k)^2} - \frac{m_j^2}{(\widetilde p_j \cdot k)^2}
  \right),
\end{equation}
where $B_{ij}$ is the colour-correlated Born squared matrix element
of Eq.~\eqref{eq:fks-colour-born},
$\widetilde p_i$ and $\widetilde p_j$ are the Born momenta of the partons $i$ and $j$, and $p_i^2
= m_i^2$ and $p_j^2 = m_j^2$. In the leading-colour approximation
\begin{equation}
  B_{ij}^{\scriptscriptstyle(\mathrm{LC})} = \sum_c B_{ij}^{\{c\}} =
  \sum_c \frac{C_A}{2} \> B^{\{c\}} \delta^{\{c\}}_{i \cup j},
\end{equation}
where $B^{\{c\}}$ is the leading-colour squared matrix element for the
colour flow $c$, and $\delta^{\{c\}}_{i \cup j}$ is equal to 1 if the
parton $i$ is colour-connected to the parton $j$ in the colour flow
$c$, 0 otherwise. We can then write
\begin{equation}
  \sum_{c} R^{\{c\}} \to \frac{g_s^2}{2} \sum_c \frac{C_A}{2}
  B^{\{c\}} \sum_{\substack{i,j \\ i \neq j}} \delta^{\{c\}}_{i \cup
    j} \left( \frac{2 p_i \cdot p_j}{(p_i \cdot k) (p_j \cdot k)} -
  \frac{m_i^2}{(p_i \cdot k)^2} - \frac{m_j^2}{(p_j \cdot k)^2}
  \right).
 \label{eq:master_equation}
\end{equation}

For the soft sector $\{i,k\}$, with emitter $i$ and soft gluon $k$,
Eq.~\eqref{eq:coloured_sector_function} requires the soft limit of
$R_{ik}^{\scriptscriptstyle(\mathrm{LC})}$.
In Eq.~\eqref{eq:master_equation}, this implies that, at fixed colour flow, we need to consider only contributions where $k$ is emitted from the Born dipole(s) comprising $i$ and its colour partner $j$
\begin{equation}
   R^{\scriptscriptstyle(\mathrm{LC})}_{ik} \to \frac{g_s^2}{2}
  \sum_c \frac{C_A}{2} B^{\{c\}} \sum_{j \neq i} \delta^{\{c\}}_{i
    \cup j} \left(\frac{2 \widetilde p_i \cdot \widetilde  p_j}{(\widetilde p_i \cdot k) (\widetilde p_j \cdot k)}
  - \frac{m_i^2}{(\widetilde p_i \cdot k)^2} - \frac{m_j^2}{(\widetilde p_j \cdot k)^2}
  \right),
\end{equation}
where now the colour connection $\delta^{\{c\}}_{i\cup j}$ is meant at the level of the Born amplitude.

\section{Validation of the \flame subtractions}\label{sec:flame-validation}

\subsection{Phase-space contours}
\label{sec:flame-validation-lund}
We repeat the two-emission Lund-plane tests of
Secs.~\ref{sec:fks-failures-recoil} and~\ref{sec:fks-failures-frame}
with the \GlobalKt{} and \LocalKt{} maps and the ordering variable of
Sec.~\ref{sec:new-kin-sectors}. We use sharp (Sec.~\ref{sec:new-kin-sectors}), colour-improved sector
functions (Sec.~\ref{sec:colour-sectors}) and apply the
WTA energy condition of
Eq.~\eqref{eq:kinematic-sector-energy-ordering} to select the emitter in final-state
pairs with two massless partons.

\begin{figure}[!tb]
	\centering
  	\begin{subfigure}{\linewidth}
		\centering
		% Generated in code/dev_test/nll_map/runs-paper (make_all.sh),
		% commands in runs-paper/log/lund_contours_dy_global_isrdof-rapidity_x00183156_beta0_gap6_yeff2_no-sat_sect-sharp_WTA_with-colour.cmnd:
		% cmd: build-paper/bin/test_nll_lund_contours_DY --map global --beta 0 --eta1-gap 6 --yeff two --rec wta --sector sharp --colour on --x0 0.0183156
		% cmd: ./lund_contours_paper.py runs-paper/dat/lund_contours_dy_global_x0.0183156_beta0.0_yeff2_sharp_wta_gap6.0_colour.dat --fig-dir runs-paper/pdf --cmd-dir runs-paper/log --driver-cmd 'build-paper/bin/test_nll_lund_contours_DY --map global --beta 0 --eta1-gap 6 --yeff two --rec wta --sector sharp --colour on --x0 0.0183156' --xlim -20 20
		\includegraphics[width=\linewidth]{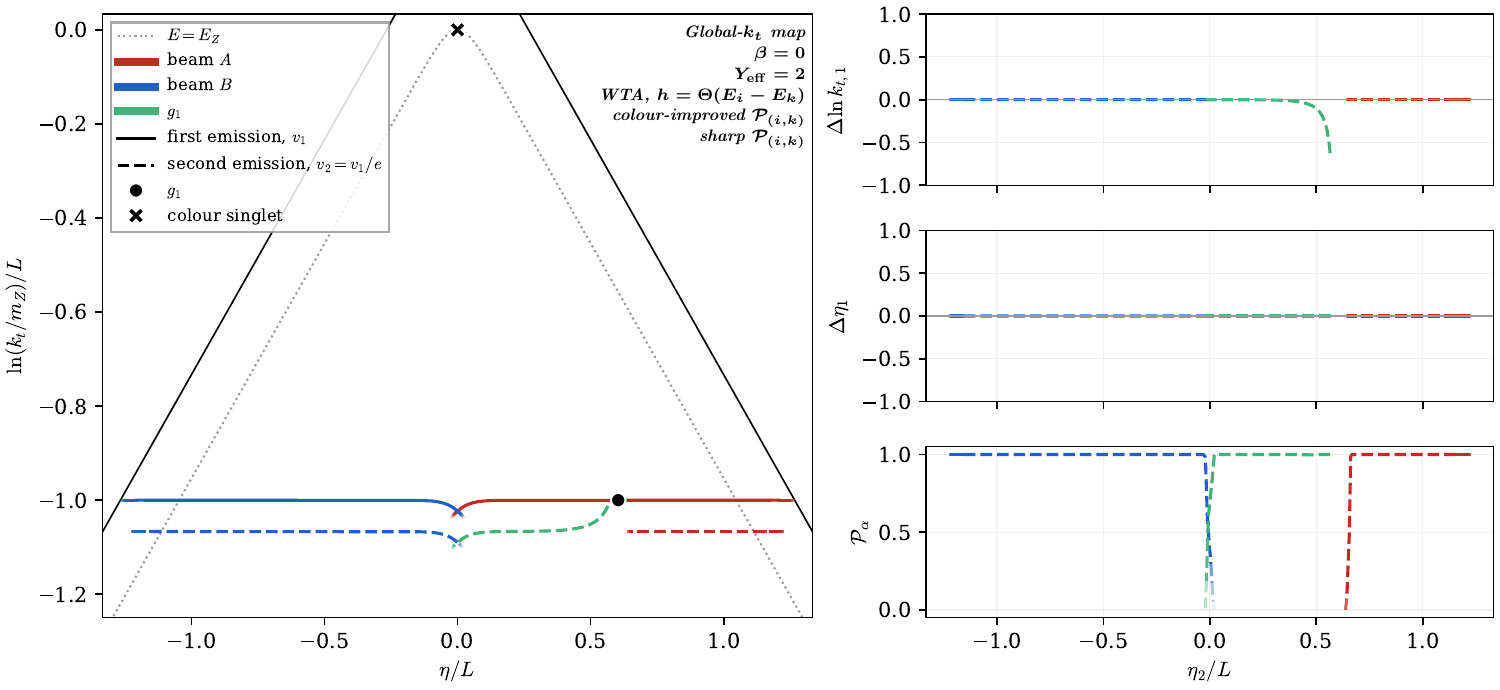}
		\caption{$Y_{\rm eff}=2$.}
		\label{fig:global-beta0-yeff-two}
	\end{subfigure}\\[2ex]
	\begin{subfigure}{\linewidth}
		\centering
		% Generated in code/dev_test/nll_map/runs-paper (make_all.sh),
		% commands in runs-paper/log/lund_contours_dy_global_isrdof-rapidity_x00183156_beta0_gap6_yeff0_no-sat_sect-sharp_WTA_with-colour.cmnd:
		% cmd: build-paper/bin/test_nll_lund_contours_DY --map global --beta 0 --eta1-gap 6 --yeff abs --rec wta --sector sharp --colour on --x0 0.0183156
		% cmd: ./lund_contours_paper.py runs-paper/dat/lund_contours_dy_global_x0.0183156_beta0.0_sharp_wta_gap6.0_colour.dat --fig-dir runs-paper/pdf --cmd-dir runs-paper/log --driver-cmd 'build-paper/bin/test_nll_lund_contours_DY --map global --beta 0 --eta1-gap 6 --yeff abs --rec wta --sector sharp --colour on --x0 0.0183156' --xlim -20 20
		\includegraphics[width=\linewidth]{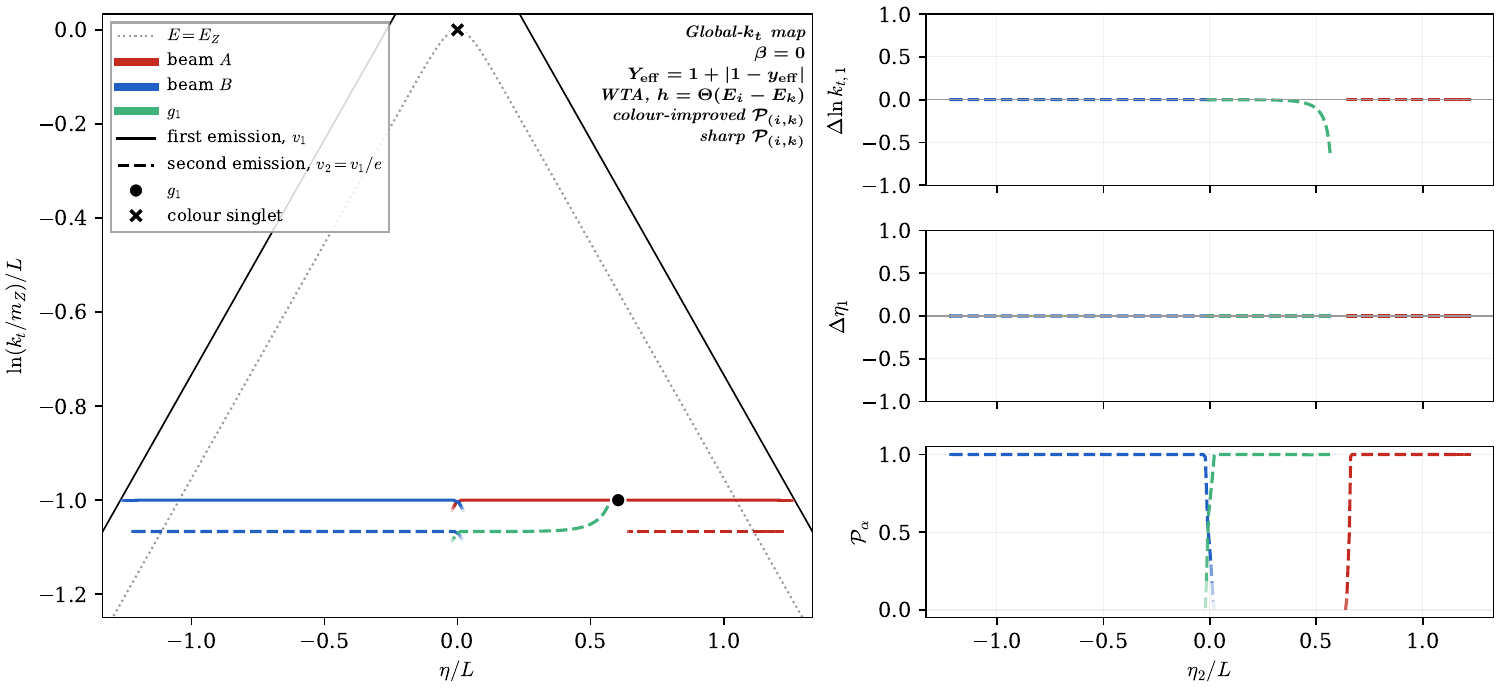}
		\caption{$Y_{\rm eff}=1+|1-y_{\rm eff}|$.}
		\label{fig:global-beta0-yeff-abs}
	\end{subfigure}
	\caption{Two successive emissions in $q\bar q\to Z$ with the
	  \GlobalKt{} map and $\beta=0$, in the same format as
	  Fig.~\ref{fig:standard-recoil}. Both panels use sharp,
	  colour-improved sector functions and WTA energy
	  ordering. The upper and lower panels use the symmetric and
	  absolute-angle conventions of Eq.~\eqref{eq:Yeff}, respectively.}
	\label{fig:global-beta0}
\end{figure}
We begin by considering the \GlobalKt{} variant with $\beta=0$.
Figure~\ref{fig:global-beta0} compares the two angular conventions
for $Y_{\rm eff}$ in Eq.~\eqref{eq:Yeff}, which enters the ordering
variable $v$ through $\kappa_t$ (Sec.~\ref{sec:new-kin-sectors}). The absolute-angle convention brings the second-emission
contour closer to constant physical $k_t$ around central rapidities,
where the emission is soft and at wide angle to the beams.
The recoil pattern is similar in both panels. Emission from either
beam leaves the first gluon's momentum nearly unchanged in this
configuration. When the first gluon emits, it keeps its direction and
shares its longitudinal momentum with the second gluon. The resulting
$\Delta\ln k_{t,1}$ vanishes for large rapidity separations,
(App.~\ref{app:recoil-g1-global}), as requested for NLL accuracy.
We remind the reader that the \LocalKt{} map cannot be used with $\beta=0$, because it would display the same recoil issues of the \Standard FKS map discussed in Sec.~\ref{sec:fks-failures-recoil}.

As the frame where we measure angles and energies is fixed, we can now safely use $\beta>0$.
\begin{figure}[!tb]
	\centering
	\begin{subfigure}{\linewidth}
		\centering
		% Generated in code/dev_test/nll_map/runs-paper (make_all.sh),
		% commands in runs-paper/log/lund_contours_dy_local_isrdof-rapidity_x00183156_beta05_gap4_yeff0_sat-30GeV_sect-sharp_WTA_with-colour.cmnd:
		% cmd: build-paper/bin/test_nll_lund_contours_DY --map local --beta 0.5 --eta1-gap 4 --sat-scale 0.3289920998030434 --rec wta --sector sharp --colour on --x0 0.0183156
		% cmd: ./lund_contours_paper.py runs-paper/dat/lund_contours_dy_local_x0.0183156_beta0.5_sat0.328992_sharp_wta_gap4.0_colour.dat --fig-dir runs-paper/pdf --cmd-dir runs-paper/log --driver-cmd 'build-paper/bin/test_nll_lund_contours_DY --map local --beta 0.5 --eta1-gap 4 --sat-scale 0.3289920998030434 --rec wta --sector sharp --colour on --x0 0.0183156'
		\includegraphics[width=\linewidth]{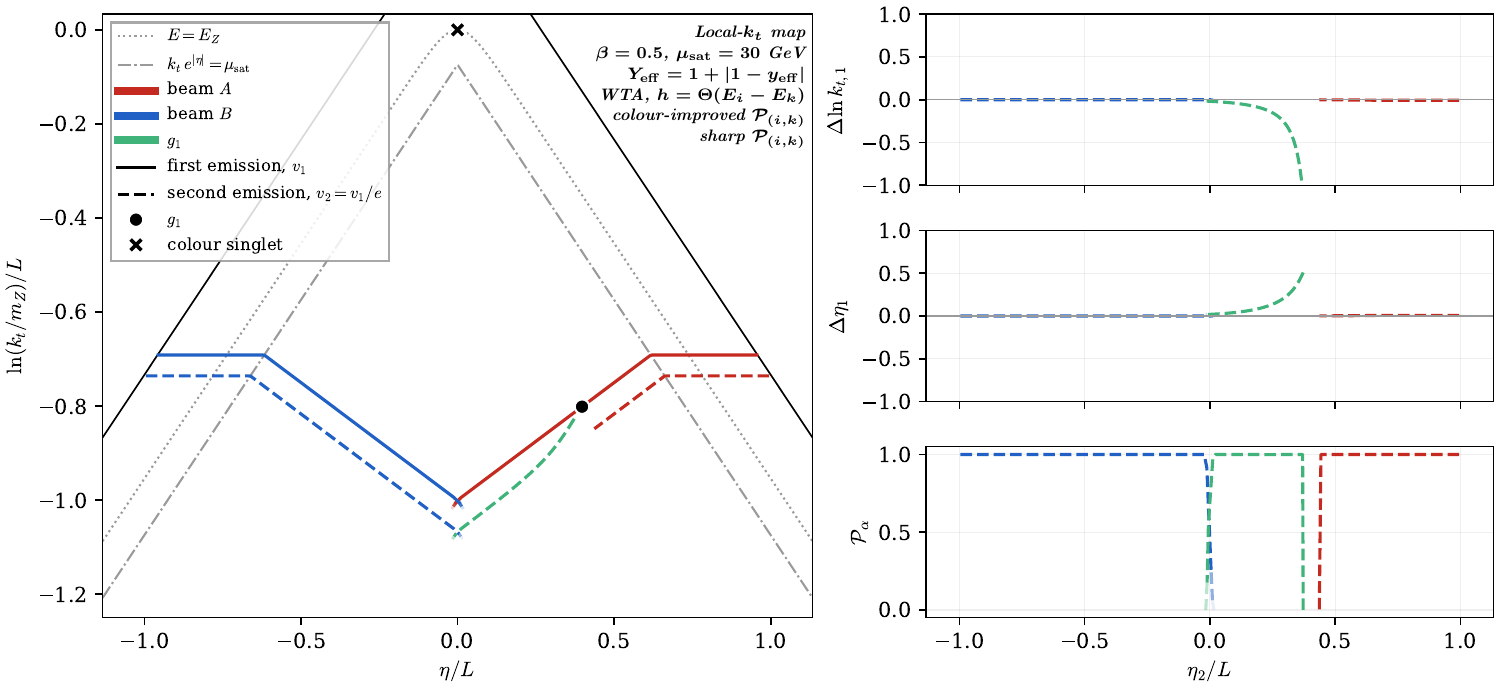}
		\caption{\LocalKt map.}
		\label{fig:local-beta05-sat}
	\end{subfigure}\\[2ex]
	\begin{subfigure}{\linewidth}
		\centering
		% Generated in code/dev_test/nll_map/runs-paper (make_all.sh),
		% commands in runs-paper/log/lund_contours_dy_global_isrdof-rapidity_x00183156_beta05_gap4_yeff0_sat-30GeV_sect-sharp_WTA_with-colour.cmnd:
		% cmd: build-paper/bin/test_nll_lund_contours_DY --map global --beta 0.5 --eta1-gap 4 --sat-scale 0.3289920998030434 --rec wta --sector sharp --colour on --x0 0.0183156
		% cmd: ./lund_contours_paper.py runs-paper/dat/lund_contours_dy_global_x0.0183156_beta0.5_sat0.328992_sharp_wta_gap4.0_colour.dat --fig-dir runs-paper/pdf --cmd-dir runs-paper/log --driver-cmd 'build-paper/bin/test_nll_lund_contours_DY --map global --beta 0.5 --eta1-gap 4 --sat-scale 0.3289920998030434 --rec wta --sector sharp --colour on --x0 0.0183156'
		\includegraphics[width=\linewidth]{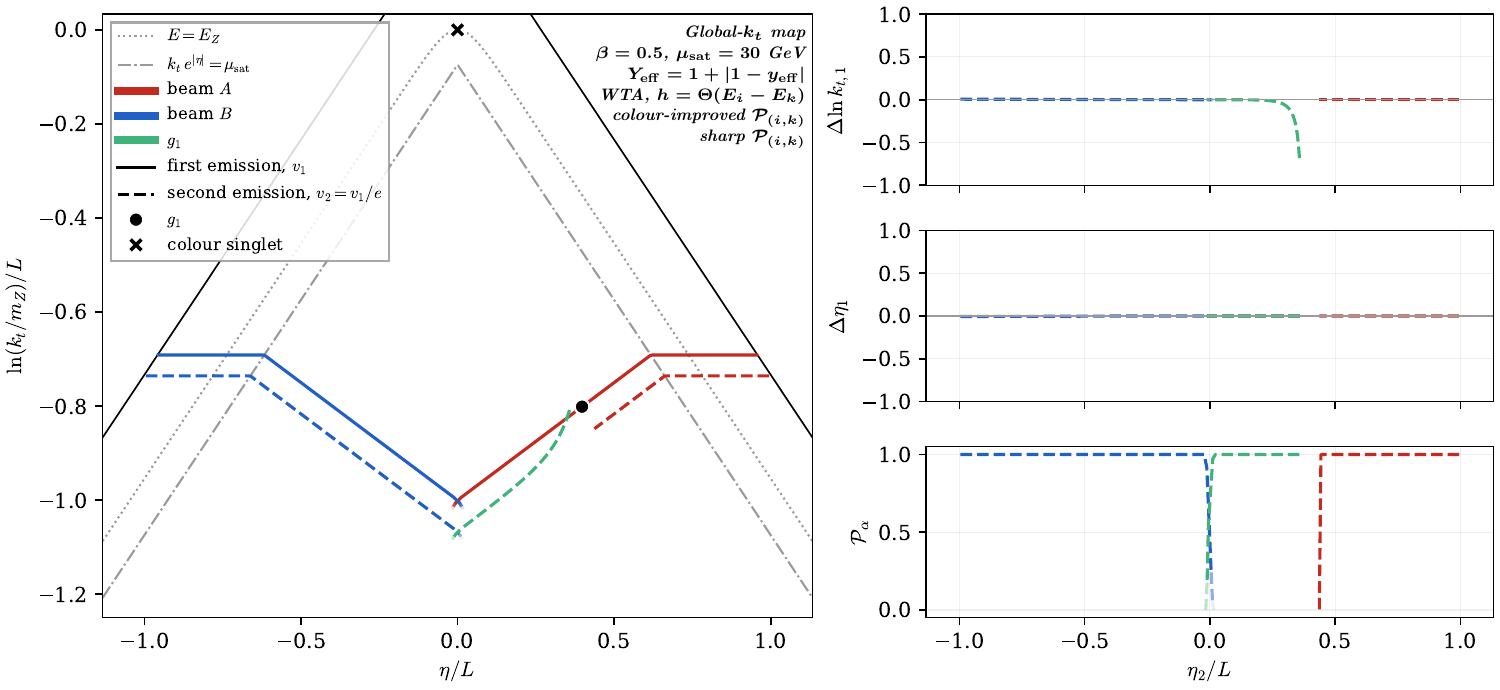}
		\caption{\GlobalKt map.}
		\label{fig:global-beta05-sat}
	\end{subfigure}
	\caption{Two successive emissions in $q\bar q\to Z$ with $\beta=1/2$
	  and the absolute-angle convention for $Y_{\rm eff}$, shown in the
	  format of Fig.~\ref{fig:standard-recoil}. Both maps use sharp,
	  colour-improved sector functions and WTA energy
	  ordering. The first emission is at $\tilde\eta_1\simeq 0.4L$,
	  with $L=15$. The dash-dotted curve marks the transition
	  $k_t e^{|\eta|}=\mu_{\rm sat}$ for beam-collinear radiation, with
	  $\mu_{\rm sat}=30$~GeV.}
	\label{fig:beta05-sat}
\end{figure}
Figure~\ref{fig:beta05-sat} compares the \LocalKt{} and \GlobalKt{}
maps at $\beta=1/2$. For both maps, the shifts in $\ln k_{t,1}$ and
$\eta_1$ are small when the emissions are widely separated in rapidity.

One important observation concerning the $\beta>0$ contours is that they flatten for very energetic emissions, where the saturation term in
Eq.~\eqref{eq:etaeff} dominates. In that region,
$v=\kappa_t(\kappa_t/\mu_{\rm sat})^\beta$ is a monotonic function of
$\kappa_t$ alone, so the ordering becomes transverse-momentum ordering.
For soft radiation the angular branch still governs the ordering,
which preserves the NLL behaviour. The transition limits the transverse
recoil that a hard-collinear emission can impart to the existing
final state, as discussed in App.~\ref{app:recoil-beam}. This follows
the approach used for hard-collinear ISR in
\PanScales{} showers~\cite{vanBeekveld:2022zhl,vanBeekveld:2025lpz}.
For the resolved-jet processes in Sec.~\ref{sec:flame-validation-nlo},
we take $\mu_{\rm sat}=30$~GeV, close to the fiducial jet transverse-momentum
thresholds. When a Born jet and an additional emission both lie on
the saturated branch, their ordering in $v$ is their ordering in
transverse momentum. This lets us identify the hardest jet at the
parton level with the highest-$p_t$ jet in the underlying Born.
Saturation also allows more efficient cuts on the underlying Born for
processes with jets in the final state, as discussed in the next
section using the bound in Eq.~\eqref{eq:born-generation-bound}.

\subsection{NLO cross sections and distributions}\label{sec:flame-validation-nlo}
In this section we validate the \flame implementation of the subtractions described above against the known NLO QCD results for few selected processes with four coloured external legs.
The \flame code, which will be made public in a forthcoming
publication~\cite{FLAME:inprep}, uses version 6 of the Les Houches
Accord PDF library (\textsc{LHAPDF6})~\cite{Buckley:2014ana} for PDFs
and, optionally, for the running of the strong coupling. It uses
\textsc{Kakuhen}~\cite{Huss:kakuhen} for Monte Carlo (MC) integration.
We compare the fiducial cross sections and differential distributions obtained with \flame to those from the public \powhegboxvt~\cite{Alioli:2010xd} event generator, which also relies on \textsc{LHAPDF6} but uses \textsc{Mint}~\cite{Nason:2007vt} for MC integration.

We consider $pp$ collisions at $\sqrt{s}=13.6$~TeV and work in the
five flavour scheme (5FS), except when $b$-jets are required in the
final state, in which case we use the four flavour scheme (4FS), with
$m_b=4.75$~GeV.  We use the \texttt{NNPDF40\_nnlo\_as\_01180} and
\texttt{NNPDF40\_nnlo\_as\_01180\_nf\_4} PDF
sets~\cite{NNPDF:2021njg}, respectively, and take the running of the
strong coupling from \textsc{LHAPDF6}.  We will always consider $\mu_F
= \mu_c$ and $\mu_R = 2 \mu_c$, where $\mu_c$ is the central scale, to
probe $\ln(\mu_R/\mu_F)$.  For the electroweak parameters we use $G_F=1.16639\times10^{-5}$~GeV$^{-2}$, $M_Z=91.1876$~GeV and $M_W=80.419$~GeV.
The width of the $Z$ boson is set to $\Gamma_Z=2.49$~GeV. Leptons are
treated as massless.  We build jets using the
\textsc{FastJet}~\cite{Cacciari:2011ma,Cacciari:2005hq} implementation
of the anti-$k_t$ algorithm~\cite{Cacciari:2008gp} with $R=0.4$
(AK04), and we require such jets to have $|\eta|<4.5$.

We consider the following processes:
\begin{itemize}
  \item \emph{Dijet production}, $pp\to jj$. We require at least two jets, with $p_{t,j_1}>30$~GeV for the leading and $p_{t,j_2}>20$~GeV for the subleading jet.\footnote{With symmetric cuts, $p_{t,j_1},p_{t,j_2}>p_{t,\min}$, the NLO dijet cross section is sensitive to the region $p_{t,j_1}\simeq p_{t,j_2}$, where real radiation is restricted and its cancellation against the virtual corrections is incomplete. As a consequence, the cross section is not a smooth function of the cuts, and the NLO correction can become unphysically large and negative~\cite{Frixione:1997ks,Banfi:2003jj}. Asymmetric cuts avoid this problem; see Ref.~\cite{Salam:2021tbm} for a more recent discussion, including the residual linear sensitivity to the transverse momentum of the dijet system.}
  The central scale is
  \begin{equation}
    \mu_c = \frac{1}{2}\sum_{i} p_{t,i}\,,
  \end{equation}
  where $i$ runs over all final-state partons.
  \item \emph{Bottom-pair production}, $pp\to b\bar b$, in the 4FS. We require at least two $b$-jets, defined as jets containing an odd number of $b$ and $\bar b$ quarks, with $p_{t,j}>30$~GeV. The central scale is
  \begin{equation}
    \mu_c = \frac{1}{2}\sum_{i} \sqrt{p_{t,i}^2+m_i^2}\,,
  \end{equation}
  where $i$ runs over all final-state partons.
  \item \emph{Off-shell $Z$-boson production in association with two jets}, $pp\to e^+e^-jj$. We require at least two jets with $p_{t,j}>30$~GeV, and a lepton pair with invariant mass $66~\text{GeV}<m_{ee}<116~\text{GeV}$ and rapidity $|y_{ee}|<2.5$. The central scale is
  \begin{equation}
    \mu_c = \frac{1}{2}\Big(m_{t,ee}+\sum_{i} p_{t,i}\Big)\,,\qquad m_{t,ee}=\sqrt{m_{ee}^2+p_{t,ee}^2}\,,
  \end{equation}
  where $i$ runs over all final-state partons.
\end{itemize}
In our comparisons we consider four setups:
\begin{itemize}
\item \textsc{Powheg Box} (black), which relies on the standard FKS implementation of Refs.~\cite{Frixione:2007vw,Alioli:2010xd}.
  In particular, we rely on the \texttt{dijet}~\cite{Alioli:2010xa}, \texttt{hvq}~\cite{Frixione:2007nw} and \texttt{Z2j}~\cite{Campbell:2013vha} user processes, with the sector-function settings of the respective example runcards. No quasi-collinear sector is included for massive partons.
\item \Standard (gold), i.e.~our implementation in \flame{} of
  the standard FKS subtraction, with the \Standard mappings of
  Sec.~\ref{sec:standard-fks-mappings-fsr}. We use sharp sector
  functions, Eq.~\eqref{eq:sharp-sector-function}, with threshold
  $T=0.01$ built from the sector distances of Eq.~\eqref{eq:kinematic-sector-distance} with $\beta=0$ and the absolute-angle convention, $C_{ik}=|c_{ik}|$.
  For final-state splittings of massless partons ($g\to gg$, $g\to
  q\bar q$ and $q\to qg$) we include both assignments of emitter and
  emitted parton.
  We do not use the WTA prescription, but instead we use $h(E_i,E_k)=E_i^2/(E_i^2+E_k^2)$,
  i.e.~$h_{\rm POWHEG}$ with $c=2$; at the same time the sharp
  energy factor $\min(E_i^2,E_k^2)$ in
  Eq.~\eqref{eq:kinematic-sector-distance} is replaced by
  $E_i^2E_k^2/(E_i^2+E_k^2)$.
  Heavy quarks give rise to a quasi-collinear sector, implemented following Ref.~\cite{Buonocore:2017lry}.
\item \GlobalKt{}(0) (blue), i.e.~the \GlobalKt mapping of
  Sec.~\ref{sec:recoil-safe-fks-mappings-fsr} with $\beta=0$ in
  Eq.~\eqref{eq:vgeneric}. The subtraction settings are as for the
  \Standard runs, except that: the two orientations of a massless
  final-state pair are separated by the energy ordering of
  Eq.~\eqref{eq:kinematic-sector-energy-ordering},
  $h(E_i,E_k)=\Theta(E_i-E_k)$ (WTA), with the energy factor
  $\min(E_i^2,E_k^2)$ of Eq.~\eqref{eq:kinematic-sector-distance}; we
  use the colour-improved sector functions of
  Sec.~\ref{sec:colour-sectors}; and we use the rapidity prescription
  of Sec.~\ref{sec:recoil-safe-fks-mappings-isr} to fix how the
  radiation recoil is distributed across the event, for initial-state
  splittings.
\item \LocalKt{}($\frac{1}{2}$) (red), i.e.~the \LocalKt mapping of
  Sec.~\ref{sec:recoil-safe-fks-mappings-fsr} with $\beta=1/2$ in
  Eq.~\eqref{eq:vgeneric}, where the angular variable is the rescaled
  $y_{\rm eff}$ of Eq.~\eqref{eq:fks-yeff}, i.e.~the sector distances
  include the factor $Z_{ik}$ of
  Eq.~\eqref{eq:kinematic-sector-angle}. The ordering variable uses
  the saturation scale $\mu_{\rm sat}=30$~GeV in
  Eq.~\eqref{eq:etaeff}, as in the \LocalKt{} contour test in
  Fig.~\ref{fig:local-beta05-sat}. All other settings are as for the
  \GlobalKt{}(0) runs.
\end{itemize}

A few remarks on the technical setup are in order.
For processes with two (quasi-)massless final-state partons at Born level, as all those considered here, we find that sharp sector functions, together with the inclusion of both assignments of emitter and emitted parton for massless final-state splittings, leave one sector completely free from anti-collinear singularities. With smooth sector functions, these would instead receive a non-vanishing weight and lead to spikes for $y\to2$; alternatively, as discussed in Ref.~\cite{Nason:2013uba}, these can be reduced by raising the power $p$ of the sector distances, which makes the smooth partition closer to a sharp one.
Thanks to this, we do not need to modify the sector functions using the singularity structure of the projected underlying Born, as done in Ref.~\cite{Campbell:2013vha} (see Sec.~\ref{sec:sector-functions}), which is instead crucial for the \textsc{Powheg Box} implementation of $V+2$-jet production.
Furthermore, we do not split the real cross section into a singular contribution and a non-singular remnant, although this option is supported by \flame{}.

Since the Born cross sections of some of the processes we consider are divergent, generation cuts on the underlying-Born kinematics are needed, and they must be looser than the analysis cuts, so that they do not bias the fiducial results.
For $\beta=0$, cuts on the transverse momenta of the Born partons, as commonly used in \textsc{Powheg Box}, are adequate. For $\beta>0$, instead, they must be adapted to the ordering variable: a real-emission event passing the analysis cuts can have an underlying Born in which a parton has a transverse momentum below the jet threshold, so that a transverse-momentum cut would remove part of the fiducial cross section.
For $V+2$-jet production, for example, we require the minimum of the ordering variable over the final-state partons, $p_{t,i}\max\!\big(e^{-|y_i-y_{\rm ref}|},\,p_{t,i}/\mu_{\rm sat}\big)^{\beta}$, and over the pairs of final-state partons, $k_{t,ij}\max\!\big((1-c_{ij})/(1+c_{ij}),\,k_{t,ij}^2/\mu_{\rm sat}^2\big)^{\beta/2}$ with $k_{t,ij}^2=\min(E_i^2,E_j^2)(1-c_{ij}^2)$, to exceed a value $v_{\min}$. Here $y_{\rm ref}$ is the rapidity of $Q_{\rm ref}$, and energies and angles are measured in its rest frame.
For $\beta>0$, $v_{\min}$ has to be chosen well below the jet
transverse-momentum threshold. With saturation, the single-parton
ordering variable obeys
\begin{equation}
  v \geq p_t\left(\frac{p_t}{\mu_{\rm sat}}\right)^\beta.
  \label{eq:born-generation-bound}
\end{equation}
This lower bound allows a larger $v_{\min}$ and reduces the number of
events generated outside the fiducial region.
For example, at $\beta=1/2$ and $p_t=1$~GeV, the saturated lower
bound is about $0.18$~GeV for $\mu_{\rm sat}=30$~GeV. Without
saturation, the beam-energy bound on the rapidity at
$\sqrt{s}=13.6$~TeV gives only $v\gtrsim p_t(p_t/\sqrt{s})^\beta
\simeq 0.009$~GeV.

\begin{figure}[tb!]
  \centering
  \includegraphics[width=\textwidth]{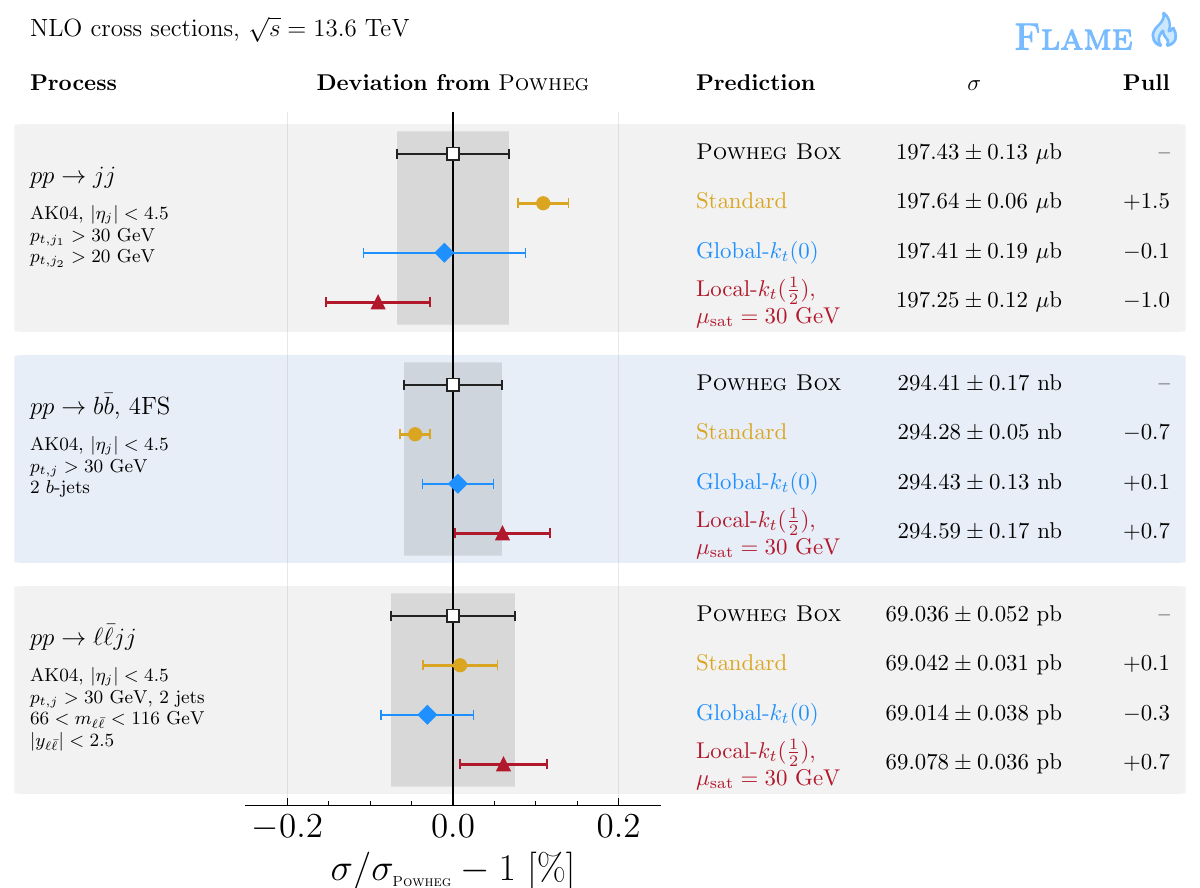}
  \caption{Fiducial NLO cross sections for dijet (top), $b\bar b$ (middle) and $Z$+2-jet (bottom) production at $\sqrt{s}=13.6$~TeV, with the cuts listed on the left. The central panel shows the relative deviation $\sigma/\sigma_{\textsc{Powheg}}-1$ of the \Standard (gold circles), \GlobalKt{}(0) (blue diamonds) and \LocalKt{}($\frac12$) (red triangles) \flame{} predictions from the \textsc{Powheg Box} one (black squares); the grey band is the MC uncertainty of the \textsc{Powheg Box} result. The table on the right lists the cross sections with their MC uncertainties, and the pull $(\sigma-\sigma_{\textsc{Powheg}})/\sqrt{\delta\sigma^2+\delta\sigma_{\textsc{Powheg}}^2}$.}
  \label{fig:xsec}
\end{figure}
The fiducial cross sections are collected in Fig.~\ref{fig:xsec}. For all three processes, the three \flame{} setups agree with \textsc{Powheg Box} at the per-mille level: the largest deviation is less than $0.2\%$, and all pulls are within $1.5$ standard deviations of the MC uncertainties. In particular, the \GlobalKt and \LocalKt subtractions, which differ from the \Standard one in the mapping, in the frame in which the radiation variables are defined, in the sector functions and, for \LocalKt, in the ordering variable, reproduce the same NLO cross section, as they should.

\begin{figure}[tb!]
  \centering
  \begin{subfigure}[t]{0.49\textwidth}
    \centering
    \includegraphics[width=\textwidth,page=2]{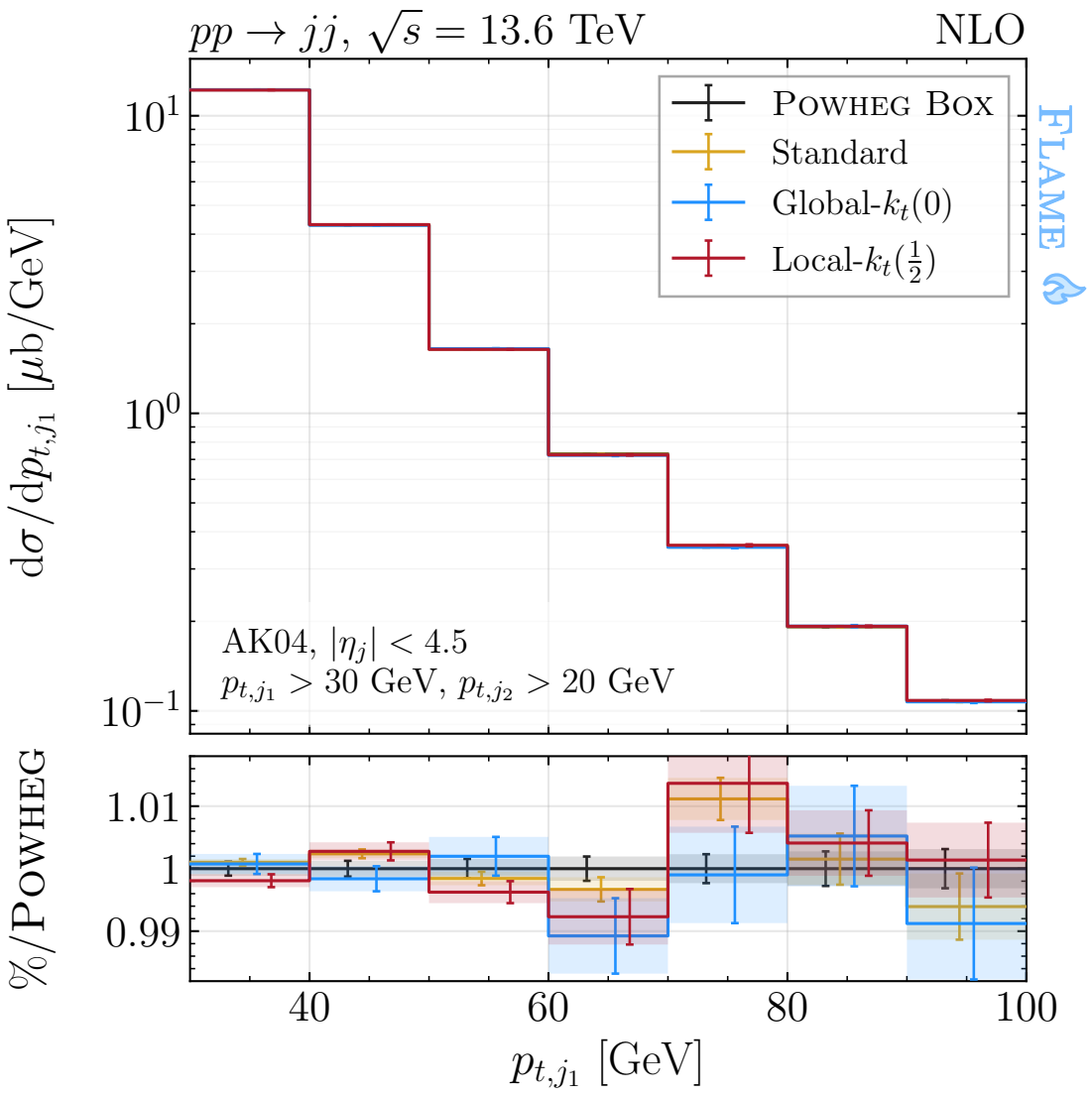}
    \caption{Dijet production.}
    \label{fig:distr-dijet}
  \end{subfigure}\hfill
  \begin{subfigure}[t]{0.49\textwidth}
    \centering
    \includegraphics[width=\textwidth,page=3]{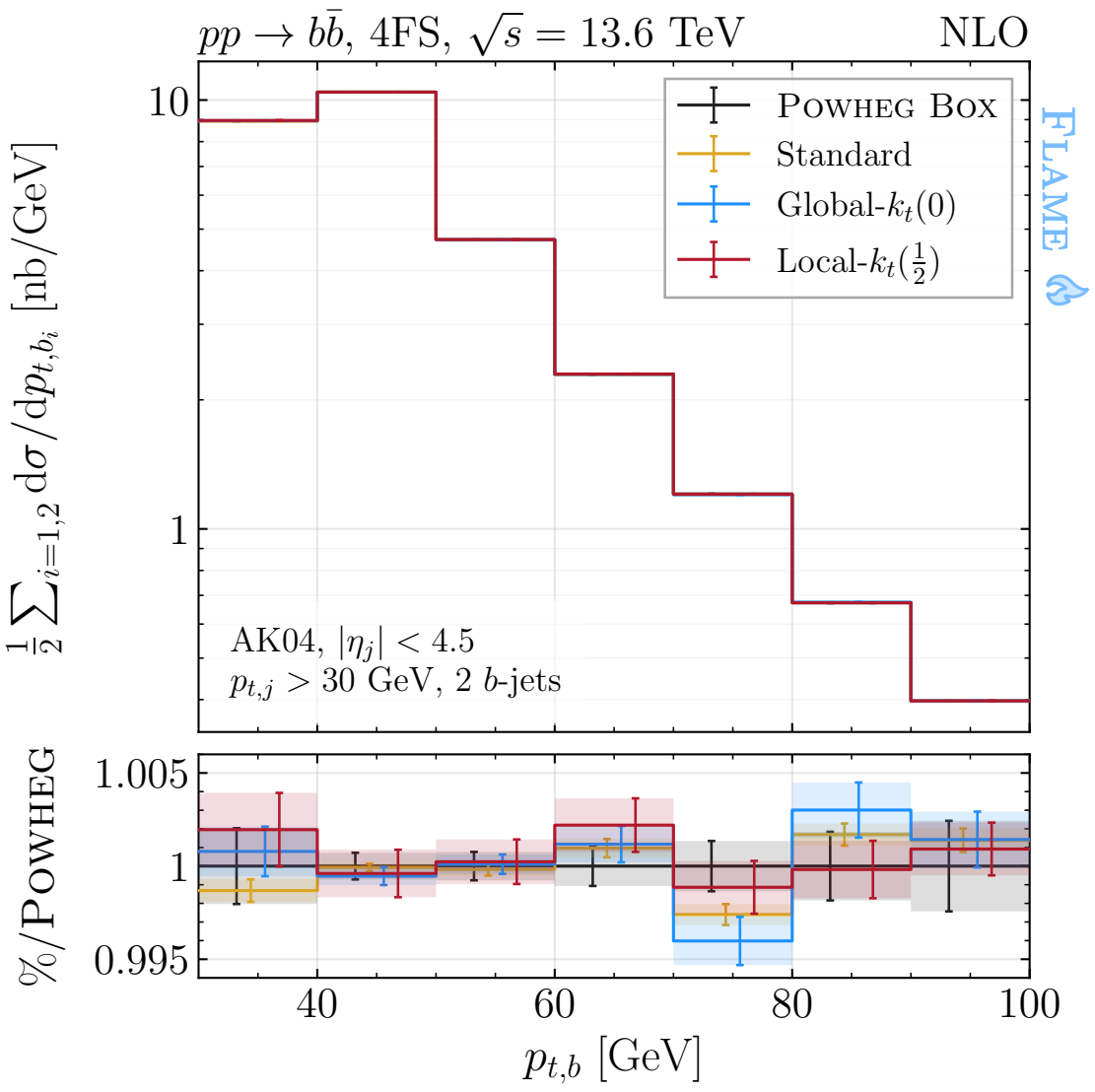}
    \caption{$b\bar b$ production.}
    \label{fig:distr-hvq}
  \end{subfigure}\\[1ex]
  \begin{subfigure}[t]{0.49\textwidth}
    \centering
    \includegraphics[width=\textwidth,page=4]{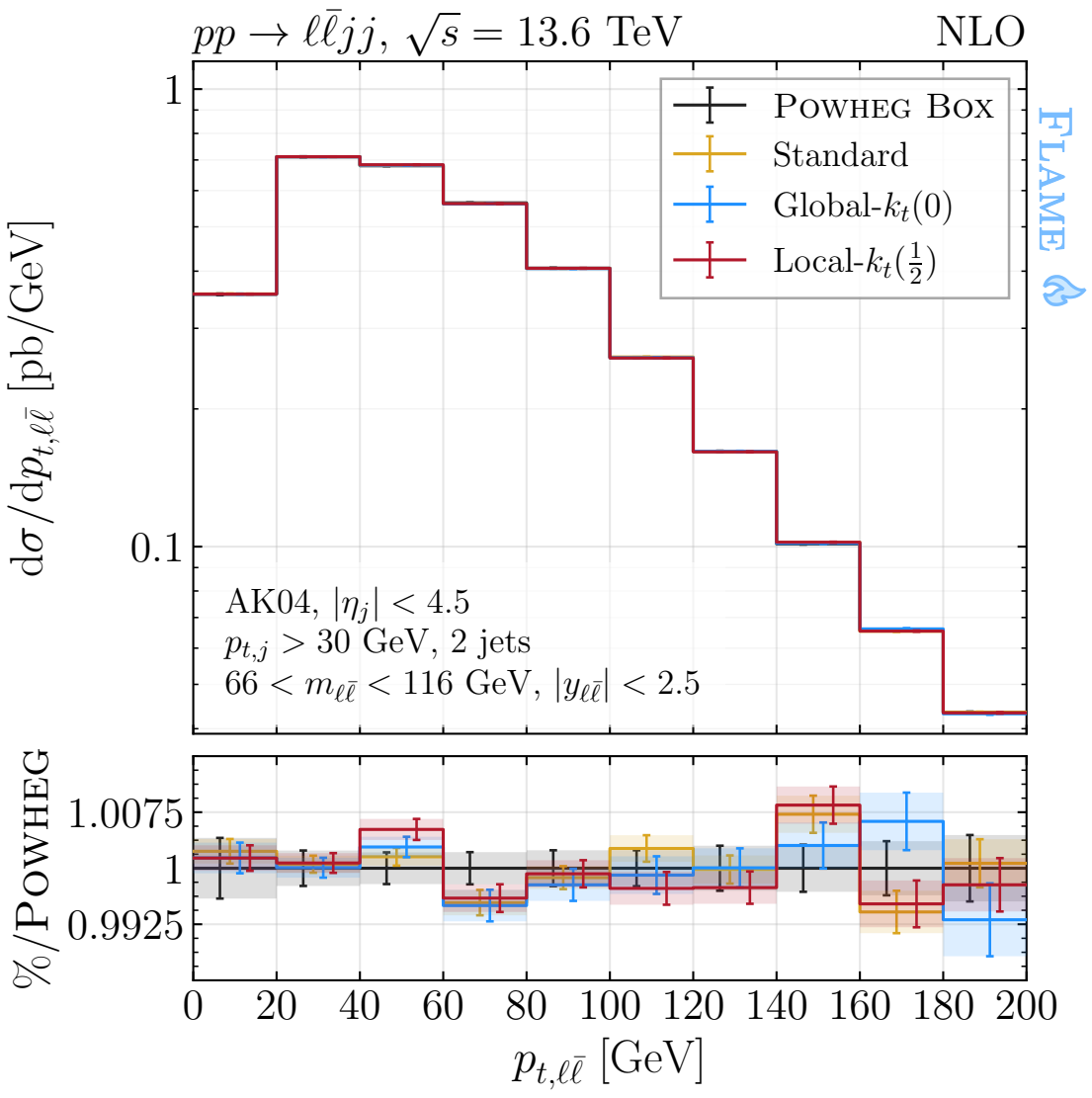}
    \caption{$Z$+2-jet production.}
    \label{fig:distr-z2j}
  \end{subfigure}
  \caption{NLO differential distributions at $\sqrt{s}=13.6$~TeV: (a) transverse momentum of the leading jet in dijet production; (b) average transverse momentum of the two $b$-jets in $b\bar b$ production; (c) transverse momentum of the lepton pair in $Z$+2-jet production. The upper panels show the \textsc{Powheg Box} (black), \Standard (gold), \GlobalKt{}(0) (blue) and \LocalKt{}($\frac12$) (red) predictions; the lower panels show their ratio to \textsc{Powheg Box}. Bands and error bars are MC uncertainties; in the ratio panels, the grey band is the uncertainty of the \textsc{Powheg Box} prediction.}
  \label{fig:distr}
\end{figure}
Figure~\ref{fig:distr} shows a representative differential distribution for each process: the transverse momentum of the leading jet for dijet production, the average transverse momentum of the two $b$-jets for $b\bar b$ production, and the transverse momentum of the lepton pair for $Z$+2-jet production. In all cases the \flame{} predictions agree with \textsc{Powheg Box} bin by bin within the MC uncertainties, at the level of $1$--$2\%$ in the ratio panels. We find a similar level of agreement for the other fiducial distributions we considered, such as the transverse momenta of the subleading jets and the jet pseudorapidities.

\section{Conclusions} \label{sec:conclusions}

Matching to showers with high logarithmic accuracy requires rethinking how the real-radiation phase space is organised in the underlying fixed-order calculation, especially for multi-jet final states~\cite{Hamilton:2023dwb,Hoche:2025gsb,vanBeekveld:2026vbp}. 
A key observation of this article is that this requirement constrains not only the mappings between phase spaces with different parton multiplicities, but also the sector functions used to identify the most singular contributions. 
In particular, these functions should respect the colour coherence properties embedded in dipole showers. 
This ensures that an emission described using fixed-order ingredients reproduces the corresponding parton-shower emission in the IR limit.

The FKS subtraction~\cite{Frixione:1995ms,Frixione:1997np} has proven highly effective for multiplicative matching~\cite{Frixione:2007vw,Alioli:2010xd}. 
Nonetheless, in Sec.~\ref{sec:fks-failures} we identified three issues that arise when its original formulation is used for this purpose: 
\begin{itemize}
\item[(i)] When the ordering variable $v$ is a transverse momentum, $v=\kappa_t$, the local
recoil from a second emission can change the momentum of an earlier
emission even when they are widely separated in rapidity (Sec.~\ref{sec:fks-failures-recoil});
\item[(ii)] The partonic CM frame where angles and energies are measured can be shifted by a hard-collinear
initial-state emission, changing the ordering of subsequent
radiation for a rapidity ($\eta$) dependent ordering variable $v=\kappa_t e^{-\beta \eta}$ with $\beta>0$ (Sec.~\ref{sec:fks-failures-frame});
\item[(iii)] A partition based only on kinematic distances can assign a soft gluon to an emitter incompatible with the leading-colour flow, even when
the emissions are strongly ordered.
The resulting colour information passed to the shower causes it to overpopulate the rapidity region between soft gluon emissions (Sec.~\ref{sec:fks-failures-colour}).
\end{itemize}
These issues can spoil the NLL and single-logarithmic accuracy of dipole showers.

To address these problems, we have developed two FKS subtraction schemes with recoil-safe maps (Sec.~\ref{sec:new-maps}), radiation variables defined in a fixed frame, and colour-aware sector functions based on the leading-colour decomposition of the squared real matrix element (Sec.~\ref{sec:colour-sectors}). 
In particular, the \GlobalKt{} map preserves the emitter direction and distributes the transverse recoil over the rest of the final state, allowing $\beta\geq0$. 
The \LocalKt{} map retains local recoil and satisfies the recoil condition for $\beta>0$. Both mappings natively support massive emitters. 
For final-state splittings involving two massless partons, we identify the softer parton as the emission, mimicking a jet-clustering procedure. We have also derived the necessary subtraction ingredients in Sec.~\ref{sec:new-subtr-ingr}.

Furthermore, we have constructed sector distances that follow the shower ordering variable and incorporate colour information from the leading-colour
decomposition of the real matrix element. 
The weight of each sector depends on the colour flows compatible with its splitting, suppressing incompatible emitter assignments. 
When more than one colour flow is allowed, their relative matrix-element weights also provide the information needed to choose which flow to pass to the shower.

We have illustrated the soft radiation pattern of the new maps and sector functions using two-emission Lund-plane contours in Sec.~\ref{sec:flame-validation-lund}. 
Finally, we have validated our implementation at NLO against \powhegbox{} for dijet~\cite{Alioli:2010xa}, heavy-quark pair~\cite{Frixione:2007nw} and $Z$+2-jet~\cite{Campbell:2013vha} production in hadron collisions. 
The differential distributions and fiducial NLO cross sections agree within MC uncertainties, with agreement at the per-mille level for the cross sections.

These subtraction schemes with colour-aware sectors will form the basis
of the \flame{} NLO plus parton shower (NLOPS) framework for
multiplicative matching to logarithmically accurate showers.
The framework will be released alongside a forthcoming companion publication on the \flame{} event generator~\cite{FLAME:inprep}.

\section*{Acknowledgements}
We thank Alexander Huss for support in the usage of the \textsc{Kakuhen} integrator.
We also thank Andrea Banfi, Melissa van Beekveld, Alexander Huss, Gavin Salam and Paolo Torrielli for useful conversations.
Finally, we thank Nicola Mosco for support with the local computational resources.
This research was supported by the Italian Ministry of University and Research (MUR) through the Fondo Italiano per la Scienza (FIS) grant FLAME (Codice Unico di Progetto, CUP: D53C24005480001).
Silvia Ferrario Ravasio and Alessandro Gavardi thank the Erwin-Schrödinger International Institute for Mathematics and Physics at the University of Vienna for partial support during the Programme “New Paradigms for Harnessing Quantum Field Theory at Colliders”, July 27 - August 28, 2026.

During the preparation of this manuscript, the authors used ChatGPT Sol~6.2
and Claude Opus~5.5 to improve the readability, grammar and \LaTeX{}
formatting of the text, to assist in writing the \textsc{Python} plotting
scripts, and to help check and debug the numerical code. The
authors reviewed and verified all output produced with the assistance
of artificial intelligence and take full
responsibility for the content of this publication.

\appendix

%======================================================================
\section{Subtraction terms}
\label{app:fks-subtrterms}
We provide in the following explicit expressions for the
subtraction terms in the
soft~\ref{app:soft-subtr}, FSR collinear~\ref{app:fsr-subtr},
ISR collinear~\ref{app:isr-subtr}, and soft-collinear~\ref{app:softcoll-subtr} limits. We discuss how different mapping features
impact their functional forms, and in particular the choice of the
reference vector $\Qref$ and the angle axis entering the definition of $y$
in Eq.~\eqref{eq:general-fks-y}.

\subsection{Soft subtraction term}
\label{app:soft-subtr}
The soft subtraction term is built from the eikonal approximation of
$\mathcal R_\alpha$ and the soft limit of the radiation phase space.
Both are Lorentz invariant, so the expressions below hold for any
future-directed time-like reference momentum $Q_{\rm ref}$, with $\xi$,
$y$ and $\phi$ defined in its rest frame.
%In particular, the momentum $\rpk$ has energy $\xi\sqrt{Q_{\rm ref}^2}/2$ there.
Changing $Q_{\rm ref}$ modifies the parametrisation and hence
the finite parts of the integrated subtraction terms at fixed $\xi_c$ and $y_c$, but not the result for the complete
cross section (which is independent of the UV cutoffs).
Since the real and underlying Born kinematics coincide
in the soft limit, we set $\Qref=\tQref$.
%evaluate the eikonal factor on the Born
%configuration and set $\Qref=\Qrefb$.

The soft approximation to the real density reads
\begin{equation}
 \mathcal R_{\rm s}=4\pi\alpha_s\left[
 \sum_{i\ne j}\frac{\widetilde p_i\!\cdot\widetilde p_j}
 {(\widetilde p_i\!\cdot \rpk^{\rm s})(\widetilde p_j\!\cdot \rpk^{\rm s})}\mathcal B_{ij}
 -\sum_{i\in{\rm FS}_m}\frac{m_i^2}{(\widetilde p_i\!\cdot \rpk^{\rm s})^2}C_i \mathcal B
 \right],
 \label{eq:app-fks-soft}
\end{equation}
where $\mathcal B_{ij}$ is the colour-correlated Born density of Eq.~\eqref{eq:fks-colour-born}.
Note that Eq.~\eqref{eq:app-fks-soft} is evaluated on the Born kinematics and that $\rpk^{\rm s}$
is the momentum of the emission in its soft limit, with energy $\xi\sqrt{\Qref^2}/2$.
The first sum is over ordered pairs
of distinct coloured legs, and it applies to sectors with
both massless and massive emitters, while
the second one only accounts for the diagonal
eikonal terms of massive final-state partons ${\rm FS}_m$.

For both initial- and final-state emitters, the soft limit of the
phase space factorises like
\begin{align}
 \mathd\mathbf\Phi_{n+1}&\xrightarrow{\xi\to0}
 \mathd\mathbf\Phi_n\,\mathd\Phi_{\rm rad}^{\rm s}, \quad\text{with} \nonumber\\
 \mathd\Phi_{\rm rad}^{\rm s}&=
 \frac{Q_{\rm ref}^2}{32\pi^2}\,\xi\,\mathd\xi\,\mathd y\,
 \frac{1}{\Gamma(1-\epsilon)}
 \left[\frac{Q_{\rm ref}^2\,\xi^2y(2-y)}{16\pi}\right]^{-\epsilon}
 \frac{\mathd\Omega_{2-2\epsilon}}{\Omega_{2-2\epsilon}}.
 \label{eq:app-fks-soft-phase-space}
\end{align}
Multiplying $\mathcal R_{\rm s}$ by the soft limit
$\mathcal P^{\rm s}_\alpha=\lim_{\xi\to0}\mathcal P_\alpha$ of the sector
function and combining with the soft limit of the Jacobian in
Eq.~\eqref{eq:fks-regular-density}, which can be read off
Eq.~\eqref{eq:app-fks-soft-phase-space}, gives, at $\epsilon=0$, the
soft density
\begin{equation}
 \mathcal S_\alpha(\xi,y,\phi)
 =\frac{Q_{\rm ref}^2\,\xi}{64\pi^3}\,
 \mathcal P_\alpha^{\rm s}\,\mathcal R_{\rm s}.
 \label{eq:app-fks-complete-soft}
\end{equation}
as defined in Eq.~\eqref{eq:fks-real-densities}.

\subsection{Final-state collinear subtraction term}
\label{app:fsr-subtr}
Consider a massless emitter $i$ and a massless emission $k$ becoming
collinear, with underlying Born momentum $\widetilde p_i\simeq p_i+p_k$.
For FSR the map leaves the incoming momenta
unchanged, so $Q_{\rm ref}=\widetilde Q_{\rm ref}$ exactly in the
collinear limit, and $\mathcal R_{\rm c}$ and $\mathcal B$ have the same
flux, incoming flavours and PDFs. We work in the $Q_{\rm ref}$ rest
frame, and define $z$ as the energy fraction retained by $i$,
\begin{equation}
  \label{eq:app:z-alp}
 z=\lim_{y\to{}0}\frac{E_i}{E_i+E_k}=\lim_{y\to{}0}\,\frac{p_i\cdot Q_{\rm ref}}{(p_i+p_k)\cdot Q_{\rm ref}},
\end{equation}
which at leading power coincides with the light-cone fraction of
the daughter $i$ along the collinear direction $\widetilde p_i$.
If $\widetilde E_i$ is the parent energy in the $Q_{\rm ref}$ rest frame,
we can write
\begin{equation}
 E_i=z\widetilde E_i,\quad E_k=(1-z)\widetilde E_i,\quad
 \xi=(1-z)\widetilde\xi_i,\quad
% \widetilde\xi_i=\frac{2\widetilde p_i\!\cdot\widetilde Q_{\rm ref}}{\widetilde Q_{\rm ref}^{\,2}},
 \qquad\text{so}\qquad 1-z=\frac{\xi}{\widetilde\xi_i}.
 \label{eq:app-fks-fsr-fractions}
\end{equation}
The Born energy fraction $\widetilde\xi_i$ is defined in
Eq.~\eqref{eq:fks-energy-fractions}.
In the collinear limit, the momentum $\rpk$ is typically parametrised as
\begin{align}
  \rpk=(1-z)\,\widetilde p_i + \widetilde k_\perp - \frac{\widetilde k_\perp^2}{1-z}\frac{\widetilde n}{2\,\widetilde p_i\cdot \widetilde n}\,,
\end{align}
with $\widetilde n$ an arbitrary direction, such that $\widetilde p_i\cdot \widetilde n\neq 0$, but where $\widetilde k_\perp\cdot \widetilde p_i=\widetilde k_\perp\cdot \widetilde n = 0$. The vector pair $(\nperpo,\,\nperpt)$
(and not $(\nperppo,\,\nperppt)$) are chosen such that the FKS variable $\phi$ can be interpreted as an azimuthal angle in the $\Qref$ frame.
Using the freedom in the choice of $\widetilde n$, we can identify $\widetilde n\equiv \Qref$. Moreover, in the collinear limit
our axis angle $\ea$ tends to $\widetilde p_i$ (and so $\li$,
see Eq.~\eqref{eq:born_momenta_sudakov_parametrisation} for $\rho_i=0$)
independently on whether it is aligned to the pre- or post-branching emitter.
Therefore, we can also set $\nperp\equiv\,\widetilde k_\perp^\mu/\sqrt{-\widetilde k_\perp^2}$.

%%%%%%%%%%%%%%

A collinear splitting is controlled by the Altarelli--Parisi splitting functions.
We refer to
$P_{ab}(z,\epsilon)$ as the spin-averaged unregularised Altarelli--Parisi
kernels in $d=4-2\epsilon$
dimensions~\cite{Catani:1996vz}, which reduce to those of
Ref.~\cite{Altarelli:1977zs} for $\epsilon\to0$; the first index
denotes the parton carrying the momentum fraction $z$. They can be expanded
such that
\begin{equation}
 P_{ab}(z,\epsilon)=P_{ab}(z)+\epsilon P_{ab}^{(\epsilon)}(z)
 +\mathcal O(\epsilon^2),
 \label{eq:app-fks-splitting-expansion}
\end{equation}
with
\begin{align}
 P_{qq}(z,\epsilon)&=C_F\left[\frac{1+z^2}{1-z}-\epsilon(1-z)\right],&
 P_{gq}(z,\epsilon)&=C_F\left[\frac{1+(1-z)^2}{z}-\epsilon z\right],\nonumber\\
 P_{qg}(z,\epsilon)&=T_F\left[1-\frac{2z(1-z)}{1-\epsilon}\right],&
 P_{gg}(z,\epsilon)&=2C_A\left[\frac{z}{1-z}+\frac{1-z}{z}+z(1-z)\right].
 \label{eq:app-fks-splitting-kernels}
\end{align}
Spin correlations, not accounted for in $P_{ab}(z,\epsilon)$,
are described by the four-dimensional coefficients
$\Delta P$, which vanish for a quark parent, but are non-zero for
a gluon parent and read for FSR
\begin{align}
 \Delta P^{\rm FSR}(g\to q\bar q)&=-4T_Fz(1-z),&
 \Delta P^{\rm FSR}(g\to gg)&=4C_Az(1-z)\,.%,\nonumber\\
% \Delta P^{\rm ISR}(q\to gq)&=4C_F\frac{1-z}{z},&
% \Delta P^{\rm ISR}(g\to gg)&=4C_A\frac{1-z}{z}.
 \label{eq:app-fks-fsr-spin-kernels}
\end{align}
%The ISR coefficients follow from the crossed FSR ones~\cite{Alioli:2010xd},
%\begin{equation}
% \Delta P^{\rm ISR}(g\to gg;z)=\frac{1}{z^2}\,\Delta P^{\rm FSR}(g\to gg;z),
% \qquad
% \Delta P^{\rm ISR}(q\to gq;z)=-\frac{C_F}{T_F}\frac{1}{z^2}\,
% \Delta P^{\rm FSR}(g\to q\bar q;z).
% \label{eq:app-fks-spin-crossing}
%\end{equation}
%The same kernels, including their $\mathcal O(\epsilon)$ terms, apply
%to initial- and final-state splittings in conventional dimensional
%regularisation.
%%%%%%%%%%%%%%%%
Then we can write the collinear limit of the real density as~\cite{Frixione:2007vw,Alioli:2010xd}
\begin{equation}
 \mathcal R_{\rm c}=\frac{8\pi\alpha_s}{2p_i\!\cdot p_k}\left[
 P_{ki}(1-z,\epsilon)\,\mathcal B
 +\Delta P_{ki}^{\rm FSR}(z,\epsilon)
 \left(n_{\perp\mu}n_{\perp\nu}+\frac{g_{\mu\nu}}{2(1-\epsilon)}\right)
 \mathcal B_i^{\mu\nu}\right],%\quad s_{ik}=2p_i\!\cdot p_k,
 \label{eq:app-fks-coll}
\end{equation}
where  $\mathcal B_i^{\mu\nu}$ refers to the spin-correlated Born density
and satisfies
$-g_{\mu\nu}\mathcal B_i^{\mu\nu}=\mathcal B$
%; its PDF-stripped counterpart is $B_i^{\mu\nu}$
(see Sec.~2.3 of Ref.~\cite{Alioli:2010xd}). The factor $1/[2(1-\epsilon)]$
is the inverse of the number $d-2=2(1-\epsilon)$ of transverse dimensions: it ensures that the
spin-correlated term vanishes upon averaging over the transverse
direction of $\rpk$.

To derive an expression for the collinear density $\mathcal C_\alpha^{\rm FSR}$ of Eq.~\eqref{eq:fks-real-densities},
two further ingredients are missing. First of all, the collinear limit of the sector functions must be
taken. Since for $y\to{}\,0$ the pair weight in Eq.~\eqref{eq:fks-sector-distances} tends to one,
one has
\begin{equation}
 \mathcal P_{(i,k)}\xrightarrow{i\parallel k}h(E_i,E_k)=h(z,1-z).
 \label{eq:fks-fsr-sector-collinear}
\end{equation}
We recall that if only one orientation of the pair is allowed, its collinear sector weight is one.
%We assume that the direction of $\widetilde p_i$ coincides with that of the sum of the two daughter momenta in the collinear limit.
As a second step, the collinear limit of  the radiation measure must be derived.
As we will see, such limit depends on whether the angular axis $\ea$ is chosen along $\rpi$
(as in the \Standard or \GlobalKt maps)
or $\rpik$ (as in the \LocalKt map). However,
in both cases, the kinematic upper bound on $\xi$ in the collinear limit is
given by $\ximaxcoll=\lim_{y\to 0} \xi_{\max}^{\{\alpha\}}(\mathbf\Phi_n,y,\phi)=\widetilde \xi_i$,
as it can be shown from Eqs.~\eqref{eq:fks-standard-ximax},~\eqref{eq:global_ximax}, and~\eqref{eq:local_ximax},
by setting $\rho_i=0$. With a WTA prescription (see Sec.~\ref{sec:wta}), this bound is
further reduced to $\ximaxcoll=\widetilde\xi_i/2$ for all mappings.
%\begin{equation}
%  \xi_m^{\rm c} = \lim_{y\to 0} \xi_{\max}^{\{\alpha\}}(\mathbf\Phi_n,y,\phi) =\widetilde \xi_i = \frac{2\widetilde p_i \cdot \widetilde Q_{\rm ref}}{\widetilde Q_{\rm ref}^{\,2}}.
%\end{equation}
%Sector functions may further reduce this bound; for instance, with $h(E_i,E_k)=\Theta(E_i-E_k)$ one has $\xi_m^{\rm c}=\widetilde\xi_i/2$, see Sec.~\ref{sec:soft-endpoint}.

\subsubsection{Axis along the post-branching emitter}
\label{sec:along_post_mom}
The \Standard FKS map and the \GlobalKt map measure $y$ with respect to the direction of the post-branching emitter, i.e.
$\ea^\mu=\rpi^\mu$, so that $y=1-\cos\theta_{ik}$, with $\theta_{ik}$ the angle formed by the spatial direction
of $\rpi$ and $\rpk$. This implies
\begin{equation}
s_{ik}\equiv 2p_i\!\cdot p_k=2z(1-z)\widetilde E_i^{\,2}y
 =\frac{\widetilde Q_{\rm ref}^{\,2}}{2}\,
 \xi(\widetilde\xi_i-\xi)y.
 \label{eq:app-fks-fsr-invariant}
\end{equation}
Starting from the factorised collinear phase space,
\begin{equation}
 \mathd\Phi_{\rm rad}^{\rm c,FSR}
 =\frac{S_\epsilon}{16\pi^2}\,
 \mathd s_{ik}\,\mathd z\,
 [s_{ik}\,z(1-z)]^{-\epsilon}
 \frac{\mathd\Omega_{2-2\epsilon}}{\Omega_{2-2\epsilon}},
% \qquad \mathcal N=\frac{(4\pi)^\epsilon}{\Gamma(1-\epsilon)},
 \label{eq:app-fks-fsr-invariant-phase-space}
\end{equation}
with $S_\epsilon$ given by Eq.~\eqref{eq:n_epsilon}, we obtain
\begin{equation}
 \mathd\Phi_{\rm rad}^{\rm c,FSR}\big|_{\ea=p_i}
 =\frac{S_\epsilon\,2^\epsilon}{32\pi^2}
 (\widetilde Q_{\rm ref}^{\,2})^{1-\epsilon}\,
 \xi^{1-2\epsilon}\left(1-\frac{\xi}{\widetilde\xi_i}\right)^{1-2\epsilon}\,
 \mathd\xi\,y^{-\epsilon}\mathd y\,
 \frac{\mathd\Omega_{2-2\epsilon}}{\Omega_{2-2\epsilon}}.
 \label{eq:app-fks-coll-phase-space}
\end{equation}
Combining this measure with Eq.~\eqref{eq:app-fks-coll} gives the four-dimensional density
\begin{equation}
 \mathcal C_\alpha^{\rm FSR}|_{\ea=\widetilde p_i}
 =\frac{\alpha_s(\mu_R)}{4\pi^2}\,
 \frac{h(z,1-z)}{\widetilde\xi_i\,y}\,
 \left[P_{ki}(1-z)\mathcal B+\Delta P_{ki}^{\rm FSR}(z)
 \left(n_{\perp\mu}n_{\perp\nu}+\frac{g_{\mu\nu}}{2}\right)\mathcal B_i^{\mu\nu}\right].
 \label{eq:app-fks-complete-coll}
\end{equation}
where $h(z,1-z)$ is given by Eq.~\eqref{eq:fks-fsr-sector-collinear}.

\subsubsection{Axis along the sum of the daughter momenta}
\label{sec:along_daughter_mom}
The \LocalKt map aligns $\ea$ with $\rpik$.
%Another choice is to align $n_i^\mu$ with the spatial direction of the momentum $p_i^\mu+p_k^\mu$ (up to $k_t^2$ terms).
Since this map conserves transverse momentum locally, this direction coincides with that of the Born emitter $\widetilde p_i$.
Defining $\theta_{\widetilde i k}$ as the angle between the pre-branching emitter and the emission spatial directions,
we have that $y = 1-\cos\theta_{\widetilde i k} \approx \theta_{\widetilde i k}^2/2$, and,
at leading power,
transverse-momentum conservation gives $\theta_{\widetilde i k}=z\theta_{ik}$. Thus
\begin{equation}
s_{ik}\equiv 2p_i\!\cdot p_k=\frac{\widetilde Q_{\rm ref}^{\,2}}{2}\,
 \frac{\xi\,\widetilde\xi_i^{\,2}}{\widetilde\xi_i-\xi}\,y.
 \label{eq:app-fks-fsr-born-axis-invariant}
\end{equation}
Applying this definition to Eq.~\eqref{eq:app-fks-fsr-invariant-phase-space}, at fixed $z$, yields
\begin{equation}
 \mathd\Phi_{\rm rad}^{\rm c,FSR}\big|_{\ea=\rpik}
 =\frac{S_\epsilon\,2^\epsilon}{32\pi^2}
 (\widetilde Q_{\rm ref}^{\,2})^{1-\epsilon}\,
 \frac{\xi^{1-2\epsilon}}{1-\xi/\widetilde\xi_i}\,
 \mathd\xi\,y^{-\epsilon}\mathd y\,
 \frac{\mathd\Omega_{2-2\epsilon}}{\Omega_{2-2\epsilon}}.
 \label{eq:app-fks-fsr-born-axis-phase-space}
\end{equation}
Finally, combining Eq.~\eqref{eq:app-fks-fsr-born-axis-phase-space}
with Eq.~\eqref{eq:app-fks-coll} gives
\begin{equation}
 \mathcal C_\alpha^{\rm FSR}\big|_{\ea=\rpik}
 =\frac{\alpha_s(\mu_R)}{4\pi^2}\,
 \frac{h(z,1-z)}{\widetilde\xi_i\,y}\,
 \left[P_{ki}(1-z)\mathcal B+\Delta P_{ki}^{\rm FSR}(z)
 \left(n_{\perp\mu}n_{\perp\nu}+\frac{g_{\mu\nu}}{2}\right)\mathcal B_i^{\mu\nu}\right].
 \label{eq:app-fks-fsr-born-axis-subtr}
\end{equation}
Even if now $y$ and $\phi$ are measured about a different angle axis $\ea$,
Eq.~\eqref{eq:app-fks-fsr-born-axis-subtr} has the same functional form as
Eq.~\eqref{eq:app-fks-complete-coll} in $d=4$ dimensions.
Nonetheless, as discussed in Appendix~\ref{sec:along_daughter_mom_2}, for $\epsilon\neq\,0$
the integrated collinear subtraction terms are affected by the choice of $\ea$.
Indeed, one has from Eqs.~\eqref{eq:app-fks-fsr-invariant-phase-space} and~\eqref{eq:app-fks-fsr-born-axis-phase-space}
\begin{align}
  \label{eq:radio_jac_different_born_axis}
  \frac{\mathd\Phi_{\rm rad}^{\rm c,FSR}\big|_{\ea=\rpik}}{\mathd\Phi_{\rm rad}^{\rm c,FSR}\big|_{\ea=\rpi}}=\,z^{2\epsilon}\,.
\end{align}
Since the factor $z^{-2\epsilon}$, which regulates the soft limit of
the daughter $i$, is now absent, the endpoint $z\to0$ is no
longer regulated dimensionally in sectors where $i$ can become soft.
The sector function must therefore
remove it, i.e. $h(z,1-z)$ must vanish for $z\to0$ sufficiently
fast. In our construction we choose $h(z,1-z)=\Theta(z-1/2)$,
so that the $(i,k)$ sector has $z>1/2$, while the complementary
ordering has $z<1/2$.

\subsection{Initial-state collinear subtraction term}
\label{app:isr-subtr}
We consider a massless incoming parton $c$ with momentum $\rpa$ that splits into the
emitted parton $k$ and the parton $a$ entering the underlying Born
process. The Born momentum is $\tpa=z\,\rpa$, so that $z$ is
the ratio of the Born to the real momentum fraction:
\begin{equation}
 z=\lim_{y\to{}0}\left(1-\frac{p_k\cdot Q_{\rm ref}}{\rpa\cdot Q_{\rm ref}}\right)\,=\,\lim_{y\to{}0}\,\frac{\tpa\cdot\tQref}{\rpa\cdot \tQref},
 \qquad\text{so that}\qquad
 z=1-\lim_{y\to{}0}\frac{\xi}{\xi_A}=\lim_{y\to{}0}\frac{\widetilde x_A}{x_A}\,,
 \label{eq:app-fks-isr-z}
\end{equation}
where $\xi_A=2\,(p_A\cdot\Qref)/\Qref^2$.
The relation $z=z(\xi)$ between $z$ and $\xi$ depends on $Q_{\rm ref}$,
as illustrated in Appendix~\ref{app:isr-1} and~\ref{app:isr-2}.
However, if $\widetilde x_A$ is the Born fraction of the emitting leg, the real one in the collinear
limit is $\widetilde x_A/z$, and the physical range is $\widetilde x_A\leq z\leq1$,
independently of $Q_{\rm ref}$.
For the same reason, one always has $\ximaxcoll=1-\widetilde x_A$ even without
knowing the exact relation $z=z(\xi)$.
In the $Q_{\rm ref}$ rest frame,
 the energies satisfy $E_k=(1-z)E_A$,
and one can write the invariant $2\,\rpk\cdot\rpa$ in the collinear limit
as
\begin{equation}
s_{Ak}\equiv2\rpa\!\cdot p_k=2E_AE_k\,y
 =\frac{Q_{\rm ref}^2\,\xi^2}{2(1-z)}\,y .
 \label{eq:app-fks-isr-generic-invariant}
\end{equation}

Turning to the real density, when two partons become collinear one can write~\cite{Frixione:2007vw,Alioli:2010xd}
\begin{equation}
 \mathcal R_{\rm c}=\frac{8\pi\alpha_s}{2p_A\!\cdot p_k}\,f_{c|A}(\widetilde x_A/z)f_{b|B}(\widetilde x_B)\left[
 P_{ac}(z,\epsilon)\widehat{\mathcal B}
 +\Delta P_{ac}^{\rm ISR}(z,\epsilon)
 \left(n_{\perp\mu}n_{\perp\nu}+\frac{g_{\mu\nu}}{2(1-\epsilon)}\right)\widehat{\mathcal B}_A^{\mu\nu}
 \right],
 \label{eq:app-fks-isr-coll}
\end{equation}
where $\widehat{\mathcal B}$ and $\widehat{\mathcal B}_A^{\mu\nu}$ are the PDF-stripped Born and spin-correlated Born terms.
Note that our formula for the collinear limit of the squared matrix element does not include
the conventional  $1/z$ factor, since it is written in terms of the Born flux factor $2\,\tpa\cdot\tpb$
(included in $\widehat{\mathcal B}$ and $\widehat{\mathcal B}_A^{\mu\nu}$), instead of the real one $2\,\rpa\cdot\rpb$,
which are related by $2\,\tpa\cdot\tpb=2\,z\,\rpa\cdot\rpb$.
Differently from the FSR case, $n_\perp$ can be identified with a
vector perpendicular to the beam direction regardless of $\Qref$
(see discussion in Sec.~\ref{sec:recoil-safe-fks-mappings-fsr}).
The unregularised spin-averaged kernels $P_{ac}(z,\epsilon)$ are defined as in Eq.~\eqref{eq:app-fks-splitting-kernels},
whereas the spin-correlated contribution, which is non-zero only for a gluon entering the Born process,
are given by
\begin{equation}
 \Delta P^{\rm ISR}_{gq}(z)=4C_F\frac{1-z}{z},\qquad
 \Delta P^{\rm ISR}_{gg}(z)=4C_A\frac{1-z}{z},\qquad
 \Delta P^{\rm ISR}_{qq}=\Delta P^{\rm ISR}_{qg}=0,
 \label{eq:app-fks-isr-spin-kernels}
\end{equation}
where $z$ is precisely the energy fraction retained by the Born leg. These follow from
the crossed FSR coefficients of Eq.~\eqref{eq:app-fks-fsr-spin-kernels}~\cite{Alioli:2010xd},
\begin{equation}
 \Delta P^{\rm ISR}_{gg}(z)=\frac{1}{z^2}\,\Delta P^{\rm FSR}(g\to gg;z),
 \qquad
 \Delta P^{\rm ISR}_{gq}(z)=-\frac{C_F}{T_F}\frac{1}{z^2}\,
 \Delta P^{\rm FSR}(g\to q\bar q;z),
 \label{eq:app-fks-spin-crossing}
\end{equation}
valid for the four-dimensional coefficients.

Since the sector functions tend to one in the collinear limit,
the last missing ingredient to construct
the collinear density of Eq.~\eqref{eq:fks-real-densities}
is the phase-space measure in such limit.
Using the invariant $s_{Ak}$, the radiation phase space,
including the Jacobian $\mathd \widetilde x_A/z$ of the real momentum fraction,
can be written in any reference frame as
\begin{equation}
 \mathd\Phi_{\rm rad}^{\rm c,ISR}=
 \frac{S_\epsilon}{16\pi^2}\,
 \frac{\mathd z}{z}\,(1-z)^{-\epsilon}\,
 \mathd s_{Ak}\,s_{Ak}^{-\epsilon}\,
 \frac{\mathd\Omega_{2-2\epsilon}}{\Omega_{2-2\epsilon}},
 \label{eq:app-fks-isr-generic-phase-space}
\end{equation}
with $S_\epsilon$ given by Eq.~\eqref{eq:n_epsilon}.

\subsubsection{Partonic CM frame}
\label{app:isr-1}
For $Q_{\rm ref}=p_A+p_B$, as for the standard FKS implementation,
the incoming partons have equal energies in the partonic CM frame.
Using Eq.~\eqref{eq:app-fks-isr-z} with $\xi_A=1$, together with Eq.~\eqref{eq:app-fks-isr-generic-invariant},
one obtains
\begin{equation}
 z=1-\xi,\qquad
 \Qref^2=\frac{\tQref^{\,2}}{1-\xi},\qquad
 s_{Ak}=\frac{\tQref^{\,2}}{2}\frac{\xi y}{1-\xi},
 \qquad 0\leq\xi\leq1-\widetilde x_A.
 \label{eq:app-fks-collinear-kinematics}
\end{equation}
At fixed Born momentum fractions, Eq.~\eqref{eq:app-fks-isr-generic-phase-space} becomes
\begin{equation}
 \mathd\Phi_{\rm rad}^{\rm c,ISR}=
 \frac{S_\epsilon\,2^\epsilon}{32\pi^2}
 (\widetilde Q_{\rm ref}^{\,2})^{1-\epsilon}
 \xi^{1-2\epsilon}(1-\xi)^{\epsilon-2}\,
 \mathd\xi\,y^{-\epsilon}\mathd y\,
 \frac{\mathd\Omega_{2-2\epsilon}}{\Omega_{2-2\epsilon}}.
 \label{eq:app-fks-isr-phase-space}
\end{equation}
Combining this measure with Eq.~\eqref{eq:app-fks-isr-coll} gives the four-dimensional density
\begin{equation}
 \mathcal C_\alpha^{\rm ISR}
 =\frac{\alpha_s(\mu_R)}{4\pi^2}\,
 \frac{f_{c|A}\big(\widetilde x_A/z\big)f_{b|B}(\widetilde x_B)}{(1-\xi)\,y}
 \left[P_{ac}(z)\widehat{\mathcal B}+\Delta P_{ac}^{\rm ISR}(z)
 \left(n_{\perp\mu}n_{\perp\nu}+\frac{g_{\mu\nu}}{2}\right)\widehat{\mathcal B}_A^{\mu\nu}\right]\,.
 \label{eq:app-fks-isr-subtr}
\end{equation}

\subsubsection{Beam frame}
\label{app:isr-2}
For $Q_{\rm ref}=P_A+P_B$, where $P_A$ and $P_B$ are the incoming beam momenta,
one can use Eq.~\eqref{eq:app-fks-isr-z} with $x_A=\widetilde x_A + \xi$
(from the collinear limits of $x_A$ in Eqs.~\eqref{isr:eq:other},
~\eqref{isr:eq:rapidity},
and~\eqref{isr:eq:long}, regardless of the recoiling prescription)
and Eq.~\eqref{eq:app-fks-isr-generic-invariant} to derive
\begin{equation}
 z=\frac{\widetilde x_A}{\widetilde x_A+\xi},\qquad
 \Qref^2=\tQref^{\,2},\qquad
 s_{Ak}=\frac{\tQref^{\,2}}{2}\,\xi\,(\widetilde x_A+\xi)\,y,
 \qquad 0\leq\xi\leq1-\widetilde x_A.
 \label{eq:app-fks-isr-lab-kinematics}
\end{equation}
Since $\mathd z/z=-\mathd\xi/(\widetilde x_A+\xi)$, Eq.~\eqref{eq:app-fks-isr-generic-phase-space} gives
\begin{equation}
 \mathd\Phi_{\rm rad}^{\rm c,ISR}=
 \frac{S_\epsilon\,2^\epsilon}{32\pi^2}
 (\tQref^{\,2})^{1-\epsilon}
 \xi^{1-2\epsilon}\,\mathd\xi\,y^{-\epsilon}\mathd y\,
 \frac{\mathd\Omega_{2-2\epsilon}}{\Omega_{2-2\epsilon}}.
 \label{eq:app-fks-isr-lab-phase-space}
\end{equation}
Combining this measure with Eq.~\eqref{eq:app-fks-isr-coll}, we finally obtain
\begin{equation}
 \mathcal C_\alpha^{\rm ISR}
 =\frac{\alpha_s(\mu_R)}{4\pi^2}\,
 \frac{f_{c|A}(\widetilde x_A+\xi)f_{b|B}(\widetilde x_B)}{(\widetilde x_A+\xi)\,y}
 \left[P_{ac}(z)\widehat{\mathcal B}+\Delta P_{ac}^{\rm ISR}(z)
 \left(n_{\perp\mu}n_{\perp\nu}+\frac{g_{\mu\nu}}{2}\right)\widehat{\mathcal B}_A^{\mu\nu}\right],
 \label{eq:app-fks-isr-lab-subtr}
\end{equation}
This reference momentum is used by the \GlobalKt and \LocalKt ISR mappings.

\subsubsection{Generic frame}
For both choices considered above, namely
the partonic and the beam CM frames, the collinear ISR subtraction term
can be written in a generic form as
\begin{subequations}
 \label{eq:app-fks-isr-subtr-v2}
 \begin{align}
 \mathcal C_\alpha^{\rm ISR}
 &=\frac{\alpha_s(\mu_R)}{4\pi^2}\,
 \frac{\partial\ln(1/z)}{\partial\xi}\,
 \frac{f_{c|A}(\widetilde x_A/z)f_{b|B}(\widetilde x_B)}{y}
 \left[P_{ac}(z)\widehat{\mathcal B}+\Delta P_{ac}^{\rm ISR}(z)
 \left(n_{\perp\mu}n_{\perp\nu}+\frac{g_{\mu\nu}}{2}\right)\widehat{\mathcal B}_A^{\mu\nu}\right],
 \nonumber\\
 z&=\begin{cases}
  1-\xi & \text{partonic frame},\\[2pt]
  \dfrac{\widetilde x_A}{\widetilde x_A+\xi} & \text{beam frame},
 \end{cases}
 \label{eq:app-fks-isr-z-generic}
 \end{align}
\end{subequations}
which highlights how fixing $\Qref$ only affects $\mathcal C_\alpha^{\rm ISR}$
through the relation $z=z(\xi)$: this enters implicitly
in all functions of $z$ and explicitly in the Jacobian factor $\partial\ln(1/z)/\partial\xi$.

\subsection{Soft--collinear overlap}
\label{app:softcoll-subtr}
The complete four-dimensional soft-collinear overlap can be obtained by taking the soft limit of the collinear density $\mathcal C_{\alpha}$, which reads
\begin{equation}
 \mathcal{SC}_\alpha
 =\frac{\alpha_s(\mu_R)}{4\pi^2}\,
 \frac{2C_A}{\xi y}\,\mathcal B.
 \label{eq:app-fks-complete-softcoll}
\end{equation}
The integration over $y$ and $\xi$ is performed over the domains
given in Eqs.~\eqref{eq:fks-subtrterms} and~\eqref{eq:fks-real-sub-finite}.

\section{Final-state collinear constants}
\label{app:fks-gammap}
The integrated final-state collinear subtraction term of a Born leg of
flavour $i$ is governed by moments of the unregularised $d$-dimensional splitting
kernels weighted by the $\epsilon$-dependent radiation phase space. The
coefficient of the $1/\epsilon$ pole is the Casimir $C_i$, and the
$\mathcal O(\epsilon^0)$ term is the collinear anomalous dimension
$\gamma_i$, which is independent of the phase-space map. The
$\mathcal O(\epsilon)$ term gives finite constants, $\gamma_i'$ and
$\gamma_i''$, that do depend on the choice of the axis angle
$\ea$. We give $\gamma_i'$ for the case where $\ea$ is aligned to the
post-branching emitter in
Appendix~\ref{sec:along_post_mom_2} and $\gamma_i''$ for $\ea$  along
the pre-branching emitter in Appendix.~\ref{sec:along_daughter_mom_2}.

\subsection{Standard constants}
\label{sec:along_post_mom_2}
If we define $1-y$ to be the cosine of the angle between the post-branching emitter and the emission, as described in Appendix~\ref{sec:along_post_mom},
the radiation phase space carries a factor
\begin{equation}
  \mathd\Phi_{\rm rad} \propto z^{-2\epsilon}(1-z)^{-2\epsilon}.
\end{equation}
Therefore we can write
\begin{align}
 I_q'(\epsilon)&=\int_0^1\mathd z\,[z(1-z)]^{-2\epsilon}P_{qq}(z,\epsilon)
 =-\frac{C_F}{\epsilon}-\gamma_q-\epsilon\gamma_q'+\mathcal O(\epsilon^2),
 \nonumber\\
 I_g'(\epsilon)&=\int_0^1\mathd z\,[z(1-z)]^{-2\epsilon}
 \left[\tfrac12P_{gg}(z,\epsilon)+n_lP_{qg}(z,\epsilon)\right]
 =-\frac{C_A}{\epsilon}-\gamma_g-\epsilon\gamma_g'+\mathcal O(\epsilon^2),
 \label{eq:app-fks-moments}
\end{align}
where $n_l$ is the number of light quarks, and
\begin{align}
 \gamma_q=\gamma_{\bar q}&=\frac32 C_F,
 &\gamma_g&=\frac{11C_A-4T_Fn_l}{6},\nonumber\\
 \gamma_q'=\gamma_{\bar q}'&=C_F\left(\frac{13}{2}-\frac{2\pi^2}{3}\right),
 &\gamma_g'&=C_A\left(\frac{67}{9}-\frac{2\pi^2}{3}\right)-\frac{23}{9}T_Fn_l.
 \label{eq:app-fks-gammas}
\end{align}

\subsection{Axis along the sum of the daughter momenta}
\label{sec:along_daughter_mom_2}
As discussed in Appendix~\ref{sec:along_daughter_mom}, when we define $1-y$ to be the cosine between $\rpk$ and $\rpik$,
we lose the soft regulator $z^{-2\epsilon}$ (see Eq.~\eqref{eq:radio_jac_different_born_axis}).
Consequently, the phase-space measure is no longer symmetric under the exchange of $i$ and $k$, i.e $z\leftrightarrow\,1-z$,
and the endpoint where $i$ is soft must be regulated by the sector function.
Any $h(z,1-z)$ that vanishes sufficiently fast for $z\to0$ achieves this, and individual integrated
subtraction terms will depend on the choice. We take
\begin{equation}
  h(z,1-z) = \Theta(z-1/2),
\end{equation}
After recombining all the sectors originating from the splitting of a given Born leg,
i.e. after summing over the two orientations $(i,k)$ and $(k,i)$ to reconstruct the full
$z$ range of integration, the dependence on the choice of $h(z,1-z)$ drops and one obtains
\begin{align}
 I_q''(\epsilon)&=\int_0^1\mathd z\,[\min(z,1-z)]^{-2\epsilon}P_{qq}(z,\epsilon)
 =-\frac{C_F}{\epsilon}-\gamma_q-\epsilon\gamma_q''+\mathcal O(\epsilon^2),
 \nonumber\\
 I_g''(\epsilon)&=\int_0^1\mathd z\,[\min(z,1-z)]^{-2\epsilon}
 \left[\tfrac12P_{gg}(z,\epsilon)+n_lP_{qg}(z,\epsilon)\right]
 =-\frac{C_A}{\epsilon}-\gamma_g-\epsilon\gamma_g''+\mathcal O(\epsilon^2),
 \label{eq:app-fks-moments-born-axis}
\end{align}
with
\begin{align}
  \gamma_q''&=C_F\left(\frac{7}{2}+3\ln 2-\frac{\pi^2}{3}\right),\nonumber\\
  \gamma_g''&=C_A\left(\frac{137}{36}+\frac{11}{3}\ln 2-\frac{\pi^2}{3}\right)
  -T_Fn_l\left(\frac{23}{18}+\frac{4}{3}\ln 2\right).
  \label{eq:app-fks-gammas-born-axis}
\end{align}

%======================================================================
\section{Recoil of a soft-collinear emission at leading power}
\label{app:recoil-laws}
We derive how a second emission $g_2$ displaces a first emission, denoted by $\tilde g_1$ before recoil and by $g_1$ afterwards, for the \Standard, \GlobalKt and \LocalKt maps, at leading power in the soft and collinear limits.
We consider as Born configuration $q\bar q\to Z$, with $Q$ the mass of the colour singlet, and a soft-collinear initial-state emission $\tilde g_1$ off beam $A$ with transverse momentum $\tilde{\vec{k}}_{t,1}$ with respect to the beam axis, rapidity $\tilde \eta_1\gg1$ and energy $\tilde E_1\ll Q$.
A second emission $g_2$, with $\vec k_{t,2}$ and $\eta_2$, is then generated off the resulting configuration.
We define
\begin{equation}
	r=\frac{k_{t,2}}{\tilde k_{t,1}},\qquad
	\psi=\angle(\vec k_{t,2},\tilde{\vec{k}}_{t,1}),\qquad
	\lambda=\frac{E_2}{\tilde E_1}.
	\label{eq:recoil-vars}
\end{equation}
For massless emissions $E_i=k_{t,i}\cosh\eta_i$, so that
\begin{equation}
	\lambda=\frac{k_{t,2}\cosh\eta_2}{\tilde k_{t,1}\cosh\tilde \eta_1}
	=r\,e^{-(\tilde \eta_1-|\eta_2|)}\,\frac{1+e^{-2|\eta_2|}}{1+e^{-2\tilde \eta_1}}
	\simeq r\,e^{-(\tilde \eta_1-|\eta_2|)},
	\label{eq:recoil-lambda}
\end{equation}
where, for $\tilde \eta_1\gg1$, the last factor lies between 1 and 2.
Hence $\lambda$ vanishes when the two emissions are widely separated in rapidity, at fixed $r$.\\
We use the massless parametrisation $p=k_t(\cosh\eta,\cos\phi,\sin\phi,\sinh\eta)$ and set $\psi=\phi_2-\tilde\phi_1=0$. The component of $\vec p_2$ along the direction of $\tilde g_1$ is $p_{2,\parallel}=E_2-\tilde p_1\cdot p_2/\tilde E_1$, so that the transverse momentum and the rapidity of $g_2$ with respect to $\tilde g_1$ are, exactly,
\begin{equation}
	\bigl(k_{t,2}^{(1)}\bigr)^2=E_2^2-p_{2,\parallel}^2=\frac{\tilde p_1\cdot p_2}{\tilde E_1}\Bigl(2E_2-\frac{\tilde p_1\cdot p_2}{\tilde E_1}\Bigr),
	\qquad
	\eta_2^{(1)}=\frac12\ln\frac{E_2+p_{2,\parallel}}{E_2-p_{2,\parallel}}.
	\label{eq:recoil-axis}
\end{equation}
For $\tilde \eta_1\gg1$ and $\psi=0$ they become
\begin{equation}
	k_{t,2}^{(1)}\simeq k_{t,2}(1-\mathrm{sign}(\eta_2)e^{-(\tilde \eta_1-|\eta_2|)}),
	\qquad
	\bigl|\eta_2^{(1)}\bigr|\simeq|\eta_2|-\ln\bigl(1-\mathrm{sign}(\eta_2)e^{-(\tilde \eta_1-|\eta_2|)}\bigr).
	\label{eq:recoil-axis-approx}
\end{equation}
When $g_2$ is at a much larger angle to the beam axis than $\tilde g_1$, in either hemisphere, the transverse momentum and the rapidity of $g_2$ with respect to $\tilde g_1$ therefore coincide with those with respect to the beam axis, up to corrections of order $e^{-(\tilde \eta_1-|\eta_2|)}$.
Transverse momenta along the beam axis are invariant under longitudinal boosts, so the results below do not depend on the frame in which the map is defined.
We define the recoil shifts
\begin{equation}
\Delta\ln k_{t,1}\equiv\ln(k_{t,1}/\tilde k_{t,1}), \quad \Delta\eta_1\equiv\eta_1-\tilde \eta_1, \quad \Delta\ln E_1\equiv\ln(E_1/\tilde E_1).
\end{equation}
Since $\tilde E_1=\tilde k_{t,1}\cosh\tilde \eta_1\simeq\tfrac12 \tilde k_{t,1}e^{\tilde \eta_1}$, $\Delta\eta_1=\Delta\ln E_1-\Delta\ln k_{t,1}$.

\subsection{Emission off $\tilde g_1$: \Standard and \LocalKt maps}\label{app:recoil-g1-local}
Since $g_1$ and $g_2$ are massless, their sum has an invariant mass $m^2=2p_1\cdot p_2$, which is positive unless they are exactly collinear, and cannot equal the massless $\tilde p_1$.
Both maps keep $\vec{p}_1+\vec p_2$ along $\tilde{\vec{p}}_1$ and balance energy and momentum with the rest of the event, so that $|\vec{p}_1+\vec p_2|$ is shorter than $|\tilde{\vec{p}}_1|$ by a relative amount $m^2/(2\tilde E_1^2)$.
Since $p_1\cdot p_2\leq2E_1E_2$, this is at most $2\lambda(1-\lambda)$, and we neglect it like the other corrections of order $\lambda$ below, so that $p_1+p_2=\tilde p_1$.
Since transverse momenta with respect to the beam axis and energies add, $\vec{k}_{t,1}=\tilde{\vec{k}}_{t,1}-\vec k_{t,2}$ and $E_1=\tilde E_1-E_2=(1-\lambda)\tilde E_1$.
Dividing by $\tilde k_{t,1}$ and $\tilde E_1$, and using $\Delta\eta_1=\Delta\ln E_1-\Delta\ln k_{t,1}$,
\begin{equation}
	\Delta\ln k_{t,1}=\ln\bigl|1-r\,e^{i\psi}\bigr|,\qquad
	\Delta\eta_1=\ln(1-\lambda)-\ln\bigl|1-r\,e^{i\psi}\bigr|,
	\label{eq:recoil-standard}
\end{equation}
where we restored the $\psi$ dependence.
Here $\vec k_{t,2}$ is measured with respect to the beam axis, while both maps generate $g_2$ with respect to $\tilde g_1$; by Eq.~\eqref{eq:recoil-axis-approx} the two transverse momenta coincide, so $r$ is the same in either case, up to corrections of order $e^{-(\tilde \eta_1-|\eta_2|)}$.
The two maps differ only in the variables used to generate $g_2$, which change Eq.~\eqref{eq:recoil-standard} by relative corrections of order $\lambda$.
Since $\lambda$ vanishes at large rapidity separation, Eq.~\eqref{eq:recoil-lambda}, the displacement reduces to $\Delta\ln k_{t,1}=-\Delta\eta_1=\ln\bigl|1-r\,e^{i\psi}\bigr|$: $g_1$ gives up the full transverse momentum of $g_2$, whatever the rapidity separation.

\subsection{Emission off $\tilde g_1$: \GlobalKt map}\label{app:recoil-g1-global}
In the \GlobalKt map the momentum of $g_1$ is proportional to that of $\tilde g_1$, Eq.~\eqref{map:eq:G-pi} with $\rho_i=0$, so $g_1$ keeps the direction of $\tilde g_1$, $\eta_1=\tilde \eta_1$, and the transverse momentum of $g_2$ is absorbed by the recoiler instead of $\tilde g_1$.
The momentum along the direction of $\tilde g_1$ is still shared between $g_1$ and $g_2$, so that $E_1=\tilde E_1-E_2=(1-\lambda)\tilde E_1$, up to corrections of order $\lambda$ as for the other maps.
Since $\tilde k_{t,1}=\tilde E_1/\cosh\tilde \eta_1$ at fixed $\tilde \eta_1$,
\begin{equation}
	\Delta\ln k_{t,1}=\ln(1-\lambda),\qquad \Delta\eta_1=0,
	\label{eq:recoil-global}
\end{equation}
and by Eq.~\eqref{eq:recoil-lambda} $\Delta\ln k_{t,1}$ vanishes like $\lambda\simeq r\,e^{-(\tilde \eta_1-|\eta_2|)}$ at fixed $r$: unlike Eq.~\eqref{eq:recoil-standard}, $g_1$ does not give up the transverse momentum of $g_2$.

\subsection{Emission off a beam}\label{app:recoil-beam}
In all three maps the transverse momentum of a $g_2$ emitted off a beam is absorbed by the whole recoiling final state $j$, which contains $\tilde g_1$, through a Lorentz transformation that preserves the rapidity of $j$ up to power corrections.
This shifts the transverse momentum of the first gluon by $\Delta\vec{k}_{t,1}=-c\,\vec k_{t,2}$, with
\begin{equation}
	c=\frac{\tilde p_1\cdot\tpj}{\tpj^2}\simeq\frac{\tilde E_1}{Q}\ \ \text{(\Standard)},\qquad
	c=\frac{\tilde p_1\cdot n}{\tpj\cdot n}\ \ \text{(\GlobalKt and \LocalKt)},
	\label{eq:recoil-beam-c}
\end{equation}
where $\tpj$ is the momentum of $j$ before $g_2$ and $n$ is the beam whose direction is kept, Eqs.~\eqref{bst:isr:global} and~\eqref{bst:isr:local}: $c\simeq2\tilde E_1/Q$ if $n$ is the beam opposite to $\tilde g_1$, and $c$ is suppressed by $e^{-2\tilde \eta_1}$ otherwise.
Since $\tilde \eta_1=\ln(\tilde p_1^+/\tilde k_{t,1})$ and $p_1^+\simeq\tilde p_1^+\simeq2\tilde E_1$ up to power corrections, at $\psi=0$
\begin{equation}
	\Delta\ln k_{t,1}=\ln(1-c\,r)\simeq-c\,r,\qquad
	|\Delta\eta_1|\simeq|\Delta\ln k_{t,1}|,
	\label{eq:recoil-beam}
\end{equation}
which depends on $\tilde g_1$ and on the beam that emits $g_2$, but not on $\eta_2$.
For a soft $\tilde g_1$, $c\lesssim2\tilde E_1/Q$ and $\Delta\ln k_{t,1}$ and $\Delta\eta_1$ are power suppressed.
They can be of order one only for a hard-collinear $\tilde g_1$, $\tilde E_1\sim Q$, and $k_{t,2}\sim \tilde k_{t,1}$, but this region is beyond NLL.

\paragraph{Connection with the phase-space contour tests}
The results above are given at fixed $r$, the natural variable for the maps, which do not depend on the ordering variable.
The NLL test of Sec.~\ref{sec:fks-failures} must instead follow the shower, which orders emissions in $v$, and takes the large rapidity separation at fixed $v_2/v_1$; with $v\simeq k_te^{-\beta|\eta|}$
\begin{equation}
	r=\frac{v_2}{v_1}\,e^{-\beta(\tilde \eta_1-|\eta_2|)}
	\label{eq:recoil-contour}
\end{equation}
falls with the separation for $\beta>0$.
Hence $\Delta\ln k_{t,1}$ and $\Delta\eta_1$ of the \Standard and \LocalKt maps, Eq.~\eqref{eq:recoil-standard}, survive over a rapidity range of order $L$ only for $\beta=0$, giving an $\alpha_s^2L^2$ term in Eq.~\eqref{eq:delta-sigma-recoil}, while for $\beta>0$, as for \GlobalKt at any $\beta$, they are confined to a finite range and contribute at most $\alpha_s^2L$.

%======================================================================
\section{NLL violations from the frame shift}
\label{app:plain-beta}
We derive the $\alpha_s^2L^2$ term of $\delta\Sigma_{\rm frame}$, Eq.~\eqref{eq:delta-sigma-frame}, for the \Standard FKS map with $\beta>0$ ordering in hadronic collisions, which we test numerically in Sec.~\ref{sec:fks-failures-frame}.
We consider Drell--Yan production at fixed colour-singlet mass $Q$ and the observable of Eq.~\eqref{eq:nll-observables},
\begin{equation*}
	O(\{k_i\})=\max_iO(k_i),\qquad
	O(k_i)=\begin{cases}k_{t,i}\,e^{-b_B|\eta_i|},&\eta_i<0,\\k_{t,i}\,e^{-b_A|\eta_i|},&\eta_i>0,\end{cases}
\end{equation*}
where $b_A\neq b_B$ are positive and $k_{t,i}$ and $\eta_i$ are measured with respect to the beam axis in the frame where the colour singlet has zero rapidity.
We neglect the recoil of the map on $g_1$, since for $\beta>0$ $\delta\Sigma_{\rm recoil}$ is at most of order $\alpha_s^2L$ (App.~\ref{app:recoil-laws}).

The \Standard map measures the ordering variable of Eq.~\eqref{eq:vgeneric} in the partonic CM frame, so in the collinear limit $v\simeq k_te^{-\beta|\eta-Y|}$, where $Y$ is the rapidity of the partonic CM frame.
At Born level the two frames coincide, $Y=0$.
A hard-collinear emission $g_1$ off beam $A$, with momentum fraction $z$, changes $x_A\to x_A/z$ and boosts the partonic CM frame by $\Delta Y=\tfrac12\ln(1/z)$, which stays finite as $k_{t,1}\to0$ at fixed $z$.
For a soft-collinear emission $g_2$ of fixed momentum $k_2$, the ordering variables without and with $g_1$ are $v_2=k_{t,2}e^{-\beta|\eta_2|}$ and $v_2'=k_{t,2}e^{-\beta|\eta_2-\Delta Y|}$, and for $|\eta_2|\gg\Delta Y$
\begin{equation}
	\Delta_2\equiv\ln\frac{v_2'}{v_2}=
	\begin{cases}-\beta\Delta Y,&\eta_2<0,\\+\beta\Delta Y,&\eta_2>0.\end{cases}
	\label{eq:shift}
\end{equation}

At order $\alpha_s^2$, with $g_1$ hard-collinear and $g_2$ soft-collinear, $\Sigma$ receives four contributions, RR, RV, VR and VV. The letters R and V denote real and virtual emissions, with the first letter referring to $g_1$. A virtual emission contributes minus the integral of the real one over the same ordered phase space.
We write $d\mathcal P_{12}=d\mathcal P_1\,d\mathcal P_2$ for the product of the emission probabilities and $U_i\equiv U(k_i)=\Theta(O_{\rm cut}-O(k_i))$ for the acceptance of emission $i$. For the widely separated emissions relevant at NLL, $U(k_1,k_2)=U_1U_2$.
With $g_1$ ordered first, the four contributions are
\begin{align*}
	\mathrm{RR}: &\quad +\int d\mathcal P_{12}\,U_1U_2\,\Theta'_{12}, &
	\mathrm{RV}: &\quad -\int d\mathcal P_{12}\,U_1\,\Theta'_{12},\\
	\mathrm{VR}: &\quad -\int d\mathcal P_{12}\,U_2\,\Theta_{12}, &
	\mathrm{VV}: &\quad +\int d\mathcal P_{12}\,\Theta_{12},
\end{align*}
with $\Theta_{12}=\Theta(\ln(v_1/v_2))$ and $\Theta'_{12}=\Theta(\ln(v_1/v_2)-\Delta_2)$.
Only a real $g_1$ boosts the frame, so RR and RV order $g_2$ with $v_2'$, while VR and VV are the same as in the independent-emission limit.
The opposite history, with $g_2$ first, is unchanged at this accuracy, since a soft $g_2$ boosts the frame by a power-suppressed amount.
Subtracting the independent-emission limit, in which all four terms contain $\Theta_{12}$, gives
\begin{equation}
	\delta\Sigma_{\rm frame}=\int d\mathcal P_{12}\,U_1(U_2-1)\,\big(\Theta'_{12}-\Theta_{12}\big),
	\label{eq:rv}
\end{equation}
which is Eq.~\eqref{eq:delta-sigma-frame} with $U(k_1,k_2)=U_1U_2$ and $U(k_1)=U_1$.
Only accepted hard-collinear emissions $g_1$ and vetoed emissions $g_2$ contribute.
At NLL, $\Theta'_{12}-\Theta_{12}=-\Delta_2\,\delta(\ln(v_1/v_2))$, and with $d\mathcal P_2=(2C_F\alpha_s/\pi)\,d\ln v_2\,d\eta_2$,
\begin{equation}
	\delta\Sigma_{\rm frame}=\frac{2C_F\alpha_s}{\pi}\int d\mathcal P_1\,U_1
	\left.\int d\eta_2\,\Delta_2(1-U_2)\right|_{v_2=v_1}.
	\label{eq:master}
\end{equation}

To illustrate the effect, we choose $b_B=\beta$ and $b_A=2\beta$ in Eq.~\eqref{eq:nll-observables}.
However, we expect a similar effect for any $0<b_B\le\beta < b_A$.

We define $t=\ln(Q/v_1)$, with $L$ as in Sec.~\ref{sec:fks-failures}. At fixed $z$, $E_1\sim Q$ implies $t\simeq(1+\beta)\eta_1$ and $\ln(Q/O(k_1))\simeq(1+2\beta)\eta_1$. Thus $g_1$ passes the cut $U_1$ (i.e.~$O(k_1)<O_{\rm cut}$) for $t>t_{\min}=(1+\beta)L/(1+2\beta)$.
As shown in Fig.~\ref{fig:geometry}, along the unshifted contour $v_2=v_1$, $\ln(Q/k_{t,2})=t-\beta|\eta_2|$ and the soft phase space extends to $|\eta_2|\simeq t/(1+\beta)$. For $\eta_2<0$, $\ln(Q/O(k_2))=t$, whereas for $\eta_2>0$ it equals $t+\beta\eta_2$. The vetoed rapidity lengths (Fig.~\ref{fig:geometry}) are therefore
\begin{equation}
 \ell_B=\frac{t}{1+\beta},\qquad \ell_A=\frac{L-t}{\beta},\qquad
 t_{\min}<t<L,
\end{equation}
and both vanish for $t>L$. By Eq.~\eqref{eq:shift}, the rapidity integral in Eq.~\eqref{eq:master} is $-\beta\Delta Y(\ell_B-\ell_A)$. For flavour-diagonal backward evolution of the incoming quark of beam $A$, with $x_A$ its Born momentum fraction, the azimuth-integrated probability is
\begin{equation}
 d\mathcal P_1=\frac{\alpha_s}{\pi}\frac{dt}{1+\beta}\,dz\,P_{qq}^{\rm real}(z)
 \frac{f_q(x_A/z)}{zf_q(x_A)} ,\qquad
 \int_{t_{\min}}^L dt\,(\ell_B-\ell_A)=\frac{\beta L^2}{2(1+\beta)(1+2\beta)} .
\end{equation}
Since the one-emission result is unchanged by the frame choice, $\delta\ln\Sigma=\delta\Sigma_{\rm frame}$ at this order. Inserting $\Delta Y=\tfrac12\ln(1/z)$ in Eq.~\eqref{eq:master} and integrating over $t$, we obtain for a gluon emission off a quark from
beam A the coefficient quoted in Eq.~\eqref{eq:delta-ln-sigma-frame},
\begin{equation}
 \delta\ln\Sigma=-\left(\frac{\alpha_s}{\pi}\right)^2
 \frac{C_F\beta^2 L^2}{2(1+\beta)^2(1+2\beta)}
 \int_{x_A}^1 dz\,P_{qq}^{\rm real}(z)\frac{f_q(x_A/z)}{zf_q(x_A)}\ln\frac1z
 +\mathcal O(\alpha_s^2L).
\end{equation}
A hard-collinear branching off beam $B$ passes the cut only for $t>L$, up to finite shifts, and cannot cancel this contribution at NLL. The result is a spurious NLL contribution from the ordering boundary; it vanishes for $\beta=0$. Saturation and additional kernel effects require a separate study.

%======================================================================
\bibliographystyle{JHEP}
\bibliography{MC}

\end{document}